\documentclass[
    reprint,
    superscriptaddress,
    amsmath,amssymb,
    aps,
    pre,
    floatfix
]{revtex4-2}

\usepackage[utf8]{inputenc}
\usepackage[T1]{fontenc}
\usepackage{fix-cm}
\usepackage{amsthm}
\usepackage{newtxtext,newtxmath}

\usepackage{graphicx}
\usepackage{booktabs}
\usepackage{bm}
\usepackage{dcolumn}
\usepackage{cancel}
\usepackage{xcolor}
\usepackage{tikz}
\usetikzlibrary{arrows.meta,positioning,calc}
\usepackage{footmisc}
\usepackage{etoolbox}
\usepackage[caption=false]{subfig}
\usepackage{placeins}

\usepackage{dsfont, bbm}

\newcommand{\dv}[3][]{\frac{\mathrm{d}^{#1} #2}{\mathrm{d} #3^{#1}}}
\newcommand{\indicc}[1]{\mathds{1}_{\left\{ #1 \right\}}}
\newcommand{\T}{\top}
\newcommand{\I}{\mathrm{I}}
\newcommand{\J}{\mathrm{J}} 
\newcommand{\bigO}{\mathcal{O}}
\newcommand{\dd}{\mathrm{d}}

\newcommand{\pdv}[3][]{\frac{\partial^{#1} #2}{\partial #3^{#1}}}

\DeclareMathOperator{\diag}{diag}

\DeclareMathOperator{\Tr}{Tr}
\DeclareMathOperator*{\argmin}{arg\,min}
\DeclareMathOperator*{\argmax}{arg\,max}

\newcommand{\eval}[1]{\left. #1 \right|}
\newcommand{\E}{\mathbb E}
\newcommand{\moy}[2]{\E_{#2}\left[#1\right]} 
\DeclareMathOperator{\off}{off}
\DeclareMathOperator{\sgn}{sgn}

\newtheorem{theorem}{Theorem}
\newtheorem{corollary}{Corollary}
\newtheorem{proposition}{Proposition}
\newtheorem{lemma}{Lemma}
\newtheorem{remark}{Remark}

\usepackage[
    colorlinks=true,
    linkcolor=blue,
    citecolor=blue,
    urlcolor=blue,
    filecolor=blue
]{hyperref}

\begin{document}

\title{Analytical prediction of correlations from connectivity in phase-oscillator networks}

\author{Arthur P. Légaré}
	\affiliation{Département de physique, génie physique et optique, Université Laval, Québec, Canada}
	\affiliation{Centre interdisciplinaire en modélisation mathématique de l'Université Laval, Québec, Canada}
\author{Antoine Légaré}
	\affiliation{Département de biochimie, de microbiologie et de bio-informatique, Université Laval, Québec, Canada}
	\affiliation{CERVO Brain Research Centre, Québec, Canada}
\author{Nicolas Doyon}
    \thanks{N.D. and P.D. contributed equally to this work.}
    \affiliation{Centre interdisciplinaire en modélisation mathématique de l'Université Laval, Québec, Canada} 
	\affiliation{CERVO Brain Research Centre, Québec, Canada}
	\affiliation{Département de mathématiques et de statistiques, Université Laval, Québec, Canada}
\author{Patrick Desrosiers}
	\email{patrick.desrosiers@phy.ulaval.ca}
	\affiliation{Département de physique, génie physique et optique, Université Laval, Québec, Canada}
	\affiliation{Centre interdisciplinaire en modélisation mathématique de l'Université Laval, Québec, Canada}
	\affiliation{CERVO Brain Research Centre, Québec, Canada}

\date{\today}

\begin{abstract}
Understanding how network connectivity shapes dynamical correlations remains an active area of research in nonlinear dynamics and complex systems. Analytical predictions of these correlations in finite networks with arbitrary directed and weighted connectivity remain comparatively scarce. Using a perturbative expansion, a closed-form prediction is derived for the ensemble-averaged correlations in networks of Kuramoto oscillators. The result identifies the contributions of direct connections, common inputs, and directed paths of length two. The long-time limits of the first- and second-order perturbative coefficients are independent of the initial-phase concentration. The expansion further predicts the mean-square global coherence. For undirected networks, it identifies an effective coupling that minimizes the distance between the connectivity and correlation matrices within the second-order approximation. Numerical results across a diverse set of empirical and synthetic networks show that the simulated minima lie above this analytical minimum. Finally, a restricted third-order result motivates a weak-coupling approximation for recovering connectivity from elements of the precision matrix, corresponding to the inverse of the long-time ensemble-averaged correlation matrix.
\end{abstract}

\maketitle

\section{Introduction}

\begin{figure}[t]
 \centering 
 \includegraphics[width=0.98\columnwidth]{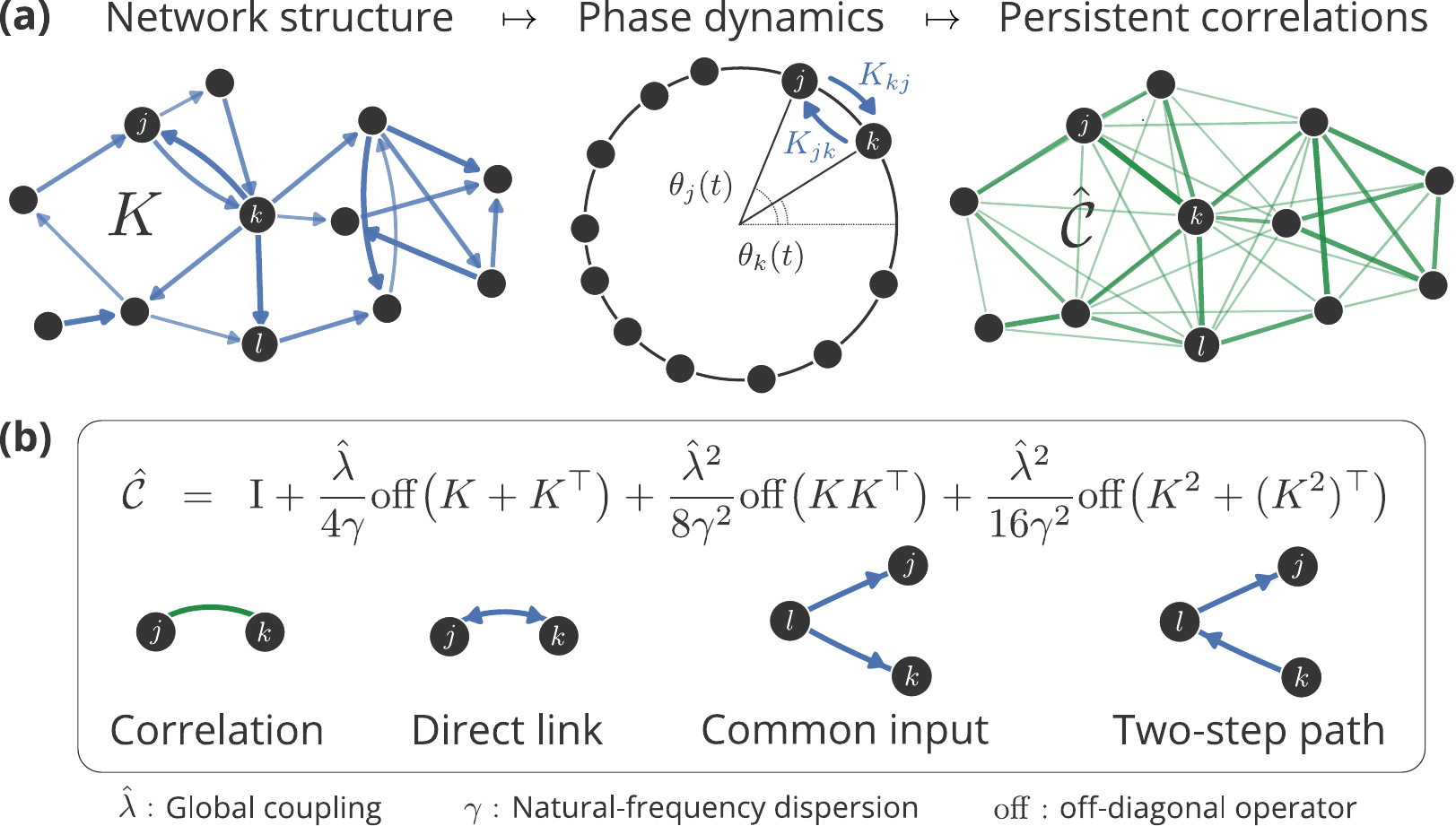}
 \subfloat{\label{fig:fig0_a}}
\subfloat{\label{fig:fig0_b}}
 \caption{Analytical mapping from network structure to phase correlations. (a)~Roadmap from network structure to persistent (long-time ensemble-averaged) phase correlations. Phase dynamics correspond to the evolution of Kuramoto oscillators according to Eq.~\eqref{eq:kuramoto} on the directed and weighted network structure $K$. The resulting long-time ensemble-averaged phase correlations are approximated at second order by the symmetric matrix $\hat{\mathcal{C}}$.
 (b)~Second-order analytical prediction and structural decomposition. Top: closed-form prediction $\hat{\mathcal{C}}$ for the persistent ensemble-averaged correlation matrix (Sec.~\ref{sec:final_predictions}). Bottom: direct structural links contribute at first order through $K+K^\T$, whereas common inputs and directed two-step pathways contribute at second order through $KK^\T$ and $K^2+(K^2)^\T$; combined off-diagonally with the identity matrix $\I$, they yield $\hat{\mathcal{C}}$.}\label{fig:connectivity_correlation_mapping}
 \end{figure}

A central problem in the physics of complex systems is to understand how the interactions among the units of a dynamical system shape the evolution of their individual states. By representing the units as nodes and their interactions as links (Fig.~\ref{fig:fig0_a}), network science formulates this problem in terms of the relationship between network connectivity and node dynamics~\cite{newman_structure_2003,boccaletti_complex_2006,barzel_universality_2013,hens_spatiotemporal_2019}. For systems with pairwise interactions, a more specific question is how these interactions give rise to correlations between pairs of nodes. Two nodes may be strongly correlated without being directly connected, either through interactions with other nodes, as illustrated by the indirect connection patterns in Fig.~\ref{fig:fig0_b}, or by chance in finite observations~\cite{masuda_correlation_2024,barzel_silencing_2013}. Conversely, directly connected nodes may be weakly correlated~\cite{timme_revealing_2014,masuda_correlation_2024}. The relationship between network connectivity and dynamical correlations is thus far from straightforward.

This relationship is at the heart of many studies in network neuroscience, where anatomical connections between brain regions define structural connectivity, while statistical dependencies between their activities define functional connectivity~\cite{bassett_network_2017,lynn_physics_2019,suarez_linking_2020,fotiadis_structurefunction_2024}. Studies of resting-state brain activity have shown that anatomical connectivity helps predict correlations, including between regions with no known direct connection~\cite{honey_predicting_2009,deco_resting_state_2013,goni_resting-brain_2014,meier_mapping_2016}. However, the strength of this structure--function relationship varies across brain regions~\cite{preti_decoupling_2019} and over time~\cite{liu_time_resolved_2022}. Moreover, studies in computational neuroscience have highlighted the degeneracy of the relationship between structure and function~\cite{tononi_measures_1999,edelman_degeneracy_2001}: different combinations of neuronal properties and synaptic connections can give rise to similar patterns of activity and function~\cite{prinz_similar_2004,marder_multiple_2011}. The challenge is then to determine what information about the underlying connectivity can still be inferred from the dynamics.

More generally, the relationship between network connectivity and dynamics gives rise to two complementary problems: the forward problem of predicting dynamical observables from known connectivity, and the inverse problem of reconstructing connectivity from observations of the dynamics~\cite{timme_revealing_2014,peixoto_network_2019,murphy_duality_2024,rodrigues_prediction_2026}. The extent to which these problems can be solved depends on both the underlying dynamics and the choice of observables. Accurate predictions of network dynamics can be obtained without reconstructing the actual connectivity~\cite{prasse_predicting_2022}, and some collective observables can be estimated from the dynamics of only a few nodes~\cite{maclaren_sentinels_2025}. Since interactions and correlations both describe relationships between pairs of nodes, it is natural to ask under what dynamical and structural conditions the mapping from connectivity to correlations is invertible.

Networks of coupled phase oscillators provide a natural framework for investigating these questions. Interactions between oscillators shape their relative phases, giving rise to pairwise correlations (Fig.~\ref{fig:fig0_a}) and, under certain conditions, collective synchronization~\cite{pikovsky_synchronization_2001,arenas_synchronization_2008,cabral_role_2011,pietras_network_2019}. The Kuramoto model is a paradigmatic model for studying synchronization in populations of interacting oscillators with heterogeneous natural frequencies~\cite{araki_self-entrainment_1975,kuramoto_chemical_1984,strogatz_kuramoto_2000,acebron_kuramoto_2005,dorfler_synchronization_2014,ashwin_mathematical_2016,rodrigues_kuramoto_2016}. Applications of coupled phase oscillators range from Josephson junction arrays~\cite{hadley_phase_1988,wiesenfeld_synchronization_1996}, optomechanical arrays~\cite{heinrich_collective_2011}, and alternating-current power grids~\cite{filatrella_analysis_2008,rohden_self_organized_2012,motter_spontaneous_2013,dorfler_synchronization_2013} to biological rhythms~\cite{buck_synchronous_1988,blasius_complex_1999,vandermeer_new_2021} and large-scale brain dynamics~\cite{cabral_role_2011,lee_quantitative_2017,pope_modular_2021}. Phase observations can also be used to infer interactions in equilibrium models~\cite{cadieu_phase_2010} or to distinguish pairwise from higher-order interactions~\cite{battiston_networks_2020} using time series~\cite{su_distinguishing_2025}, while identifying influential connections can guide the control of synchronization~\cite{mohapatra_quiet_2026}.

Much of the theoretical work on coupled phase oscillators has focused on collective dynamics in globally coupled populations~\cite{rodrigues_kuramoto_2016}. In the thermodynamic limit, kinetic theory and mean-field reductions provide insight into synchronization and collective relaxation~\cite{pietras_network_2019,strogatz_coupled_1992,ott_long_2009,gast_multi_ensemble_2026}, while mesoscopic descriptions account for fluctuations under noise~\cite{buendia_mesoscopic_2025}. Exact reductions are also available for certain finite populations of identical oscillators subject to common sinusoidal forcing~\cite{watanabe_constants_1994}. However, global order parameters alone do not generally determine the correlations between individual oscillators. Finite-size theories describe collective fluctuations near the synchronization transition~\cite{daido_intrinsic_1990}, relate connected two-oscillator densities to fluctuations of the global order parameter~\cite{hildebrand_kinetic_2007}, and characterize the stability of incoherence~\cite{buice_correlations_2007}, the spectra and time scales of collective fluctuations~\cite{kirillov_collective_2025,kirillov_slow_2026,omelchenko_meanfield_2026}, fluctuation--response relations under noise~\cite{sarkar_response_2026}, and the temporal coherence of collective modes~\cite{pikovsky_collective_2026}. At the microscopic level, drifting oscillators with nearby natural frequencies can exhibit phase correlations through a fluctuating common field~\cite{peter_microscopic_2019}. Beyond global coupling, coherent motion of nearby passive oscillators has also been found in the irregular part of a chimera state on a nonlocally coupled ring~\cite{pikovsky_chimeras_2021}. The latter two studies quantify the magnitude of complex phase coherence, whereas signed phase correlations distinguish preferential alignment from opposition.

For finite networks with heterogeneous connectivity, features such as clustering, motifs, and communities~\cite{watts_collective_1998,milo_network_2002,fortunato_community_2016} motivate analytical approaches that explicitly account for network connectivity. Dimension reduction methods use effective, spectral, or group variables to describe collective dynamics~\cite{gao_resilience_2016,laurence_spectral_2019,thibeault_threefold_2020,vegue_dimension_2023}. The pattern of connections can also support robust synchrony, influence transient amplification, and shape local stability~\cite{golubitsky_groupoid_2006,asllani_nonnormal_2018,meena_stability_2023}. Operator-theoretic methods identify constants of motion and permit partial integration for particular connectivity patterns~\cite{thibeault_kuramoto_2025,thibeault_operator_theoretic_2026}. Exact trajectories have also been obtained for three identical, globally coupled oscillators~\cite{taga_global_2026}.

A complementary approach is to predict statistical dependencies directly from connectivity. In computational neuroscience, models of brain dynamics relate anatomical connectivity to spontaneous and evoked functional connectivity~\cite{deco_emerging_2011,toga_emergence_2015,abdelnour_functional_2018,luppi_dynamical_2022,ton_structure-function_2014,ponce-alvarez_resting-state_2015}. Linear and mean-field approximations yield analytical predictions of state covariances~\cite{deco_resting_state_2013,fernandez_galan_how_2008,ren_noise_2010,robinson_interrelating_2012,ponce_alvarez_hopf_2024,pernice_structure_2011}. Walk expansions relate covariances in linear stochastic dynamics to network motifs~\cite{schwarze_motifs_2021} and describe fluctuations about synchronized states~\cite{lizier_analytic_2023}.

These developments provide analytical descriptions of finite oscillator populations, collective dynamics on heterogeneous networks, and the emergence of dynamical correlations. Studies on heterogeneous oscillator networks have examined correlations summed over pairs~\cite{yoon_critical_2015} and simulated correlations between effective frequencies~\cite{voutsa_two_2021}. However, analytical predictions of individual pairwise phase correlations in finite networks of deterministically coupled oscillators with general connectivity remain comparatively scarce. Although these correlations emerge from the dynamics of the entire network, their prediction may not require explicit solutions for the individual trajectories. The problem considered here is to predict the ensemble-averaged matrix of pairwise phase correlations from the connectivity matrix of a finite Kuramoto network with arbitrary directed and weighted connectivity.

For the model and correlation observable defined in Sec.~\ref{sec:model_and_observable}, a perturbative expansion in powers of the global coupling (Sec.~\ref{sec:analytical_approach}) yields a closed-form second-order prediction for the correlation matrix (Sec.~\ref{sec:final_predictions}). As illustrated in Fig.~\ref{fig:fig0_b}, direct connections contribute at first order, whereas common inputs and directed paths of length two contribute at second order. For independently sampled Cauchy--Lorentz natural frequencies and von Mises initial phases, the first- and second-order coefficients are averaged at finite observation time, and their long-time limits are independent of the initial-phase concentration. The expansion also predicts the mean-square global coherence (Sec.~\ref{sec:mean_square_coherence}). For undirected networks with nonnegative weights, it identifies the effective coupling that minimizes the off-diagonal distance between the connectivity and correlation matrices within the second-order approximation (Sec.~\ref{sec:structure_correlation_correspondence}). Across the empirical and synthetic networks examined, including a zebrafish connectome~\cite{legare_structural_2025}, the simulated minima lie above the corresponding analytical minima (Sec.~\ref{sec:numerical_results_and_validations}). Finally, for undirected networks with uniform initial phases, indirect contributions cancel through third order in the off-diagonal elements of the perturbative inverse correlation matrix (Sec.~\ref{sec:inverse_reconstruction}). To this order, these elements are proportional to the direct connection weights, with a scale set by the effective coupling.

\section{Kuramoto dynamics and phase correlations}\label{sec:model_and_observable}

This section introduces the Kuramoto model on networks and defines the pairwise phase correlations of interest, setting the stage for their analytical prediction from network connectivity.

\subsection{Kuramoto model on networks}
To study how nonlinear phase dynamics relate network structure to phase correlations, the present work concentrates on the deterministic networked Kuramoto model,
\begin{equation}\label{eq:kuramoto}
    \dv{\theta_j}{t} \; = \; \omega_j +  \hat \lambda \sum_{l = 1}^N K_{jl}\sin(\theta_{l}-\theta_j),\qquad \hat\lambda =\frac{\lambda}{N},
\end{equation}
where $\hat{\lambda} \in \mathbb{R}_{\geq 0}$ is the global coupling parameter, $\lambda = N\hat{\lambda}$ is the unnormalized (extensive) coupling parameter, $N\in\mathbb{N}$ is the number of oscillators, $\theta_j (t) \in \mathbb{R}$ is the phase of oscillator $j \in \{1, \ldots, N\}$ at time $t \in \mathbb{R}_{\geq 0}$, $\omega_j\in\mathbb{R}$ is the natural frequency of oscillator $j$, and $K_{jl} \in \mathbb{R}$ is the $(j,l)$ entry of the connectivity matrix $K$, encoding the directed coupling from oscillator $l$ to oscillator $j$. In the following, the network is assumed, without loss of generality, to contain no self-loops ($K_{jj}=0$) and to be normalized such that $K_{jl}\in[-1,1]$.

\subsection{Correlation matrix for finite observation time}
For an observation window of duration $T>0$, the $(j,k)$ element of the finite-time correlation matrix $C(T;\hat{\lambda})$ is defined as the time-averaged cosine of the phase difference over $t\in[0,T]$,
\begin{align}\label{eq:correlation_definition}
    C_{jk}(T;\hat{\lambda}) := \frac{1}{T}\int_0^T \cos\big(\theta_j(t)-\theta_k(t)\big)\dd t.
\end{align}
Since $C(T; \hat{\lambda})$ is the time average of a family of Gram matrices, it is symmetric and positive semidefinite, as well as invariant under global phase rotations. Further details are found in Sec.~\ref{sec:exact_hierarchy_derivation_supp} of the Supplementary Material (SM).

\subsection{Analytical mapping overview}\label{sec:analytical_mapping_announcement}

Below the onset of global synchronization, structural coupling can generate nontrivial pairwise correlations even in the absence of macroscopic coherence~\cite{restrepo_onset_2005, ha_asymptotic_2020}. The central result of this work maps, in the weak-coupling regime, the network structure $K$ onto long-time ensemble-averaged correlations. These correlations are hereafter referred to as \textit{persistent} correlations, in contrast to finite-time transient contributions that decay as $T\to\infty$. The mapping identifies direct connections at first order and common inputs together with directed two-step pathways at second order. Figure~\ref{fig:connectivity_correlation_mapping} summarizes this analytical mapping of network structure to phase correlations. The corresponding closed-form expression is derived below and stated formally in Sec.~\ref{sec:final_predictions}.

\section{Analytical approach}\label{sec:analytical_approach}

This section develops a perturbative expansion in powers of the global coupling $\hat\lambda$ to predict pairwise phase correlations without explicitly solving for individual oscillator trajectories. After specifying the ensembles of initial phases and natural frequencies, the phase dynamics are expressed through an exact hierarchy of Fourier modes averaged over initial phases. At fixed observation time, this hierarchy is expanded in powers of $\hat\lambda$ and solved order by order using Duhamel's formula. Averaging over natural frequencies then allows the long-time limits of the perturbative coefficients to be determined, revealing which structural contributions persist and which depend only transiently on the initial phases.

\subsection{Initial-phase and natural-frequency ensembles}\label{sec:ipa_upa_introduced}
To characterize both finite-time transients and their decay in the long-time limit, the initial phases $\bm{\theta}_0 = [\theta_{01}, \dots, \theta_{0N}]^\T \in [0,2\pi)^N$ are modeled as independent and identically distributed random variables drawn from a von Mises distribution~\cite{cadieu_phase_2010},
\begin{equation}\label{eq:von_mises_pdf}
    \rho_{\kappa}(\theta_{0l}) = \frac{e^{\kappa\cos(\theta_{0l}-\mu_0)}}{2\pi I_0(\kappa)}.
\end{equation}
Here, $\mu_0 \in [0,2\pi)$ is the location parameter, $\kappa \in [0,\infty)$ is the concentration parameter, and $I_0$ is the modified Bessel function of the first kind of order $0$. The normalized circular moments are 
\begin{equation}\label{eq:von_mises_moments}
    \chi_m(\kappa) := \moy{e^{i m (\theta_{0l} - \mu_0)}}{\theta_{0l}} = \frac{I_{|m|}(\kappa)}{I_0(\kappa)}, \qquad m \in \mathbb{Z},
\end{equation}
where $I_{|m|}(\kappa)$ denotes the modified Bessel function of the first kind of order $|m|$. The parameter $\kappa \in [0,\infty)$ continuously selects between uniform initial phases, $\kappa = 0$, for which $\chi_m(0) = \delta_{m,0}$, and identical initial phases, $\kappa\to\infty$, for which $\lim_{\kappa\to\infty}\chi_m(\kappa) = 1$ for every fixed $m$.

To obtain ensemble-averaged correlation predictions rather than results valid for a specific realization $\bm\omega = [\omega_1,\ldots, \omega_N]^\T$, the natural frequencies $\bm{\omega}$ are modeled as independent and identically distributed Cauchy--Lorentz random variables centered at $\omega_c \in \mathbb{R}$ with half-width dispersion $\gamma > 0$,
\begin{equation}\label{eq:cauchyLorentz_pdf}
    \rho(\omega) = \frac{\gamma}{\pi}\frac{1}{(\omega - \omega_c)^2 + \gamma^2}.
\end{equation}
This distribution is chosen because it captures natural-frequency dispersion while preserving analytical tractability. Notably, its characteristic function has a simple exponential form.

\subsection{Perturbative Fourier hierarchy and Duhamel expansion}\label{sec:fourier_duhamel_hierarchy}

In the weak-coupling regime ($\hat{\lambda}\ll\hat{\lambda}_c$, where $\hat{\lambda}_c := 2\gamma/\rho(K)$ denotes the mean-field spectral critical coupling for the onset of global synchronization, with $\rho(K)$ the spectral radius of $K$~\cite{restrepo_onset_2005}) and at fixed observation time $T$, the correlation matrix is expanded around $\hat{\lambda}=0$ in powers of $\hat{\lambda}$,
\begin{align} \label{eq:correlation_expansion}
    C_{jk}(T;\hat{\lambda}) =  C_{jk}^{[0]}(T) + \hat{\lambda}C_{jk}^{[1]}(T)+ \hat{\lambda}^{2}C_{jk}^{[2]}(T) + \bigO_T(\hat{\lambda}^{3}),
\end{align}
where the coefficients for $r=0,1,2$ are defined by
\begin{equation} \label{eq:correlation_coefficients}
    C_{jk}^{[r]}(T) := \left. \frac{1}{r!} \frac{\partial^r}{\partial\hat{\lambda}^r} C_{jk}(T;\hat{\lambda}) \right|_{\hat{\lambda}=0}.
\end{equation}
The notation $\bigO_T(\hat\lambda^3)$ in Eq.~\eqref{eq:correlation_expansion} emphasizes that the expansion is defined at fixed $T$ and that its remainder is not required to be uniform as $T\to\infty$.

Averaging Eq.~\eqref{eq:correlation_definition} over the von Mises distribution of initial phases gives
\begin{equation}\label{eq:pairwise_coherence_def}
    \moy{C_{jk}(T;\hat{\lambda})}{\bm{\theta}_0} = \frac{1}{T}\int_0^T \Re\left\{z_{jk}(t)\right\}\dd t,
\end{equation}
where the pairwise complex coherence is
\begin{equation}
    z_{jk}(t) := \moy{e^{i(\theta_j(t)-\theta_k(t))}}{\bm{\theta}_0}.
\end{equation}

Instead of expanding individual trajectories $\theta_j(t)$ to evaluate the coefficients $C_{jk}^{[r]}(T)$, the finite-time correlation is expressed through an exact hierarchy of Fourier modes~\footnote{An alternative trajectory-based perturbative expansion was developed first and recovers the same predictions for the limiting initial-phase ensembles $\kappa=0$ and $\kappa\to\infty$. A detailed pedagogical comparison with the Fourier--Duhamel formulation will be provided in a forthcoming thesis.}. This hierarchy is expanded in powers of $\hat{\lambda}$, and its successive orders are solved recursively using Duhamel's variation-of-constants formula. This procedure is hereafter referred to as the Fourier--Duhamel expansion.

For $\bm{m}=[m_1,\ldots,m_N]^\T\in\mathbb{Z}^N$, the family of initial-phase-averaged Fourier modes is defined as
\begin{equation}\label{eq:fourier_mode_def}
    \mathcal{F}_{\bm{m}}(t) := \moy{e^{i \bm{m}^\T \bm{\theta}(t)}}{\bm{\theta}_0},
\end{equation}
with the natural frequencies $\bm{\omega}$ held fixed. The pairwise complex coherence at a given time $t$ can then be written as the Fourier mode
\begin{equation}
    z_{jk}(t) = \mathcal{F}_{\bm{e}_j-\bm{e}_k}(t),
\end{equation}
where $\bm{e}_j$ denotes the canonical unit vector associated with oscillator $j$. By definition, $\mathcal{F}_{\bm{0}}(t) \equiv 1$.

Differentiating Eq.~\eqref{eq:fourier_mode_def} along the Kuramoto dynamics~\eqref{eq:kuramoto} yields the exact linear hierarchy (as detailed in Sec.~\ref{sec:fourier_hierarchy} of the SM),
\begin{equation}\label{eq:exact_fourier_hierarchy}
    \dot{\mathcal{F}}_{\bm{m}} = i(\bm{m}^\T \bm{\omega})\mathcal{F}_{\bm{m}} + \frac{\hat{\lambda}}{2}\sum_{q \neq l} m_q K_{ql} \Big( \mathcal{F}_{\bm{m} + \bm{e}_l - \bm{e}_q} - \mathcal{F}_{\bm{m} - \bm{e}_l + \bm{e}_q} \Big).
\end{equation}
In Eq.~\eqref{eq:exact_fourier_hierarchy}, each directed interaction $l \to q$, weighted by $K_{ql}$, shifts the Fourier index by $\pm(\bm{e}_l - \bm{e}_q)$. These shifts conserve the total index sum $\bm{1}^\T\bm{m} = \sum_{q=1}^N m_q$. Moreover, an interaction can act through the receiving node $q$ only if $m_q \neq 0$ (see Fig.~\ref{fig:fig_metho_a}). The zero mode is therefore referred to as \textit{absorbing}: once it is reached, all coupling terms in Eq.~\eqref{eq:exact_fourier_hierarchy} vanish.

At fixed time $t$, each Fourier mode is expanded as
\begin{equation}
    \mathcal{F}_{\bm{m}}(t) = \mathcal{F}_{\bm{m}}^{[0]}(t) + \hat{\lambda}\mathcal{F}_{\bm{m}}^{[1]}(t) + \hat{\lambda}^2\mathcal{F}_{\bm{m}}^{[2]}(t) + \bigO_t(\hat{\lambda}^3).
\end{equation}
Because the initial state $\bm{\theta}(0)=\bm{\theta}_0$ is independent of $\hat{\lambda}$, the initial conditions are
\begin{subequations}\label{eq:fourier_mode_initial_conditions}
\begin{align} 
    \mathcal{F}_{\bm{m}}^{[0]}(0) &= e^{i\mu_0\sum_l m_l} \prod_{l=1}^N \chi_{m_l}(\kappa),\\
    \mathcal{F}_{\bm{m}}^{[r]}(0) &= 0 \qquad (r\geq1).
\end{align}
\end{subequations}
Under uncoupled rotation ($\hat{\lambda} = 0$), each mode evolves according to
\begin{equation}
    \mathcal{F}_{\bm{m}}^{[0]}(t) = \mathcal{F}_{\bm{m}}^{[0]}(0)e^{it\bm{m}^\T\bm{\omega}}.
\end{equation}

Matching successive powers of $\hat{\lambda}$ in Eq.~\eqref{eq:exact_fourier_hierarchy} and applying Duhamel's formula gives, for $r\geq 1$,
\begin{align}\label{eq:duhamel_recursion}
    \mathcal{F}_{\bm{m}}^{[r]}(t) &= \frac{1}{2}\sum_{q \neq l} m_q K_{ql} \notag\\
    &\quad\times \int_0^t e^{i(t-s)\bm{m}^\T\bm{\omega}} \Big[ \mathcal{F}_{\bm{m} + \bm{e}_l - \bm{e}_q}^{[r-1]}(s) - \mathcal{F}_{\bm{m} - \bm{e}_l + \bm{e}_q}^{[r-1]}(s) \Big]\dd s.
\end{align}
At perturbative order $r$, the $r$-fold recursion generates at most $[2N(N-1)]^r$ ordered transition sequences (many of which yield vanishing contributions in the long-time limit, as detailed in Table~\ref{tab:fourier_duhamel_synthesis} of the SM). The calculation therefore requires no closure approximation of the hierarchy.

At finite $T$, the initial-phase-averaged correlation coefficients are given by the pairwise mode $\bm{n} := \bm{e}_j-\bm{e}_k$ ($j\neq k$; see Sec.~\ref{sec:fourier_hierarchy} of the SM),
\begin{equation}
     \moy{C_{jk}^{[r]}(T)}{\bm{\theta}_0} = \frac{1}{T}\int_0^T \Re\left\{\mathcal{F}_{\bm{n}}^{[r]}(t)\right\}\dd t.
\end{equation}
Applying Eq.~\eqref{eq:duhamel_recursion} recursively to the pairwise root mode $\bm{n} = \bm{e}_j - \bm{e}_k$ expresses $\mathcal{F}_{\bm{n}}^{[r]}(t)$ in terms of the following ordered sequences of mode transitions:
\begin{subequations}
\label{eq:mode_transition_sequences}
\begin{align}
    \bm{n} &\xrightarrow{\;s_1\;} \bm{m} && (r=1),
    \\
    \bm{n} &\xrightarrow{\;s_1\;} \bm{m} \xrightarrow{\;s_2\;} \bm{p} && (r=2),
\end{align}
\end{subequations}
where $0 \leq s_1 \leq t$ (at $r=1$) and $0 \leq s_2 \leq s_1 \leq t$ (at $r=2$) denote the ordered interaction times. Here, $\bm{m} = \bm{n} \pm (\bm{e}_{l_1} - \bm{e}_{q_1}) \in \mathbb{Z}^N$ is the mode reached after one directed interaction $l_1 \to q_1$ at time $s_1$, and $\bm{p} = \bm{m} \pm (\bm{e}_{l_2} - \bm{e}_{q_2}) \in \mathbb{Z}^N$ is the terminal mode reached after a second interaction $l_2 \to q_2$ at time $s_2$. At terminal time $s_1$ (for $r=1$) or $s_2$ (for $r=2$), the recursion evaluates the uncoupled evolution $\mathcal{F}_{\bm{m}}^{[0]}(s_1)$ or $\mathcal{F}_{\bm{p}}^{[0]}(s_2)$, weighted by the initial-phase moments~\eqref{eq:fourier_mode_initial_conditions}. The explicit mode expansions are detailed in Sec.~\ref{sec:fourier_hierarchy} of the SM.

\subsection{Persistent ensemble-averaged coefficients}\label{sec:ensemble_average_and_l1_decay}

\subsubsection{Order of averaging and limit of long observation time}

For each perturbative order considered here, $r= 0,1,2$, the persistent ensemble-averaged coefficients are defined by
\begin{equation}\label{eq:C_limit_order_of_operations}
    \mathcal{C}_{jk}^{[r]} := \lim_{T\to\infty} \moy{ C_{jk}^{[r]}(T) }{\bm{\theta}_0,\bm{\omega}}.
\end{equation}
The perturbative coefficients are first extracted at fixed observation time $T$ and subsequently averaged over the initial-phase and natural-frequency ensembles. Only then is the long-time limit $T\to\infty$ taken.

At finite $T$, the natural-frequency expectation can be interchanged with the Duhamel integrals because the perturbative integrands remain bounded on every finite time interval (as shown in Sec.~\ref{sec:path_classification_supp} of the SM). No interchange between ensemble averaging and the limit $T\to\infty$ is assumed.

\begin{figure}[t]
    \centering
    \includegraphics[width=0.98\columnwidth]{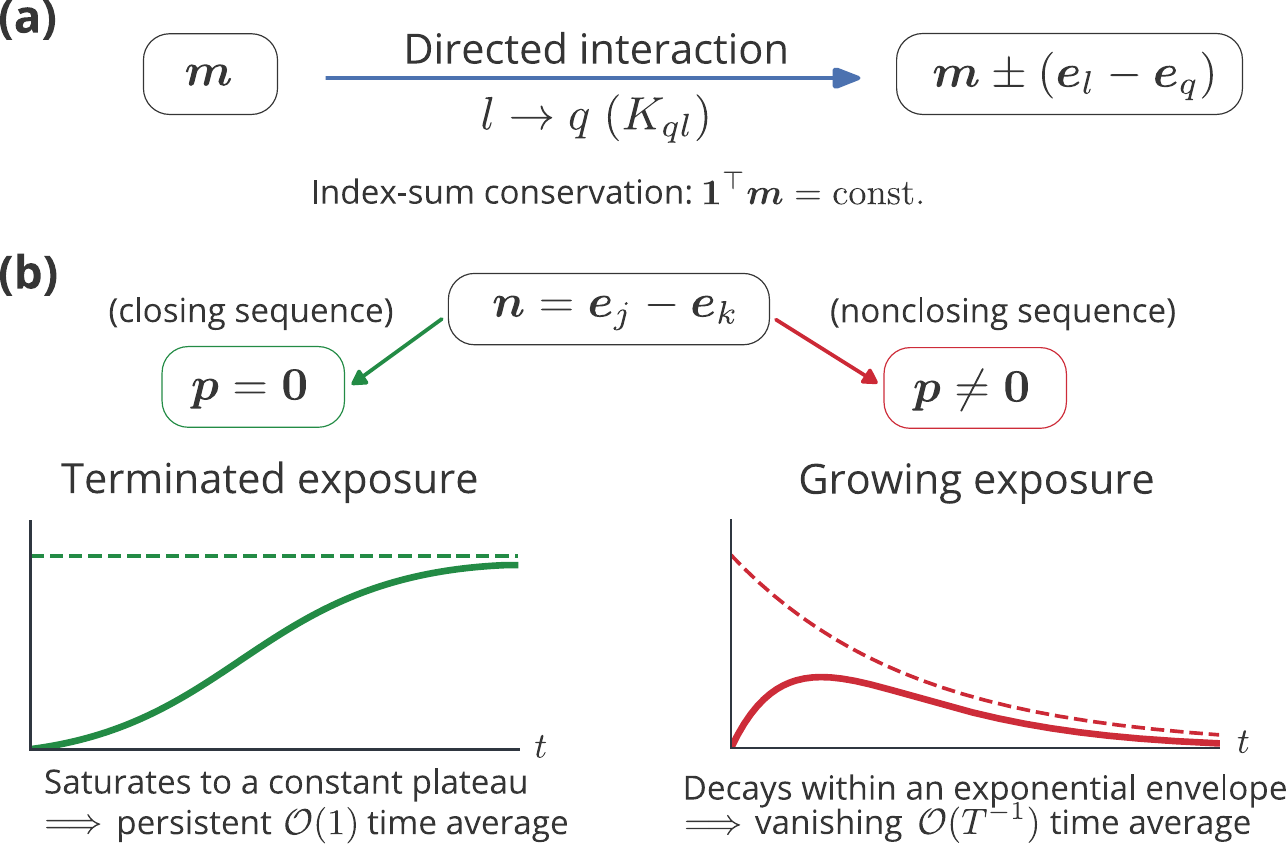}
    \subfloat{\label{fig:fig_metho_a}}
    \subfloat{\label{fig:fig_metho_b}}
    \caption{
    Selection of persistent contributions in the Fourier--Duhamel expansion.
    (a)~A directed interaction $l\to q$ (weight $K_{ql}$) shifts the Fourier index by $\pm(\bm{e}_l-\bm{e}_q)$ while conserving $\bm{1}^\T\bm{m}$; because an active receiver ($m_q\neq 0$) is required, the zero mode $\bm{m}=\bm{0}$ is absorbing.
    (b)~Starting from $\bm{n}=\bm{e}_j-\bm{e}_k$, $r$ interactions generate transition sequences ending at $\bm{p}$. Closing sequences ($\bm{p}=\bm{0}$, left) terminate frequency exposure with unit initial-phase moment $\chi_0(\kappa)=1$: their frequency-averaged contribution $\Re\{\E_{\bm{\omega}}[\mathcal{F}_{\bm{n}}^{[r]}(t)]\}$ (green solid curve) saturates over $(2\gamma)^{-1}$ toward a constant plateau (dashed line), yielding a $\kappa$-independent persistent time average of $\bigO(1)$. Nonclosing sequences ($\bm{p}\neq\bm{0}$, right) retain a growing exposure $\|\bm{\tau}\|_1 \geq c_{\mathrm{seq}}t$: under Cauchy--Lorentz averaging ($\E_{\bm{\omega}}[e^{i\bm{\tau}^\T\bm{\omega}}] = e^{-\gamma\|\bm{\tau}\|_1}$), their contribution (red solid curve) decays within an exponential envelope (dashed curve), giving a vanishing $\bigO(T^{-1})$ time average.} 
    \label{fig:fourier_duhamel_selection}
\end{figure}

\subsubsection{Natural-frequency averaging and zero-mode selection}
Each sequence of mode transitions accumulates a net factor $e^{i\bm{\tau}^{\T}\bm{\omega}}$, where the signed exposure-time vector $\bm{\tau} = [\tau_1, \dots, \tau_N]^\T \in \mathbb{R}^N$ records the time spent by each oscillator in the active modes along the sequence for orders $r=1$ and $r=2$, respectively:
\begin{equation*}
    \bm{\tau} = \begin{cases}
        (t-s_1)\bm{n} + s_1\bm{m}, & 0 \leq s_1 \leq t, \\[3pt]
        (t-s_1)\bm{n} + (s_1-s_2)\bm{m} + s_2\bm{p}, & 0 \leq s_2 \leq s_1 \leq t,
    \end{cases}
\end{equation*}
where $\bm{n} = \bm{e}_j - \bm{e}_k$ ($j \neq k$) is the initial pairwise mode on $[s_1,t]$ (of duration $t-s_1$), $\bm{m} \in \mathbb{Z}^N$ is the shifted mode after the first interaction at time $s_1$ (active over $[0,s_1]$ at $r=1$, or over $[s_2,s_1]$ of duration $s_1-s_2$ at $r=2$), and $\bm{p} \in \mathbb{Z}^N$ is the terminal mode after the second interaction at time $s_2$ (active over $[0,s_2]$ of duration $s_2$). Because index-sum conservation ensures $\bm{1}^\T \bm{\tau}=\sum_{l=1}^N \tau_l = 0$, the characteristic function of the Cauchy--Lorentz density~\eqref{eq:cauchyLorentz_pdf} converts the oscillatory factor $e^{i\bm{\tau}^\T \bm{\omega}}$ into a purely real exponential damping modulated by the $\ell_1$-norm of $\bm{\tau}$ (see Sec.~\ref{sec:fourier_hierarchy} of the SM),
\begin{equation}\label{eq:cauchy_characteristic_function}
    \moy{e^{i\bm{\tau}^\T \bm{\omega}}}{\bm{\omega}} = e^{-\gamma \|\bm{\tau}\|_1},
\end{equation}
where $\|\bm{\tau}\|_1 := \sum_{l=1}^N |\tau_l|$.

For every nonclosing sequence ($\bm{m} \neq \bm{0}$ at $r=1$, or $\bm{m}, \bm{p} \neq \bm{0}$ at $r=2$), the exposure norm satisfies the linear lower bound $\|\bm{\tau}\|_1 \geq c_{\mathrm{seq}}t$ throughout the integration domain, with $c_{\mathrm{seq}} = 2$ at $r=1$ and $c_{\mathrm{seq}} = 2/3$ at $r=2$ (proved in Sec.~\ref{sec:path_classification_supp} of the SM). As shown in Fig.~\ref{fig:fourier_duhamel_selection}, their frequency-averaged contributions are therefore bounded by an integrable polynomial--exponential envelope and vanish as $\bigO(T^{-1})$ under time averaging. Because all mode coordinates vanish at $\bm{m}=\bm{0}$, the zero mode is absorbing: no subsequent interaction can generate another mode transition. Closure onto this mode terminates the accumulation of frequency exposure and permits a finite contribution to remain after time averaging.

Accordingly, at first and second order, persistent contributions arise only from sequences of mode transitions that close onto the zero mode at the final perturbative step. Through second order, zero-mode closure removes all nontrivial circular moments from the persistent contributions. Consequently, $\mathcal{C}^{[1]}$ and $\mathcal{C}^{[2]}$ are independent of the initial-phase parameters $(\mu_0, \kappa)$. Evaluating the corresponding Duhamel integrals over the ordered interaction times (detailed in Sec.~\ref{sec:path_classification_supp} of the SM) isolates the persistent structural motifs at each order.

\subsubsection{First order (\texorpdfstring{$r=1$}{r=1})}

Closing the pairwise mode $\bm{e}_j - \bm{e}_k$ ($j \neq k$) onto $\bm{0}$ in a single step is possible only through the direct links $j \leftarrow k$ and $k \leftarrow j$. Each direct link contributes a persistent weight of $1/(4\gamma)$, such that
\begin{equation}\label{eq:C1_elementwise}
    \mathcal{C}_{jk}^{[1]} = \frac{K_{jk} + K_{kj}}{4\gamma}.
\end{equation}

\subsubsection{Second order (\texorpdfstring{$r=2$}{r=2})}

Closing $\bm{e}_j - \bm{e}_k$ ($j \neq k$) onto $\bm{0}$ in two steps requires two successive interactions mediated by a third node $l \notin \{j,k\}$ at ordered interaction times $0 \leq s_2 \leq s_1 \leq t$. As shown in Sec.~\ref{sec:path_classification_supp} of the SM, every admissible two-step sequence experiences the same cumulative dephasing damping $e^{-2\gamma(t-s_2)}$, and therefore carries the same persistent weight, $1/(16\gamma^2)$. Summing over all admissible pathways yields
\begin{equation}\label{eq:C2_elementwise}
    \mathcal{C}_{jk}^{[2]} = \frac{1}{16\gamma^2}\sum_{l \notin \{j,k\}} \Big( 2 K_{jl}K_{kl} + K_{jl}K_{lk} + K_{kl}K_{lj} \Big).
\end{equation}

While the main analysis focuses on the long-time limit $T\to\infty$, closed-form expressions valid for finite observation time $T$ are given in Sec.~\ref{sec:finite_time_coefficients_supp} of the SM in terms of the dimensionless observation time $\tilde{T} := 2\gamma T$, which measures $T$ in units of the kinematic dephasing timescale $(2\gamma)^{-1}$~\cite{strogatz_stability_1991, ott_low_2008, dietert_stability_2016}. At finite $\tilde{T}$, the concentration parameter $\kappa$ distinguishes between two regimes: setting $\kappa = 0$ (where $\chi_m(0) = \delta_{m,0}$) suppresses all nonclosing transition sequences for all $T > 0$, whereas setting $\kappa > 0$ transiently activates additional structural motifs associated with nonclosing sequences over short windows $\tilde{T} \lesssim 1$ before dephasing damps them as $\bigO(\tilde{T}^{-1})$. The limit $\kappa\to\infty$ can be seen as analogous to idealized global phase-resetting protocols~\cite{tass_phase_1999, winfree_geometry_2001, pikovsky_synchronization_2001, levnajic_network_2011}.

\section{Analytical results}

This section presents the analytical prediction of pairwise phase correlations through second order and identifies the contributions of direct and indirect connections. The same prediction is used to determine the mean-square global coherence and to characterize the correspondence between connectivity and correlations, including the effective coupling at which they agree most closely within the second-order approximation. Finally, a third-order extension for symmetric connectivity and uniform initial phases provides insight into network reconstruction through matrix inversion.

\subsection{Persistent ensemble-averaged correlation matrix}\label{sec:final_predictions}
Combining the diagonal baseline $\mathcal{C}_{jj}^{[0]} = 1$ ($\mathcal{C}_{jj}^{[r]} = 0$ for $r \geq 1$) with the off-diagonal persistent coefficients $\mathcal{C}^{[1]}$ and $\mathcal{C}^{[2]}$ establishes the second-order persistent correlation prediction $\hat{\mathcal{C}}\equiv \hat{\mathcal{C}}_{\le 2} := \mathcal{C}^{[0]} + \hat{\lambda}\mathcal{C}^{[1]} + \hat{\lambda}^2\mathcal{C}^{[2]}$ in compact matrix form,
\begin{align}\label{eq:C_hat_final_main}
    \hat{\mathcal{C}} = \; \I \; &+ \frac{\hat{\lambda}}{4\gamma}\Big(K + K^\T\Big)\notag\\
    & + \frac{\hat{\lambda}^2}{8\gamma^2}\off\Big(KK^\T\Big) \notag\\
    & + \frac{\hat{\lambda}^2}{16\gamma^2}\off\Big(K^2 + (K^2)^\T\Big),
\end{align}
where $\I$ is the identity matrix and $\off(X) := X - \diag(X)$ denotes the off-diagonal projection operator. For undirected networks ($K = K^\T$), Eq.~\eqref{eq:C_hat_final_main} simplifies to
\begin{equation}\label{eq:C_hat_sym_main}
    \hat{\mathcal{C}}_{\mathrm{sym}} = \I + \frac{\hat{\lambda}}{2\gamma}K + \frac{\hat{\lambda}^2}{4\gamma^2}\,\off(K^2).
\end{equation} 

\begin{figure}[!ht]
    \centering
    \includegraphics[width=1.0\columnwidth]{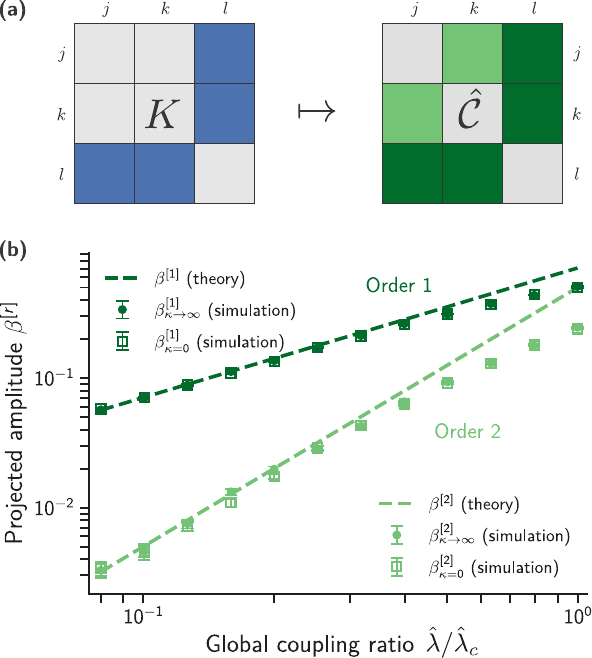}
    
    \subfloat{\label{fig:fig1_a}}
    \subfloat{\label{fig:fig1_b}}
    
    \caption{Numerical assessment of the predicted correlations on a minimal three-node network structure. (a)~Analytical mapping from the undirected open-wedge network structure $K$ (in which $K_{jl}=K_{kl}=1$, $K_{jk}=0$; blue entries) to the predicted persistent correlation matrix $\hat{\mathcal{C}}$, disentangling first-order contributions on direct links $(j,l)$ and $(k,l)$ (dark green) from the second-order indirect contribution on the unlinked pair $(j,k)$ (light green; diagonal entries shown in gray). (b)~Validation of the first- and second-order scaling prefactors obtained by projecting the simulated correlation matrix $\mathcal{C}^{\mathrm{sim}}$ onto the orthogonal structural basis $\{K, \off(K^2)\}$ via the Frobenius inner product (see Sec.~\ref{sec:global_prefactors_validation_numerics} of the SM). The projected amplitudes $\beta^{[r]}$ ($r \in \{1, 2\}$) are evaluated at $12$ logarithmically spaced coupling ratios $\hat\lambda/\hat\lambda_c \in [0.08,1]$. Dashed lines show the analytical predictions $\beta^{[1]} = \hat{\lambda}/(2\gamma)$ (dark green) and $\beta^{[2]} = \hat{\lambda}^2/(4\gamma^2)$ (light green). Simulations are shown for uniform initial phases, $\kappa=0$ (open squares), and identical initial phases, $\kappa\to\infty$ (filled circles). For each coupling and initial-phase ensemble, $\mathcal{C}^{\mathrm{sim}}$ is estimated across $30$ independent batches, each averaging $1000$ Cauchy--Lorentz natural-frequency realizations with $\gamma=1$. Both initial-phase ensembles closely follow the first- and second-order predictions in the weak-coupling regime, whereas deviations toward $\hat{\lambda}/\hat{\lambda}_c=1$ reflect higher-order contributions beyond the second-order expansion. Error bars denote the standard error of the mean across the $30$ independent batches (smaller than the symbol size where not visible).}
    \label{fig:thm_numerical_validation_on_minimal_motif}
\end{figure}

Equation~\eqref{eq:C_hat_final_main} holds for any initial-phase concentration $\kappa \in [0,\infty)$ (as formulated in Theorem~\ref{thm:persistent_coefficients_supp} of the SM). Numerical simulations in the weak-coupling regime agree with the analytical prediction for both limiting initial-phase ensembles. These correspond to identically aligned phases ($\kappa\to\infty$) and uniformly distributed phases ($\kappa=0$). Figure~\ref{fig:fig1_b} illustrates this numerical convergence on the minimal three-node network motif shown in Fig.~\ref{fig:fig1_a}. This specific network structure is chosen because it isolates indirect structural pathways of length two from direct connections, thereby enabling the validation of the second-order perturbative prefactors without the superposition inherent to closed motifs (as detailed in Sec.~\ref{sec:global_prefactors_validation_numerics} of the SM).

\subsection{Persistent mean-square global coherence}\label{sec:mean_square_coherence}
The analytically predicted correlation matrix also determines the persistent mean-square global coherence. Indeed, the Kuramoto order parameter
\begin{equation}
    Z(t) = R(t)e^{i\Psi(t)} := \frac{1}{N} \sum_{j=1}^{N}e^{i\theta_j(t)}
\end{equation}
satisfies the exact finite-time identity
\begin{equation}\label{eq:U2_identity_main}
    U_2(T;\hat{\lambda}) := \frac{1}{T} \int_0^T R(t)^2\dd t = \frac{1}{N^2} \bm{1}^{\T} C(T;\hat{\lambda}) \bm{1}.
\end{equation}
One can therefore project the second-order correlation prediction onto the persistent mean-square global coherence,
\begin{equation}\label{eq:U2_hat_main}
    \hat{\mathcal{U}}_2 := \frac{1}{N^2} \bm{1}^\T\hat{\mathcal{C}}\bm{1}.
\end{equation}
Thus, the direct, common-input, and directed two-step pathway contributions identified in Eq.~\eqref{eq:C_hat_final_main} also govern the persistent mean-square global coherence (explicit perturbative coefficients $\mathcal{U}_2^{[r]}$ are given in Sec.~\ref{sec:relation_to_order_parameter} of the SM).

For the all-to-all network without self-loops ($K_{jk}=1\;\forall(j,k), j\neq k$), and using the extensive coupling $\lambda = N\hat{\lambda}$, Eq.~\eqref{eq:U2_hat_main} gives, for $N\gg 1$,
\begin{equation}\label{eq:U2_hat_all_to_all_largeN_main}
    \hat{\mathcal{U}}_2^{\mathrm{all-to-all}} \simeq \frac{1}{N} \left[ 1 + \frac{\lambda}{2\gamma} + \frac{\lambda^2}{4\gamma^2} \right].
\end{equation}
This expression reproduces the second-order weak-coupling expansion of Daido's classical subcritical finite-size fluctuation formula~\cite{daido_intrinsic_1990}, recently recovered using a shot-noise approach~\cite{kirillov_collective_2025}.

At finite observation time $\tilde{T} = 2\gamma T$ and $\kappa > 0$, the zeroth-order baseline
\begin{equation}
    \moy{U_2^{[0]}(T)}{\bm{\theta}_0,\bm{\omega}} = \frac{1}{N} + \left(1-\frac{1}{N}\right)\chi_1(\kappa)^2\,\frac{1-e^{-\tilde{T}}}{\tilde{T}}
\end{equation}
further indicates that observing the $\bigO(N^{-1})$ persistent regime of $\moy{U_2(T;\hat{\lambda})}{\bm{\theta}_0,\bm{\omega}}$ requires an observation window exceeding the crossover scale $\tilde{T} \gg N \chi_1(\kappa)^2$ (see Sec.~\ref{sec:relation_to_order_parameter} of the SM).

\subsection{Quantifying the direct structure--correlation correspondence}\label{sec:structure_correlation_correspondence}

The second-order prediction $\hat{\mathcal{C}}$ in Eq.~\eqref{eq:C_hat_final_main} is formally derived in the weak-coupling regime. Its closed-form expression nevertheless provides an analytically tractable candidate for studying the structure--correlation correspondence across a broader coupling range, whose accuracy beyond weak coupling is assessed numerically in Sec.~\ref{sec:numerical_results_and_validations}. In the opposite, strongly phase-locked limit, stationary phase offsets and fluctuations are governed by the Moore--Penrose pseudoinverse of the graph Laplacian~\cite{arenas_synchronization_2008, dorfler_synchronization_2014}, whereas linear-fluctuation and network-communication models similarly express functional correlations through matrix functions or power series of the network structure $K$~\cite{fernandez_galan_how_2008, estrada_communicability_2008, robinson_interrelating_2012, bettinardi_how_2017}. This analogous matrix structure suggests that the low-order structural basis retained by $\hat{\mathcal{C}}$ may remain informative over a coupling range broader than the weak-coupling regime.

Similarly to phase-locked asymptotic descriptions, in which natural-frequency mismatches are compensated by stationary phase offsets~\cite{arenas_synchronization_2008,dorfler_synchronization_2014}, Eq.~\eqref{eq:C_hat_final_main} is governed by the same balance between coupling ($\hat{\lambda}$) and natural-frequency dispersion ($\gamma$). Here, this dependence remains explicit through the effective coupling
\begin{equation}
    \Lambda := \frac{\hat{\lambda}}{\gamma}.
\end{equation}
The resulting family $\hat{\mathcal{C}}(\Lambda;K)$ therefore provides a closed-form framework for analytically characterizing structure--correlation correspondence as a function of $\Lambda$.

For the remainder of this section, an undirected network structure ($K=K^\T$) without self-loops and with nonnegative weights ($K_{jk} \geq 0$) is assumed, although the preceding weak-coupling correlation prediction remains formally applicable to general (directed or signed) matrices $K$. This restriction allows one to formulate the optimal structure--correlation correspondence problem as finding the effective coupling $\Lambda^*$ that minimizes the distance between $K$ and the predicted correlation matrix $\hat{\mathcal{C}}(\Lambda; K)$.

\subsubsection{Frobenius distance and cosine similarity}

To evaluate both the structure--correlation correspondence and the prediction accuracy, two complementary measures based on the Frobenius inner product and norm are defined. For two matrices $X$ and $Y$, the comparison is restricted to off-diagonal entries since the diagonal corresponds to self-correlations. The normalized Frobenius distance is defined as 
\begin{equation}\label{eq:frobenius_distance}
    d_K(X, Y) := \frac{\left\| \off(X) - \off(Y) \right\|_F}{\| \off(K) \|_F},
\end{equation}
for any nontrivial network ($\|K\|_F > 0$), where $\| \off(K) \|_F^{-1}$ acts as the constant normalization factor. Scaling by the norm of $\off(K)=K - \diag(K) \equiv K$ (since $K$ has no self-loops) rather than by that of the correlation matrices prevents the distance function from diverging in the weak-coupling limit, where off-diagonal entries tend to zero. Hereafter, the $K$ subscript is dropped for notational conciseness.

The cosine similarity provides a complementary measure of the matrix alignment independent of the global amplitude. It is defined using the Frobenius inner product as
\begin{equation}\label{eq:cosine_similarity}
    r(X, Y) := \frac{\Tr\big[ \off(X)^\T \off(Y) \big]}{\| \off(X) \|_F \, \| \off(Y) \|_F}.
\end{equation}
Throughout the remainder of this work, the theoretical structure--correlation distance $d(K, \hat{\mathcal{C}})$ is distinguished from its simulated counterpart $d^{\mathrm{sim}} \equiv d(K, \mathcal{C}^{\mathrm{sim}})$. Analogously, evaluating the analytical prediction against the simulated results defines the prediction error $\hat{d} \equiv d(\hat{\mathcal{C}}, \mathcal{C}^{\mathrm{sim}})$ and the prediction cosine similarity $\hat{r} \equiv r(\hat{\mathcal{C}}, \mathcal{C}^{\mathrm{sim}})$.

\subsubsection{Minimizing the distance between network structure and correlations}\label{sec:optimal_coupling}

Structure--correlation correspondence is commonly quantified using scale-invariant measures such as the Pearson correlation or the cosine similarity~\cite{honey_predicting_2009, liegeois_revisiting_2020, legare_structural_2025}. Such measures characterize directional agreement but do not constrain the overall amplitude of the predicted correlations. In particular, because the leading off-diagonal prediction is proportional to $\Lambda K$, its cosine similarity with $K$ approaches unity as $\Lambda\to0^+$, even though the correlation amplitude simultaneously vanishes. Cosine similarity alone therefore does not identify a finite effective coupling scale. The normalized Frobenius distance, by contrast, is sensitive to both the direction and amplitude of the predicted correlation matrix. Its minimization provides a natural least-squares criterion for estimating the effective coupling~\cite{tarantola_inverse_2005}. The existence and selection of the optimizer are established below from the explicit quartic structure of the objective function.

As shown in Sec.~\ref{sec:optimal_sc_fc} of the SM, minimizing the normalized structure--correlation distance is equivalent to minimizing the squared unnormalized Frobenius distance
\begin{equation}\label{eq:g_function_def}
    g(\Lambda) := \left\|\left(\frac{\Lambda}{2}-1\right)K + \frac{\Lambda^2}{4}\off(K^2) \; \right\|_F^2,
\end{equation}
so that the set of optimal effective couplings is $\argmin_{\Lambda\geq 0} g(\Lambda)$. Provided this set contains a single element, the optimal effective coupling is denoted by
\begin{gather}\label{eq:alpha_start_argmin}
    \Lambda^* := \argmin_{\Lambda \geq 0} g(\Lambda).
\end{gather}
 Using the Frobenius inner product $\langle A, B \rangle_F = \Tr(A^\T B)$ and the norm identity $\| M \|^2_F = \Tr(MM^\T)$, the function $g(\Lambda)$ expands as the quartic polynomial in powers of $\Lambda$
\begin{align}\label{eq:distance_frobenius_hautniveau}
    g(\Lambda) = c_4 \Lambda^4 + c_3 \Lambda^3 + c_2 \Lambda^2 + c_1 \Lambda + c_0,
\end{align}
where the constant coefficients are determined by properties of the network structure: $c_4 = \frac{1}{16} \big( \Tr[K^4] - \|\diag(K^2)\|_F^2 \big)$, $c_3 = \frac{1}{4} \Tr[K^3]$, $c_2 = \frac{1}{4}\|K\|_F^2 - \frac{1}{2}\Tr[K^3]$, $c_1 = -\|K\|_F^2$, and $c_0 = \|K\|_F^2$.

For any nontrivial undirected network with nonnegative weights satisfying $\|\off(K^2)\|_F>0$, one has $c_4 = \frac{1}{16}\|\off(K^2)\|_F^2 > 0$ and $c_1 = -\|K\|_F^2 < 0$, whereas $c_3 = \frac{1}{4}\Tr[K^3] \geq 0$ (with equality for triangle-free networks). Regardless of whether $c_3$ vanishes and regardless of the sign of $c_2$, the ordered sequence of nonzero coefficients of $g'(\Lambda) = 4c_4\Lambda^3 + 3c_3\Lambda^2 + 2c_2\Lambda + c_1$ exhibits exactly one sign change. Descartes' rule of signs therefore implies that $g'(\Lambda)$ has a unique positive real root. Since $g'(0) = c_1 < 0$ and $g'(\Lambda)\to+\infty$ as $\Lambda\to+\infty$, this root is the unique global minimizer of $g$ on $\Lambda\geq 0$ and defines $\Lambda^* > 0$, which can be obtained analytically in closed form via Cardano's formula (in the degenerate case $\|\off(K^2)\|_F = 0$, $g(\Lambda)$ reduces to a quadratic with unique minimizer $\Lambda^* = 2$; see Sec.~\ref{sec:optimal_sc_fc} of the SM). By contrast, for signed networks where $\Tr[K^3] < 0$ (implying $c_3 < 0$ and $c_2 > 0$), $g'(\Lambda)$ exhibits three sign changes, so that Descartes' rule no longer guarantees a unique positive real root.

\subsubsection{Structure--correlation correspondence at minimum distance}\label{sec:correspondence_at_minimum_distance}

The optimal effective coupling $\Lambda^*$ defines two complementary characterizations of the second-order correspondence between network structure and phase correlations. The minimum structure--correlation distance $d_{\min}$ quantifies the residual discrepancy after optimization over $\Lambda$, whereas the associated cosine similarity $r_*$ measures the directional agreement between $K$ and the second-order correlation prediction at the same coupling. The quantity $r_*$ is not optimized independently. Indeed, cosine similarity is scale invariant and approaches unity as $\Lambda\to0^+$, where the off-diagonal prediction becomes proportional to $K$ but its amplitude vanishes.
 
\paragraph{Minimum Frobenius distance.}
Substituting the optimal effective coupling $\Lambda^*$ into the normalized off-diagonal Frobenius distance $d(K, \hat{\mathcal{C}})$ yields
\begin{equation}\label{eq:minimal_error_d}
    d_{\min}(K) := \frac{\left\|\left(\frac{\Lambda^*}{2}-1\right)K + \frac{(\Lambda^*)^2}{4}\off(K^2) \; \right\|_F}{\|K\|_F}.
\end{equation}
Here, the coefficients $\{c_n\}_{n=0}^4$ and the corresponding optimal root $\Lambda^*$ are determined solely by invariants of the network structure (such as $\Tr[K^3]$ and $\Tr[K^4]$). Thus, $d_{\min}$ is the lowest distance attainable within the second-order analytical family $\hat{\mathcal C}(\Lambda)$. Its behavior as a lower bound for the full nonlinear dynamics is assessed numerically in Sec.~\ref{sec:numerical_results_and_validations}. 

\paragraph{Associated cosine similarity.}
At the same optimal effective coupling $\Lambda^*$, the associated off-diagonal cosine similarity is
\begin{equation}\label{eq:r_star_exact}
    r_{*}(K) := r\big( K, \hat{\mathcal{C}}(\Lambda^*) \big),
\end{equation}
which provides a scale-independent geometric characterization of the second-order prediction selected by Frobenius-distance minimization. Its closed form shows that the reduction in directional agreement is controlled by the component of the second-order pathway correction $\off(K^2)$ that is not collinear with $K$. For sparse, locally tree-like networks with negligible triangle contributions ($\Tr[K^3]\approx 0$), the associated cosine similarity reduces to
\begin{equation} \label{eq:r_star_tree_like_exact}
    r_*(K) \simeq \left( 1 + \frac{(\Lambda^*)^2}{4} \frac{ \|\off(K^2)\|_F^2 }{ \|K\|_F^2 } \right)^{-1/2} \leq 1.
\end{equation}
In the strictly triangle-free case ($\Tr[K^3]=0$), Eq.~\eqref{eq:r_star_tree_like_exact} is exact, and for a nontrivial network ($\|K\|_F>0$, for which $\Lambda^*>0$) equality holds if and only if $\|\off(K^2)\|_F=0$. Consequently, any nonzero off-diagonal length-two contribution, $\|\off(K^2)\|_F>0$, reduces the cosine similarity strictly below unity. Thus, in this regime, the departure from perfect directional agreement is governed by the relative weight of off-diagonal length-two pathway contributions under the Frobenius norm. The full expression and its geometric interpretation are given in Sec.~\ref{sec:max_cosine_sim} of the SM.

\subsection{Third-order extension and inverse reconstruction}\label{sec:inverse_reconstruction}

Determining the effective coupling $\Lambda^*$ that minimizes the off-diagonal Frobenius distance between $\hat{\mathcal{C}}(\Lambda)$ and $K$ does not, in general, fully eliminate the discrepancy between network structure and phase correlations. Indeed, the length-two contribution in Eq.~\eqref{eq:C_hat_sym_main} implies $d_{\min}(K) > 0$ whenever $\off(K^2)$ is not collinear with $K$. Consequently, direct comparison between connectivity and correlations cannot generally isolate the underlying network structure. A different pattern appears, however, after matrix inversion.

For undirected networks without self-loops under uniform initial phases ($K=K^\T$, $K_{jj}=0$, and $\kappa=0$), the perturbative expansion can be extended to third order (as detailed in Sec.~\ref{sec:third_order} of the SM), yielding
\begin{align}\label{eq:C_le_3_main}
    \hat{\mathcal{C}}_{\le 3}(\Lambda) = \; \I &+ \frac{\Lambda}{2}K + \frac{\Lambda^2}{4}\,\off(K^2)\notag\\
    & + \frac{\Lambda^3}{8}\,\off\Big(K^3 - K\diag(K^2) - \diag(K^2)K\Big).
\end{align}
The inverse of Eq.~\eqref{eq:C_le_3_main} can be expanded order by order in $\Lambda$ using the Neumann series $(\I+A)^{-1} =\I-A+A^2-A^3+\bigO(A^4)$, giving
\begin{equation} \label{eq:C_le_3_inv_main}
	\hat{\mathcal C}_{\leq3}(\Lambda)^{-1} = D_\Lambda^{[3]} - \frac{\Lambda}{2}K + \bigO(\Lambda^4),
\end{equation} 
where $D_\Lambda^{[3]} := \I + \frac{\Lambda^2}{4}\diag(K^2) + \frac{\Lambda^3}{8}\diag(K^3)$ is purely diagonal. As a consequence,
\begin{equation} \label{eq:inverse_reconstruction_third_order_main}
	 \off\left[ \hat{\mathcal C}_{\leq3}(\Lambda)^{-1} \right] = -\frac{\Lambda}{2}K + \bigO(\Lambda^4).
\end{equation}
Thus, although length-two and length-three pathways contribute explicitly to the off-diagonal entries of the persistent correlation matrix, their contributions cancel from its off-diagonal inverse through third order. For $\Lambda > 0$, comparing direct off-diagonal rescaling
\begin{equation}\label{eq:direct_rescaling}
\frac{2}{\Lambda}\,\off\!\left[\hat{\mathcal{C}}_{\leq 3}(\Lambda)\right] = K + \bigO(\Lambda)
\end{equation}
with matrix inversion of the third-order approximation,
\begin{align}\label{eq:inverse_recon_approx_main}
    -\frac{2}{\Lambda}\,\off\!\left[\hat{\mathcal{C}}_{\leq 3}(\Lambda)^{-1}\right] = K + \bigO(\Lambda^3),
\end{align}
shows that, at fixed network size, direct rescaling of $\hat{\mathcal{C}}_{\leq 3}(\Lambda)$ carries an $\bigO(\Lambda)$ reconstruction error, whereas inverting $\hat{\mathcal{C}}_{\leq 3}(\Lambda)$ suppresses indirect-pathway biases through third order and yields an $\bigO(\Lambda^3)$ error.

As detailed in Sec.~\ref{sec:inverse_recon_app} of the SM, this inverse structure coincides with that of the exact $N=2$ Adler correlation matrix, whose inverse equals $D_\Lambda - \frac{\Lambda}{2}K$ for a diagonal matrix $D_\Lambda$ at all couplings, and matches the maximum-entropy precision-matrix form derived from log-determinant maximization~\cite{dempster_covariance_1972, vandenberghe_determinant_1998, rue2005gaussian, smith_network_2011} through $\bigO(\Lambda^3)$. However, the present derivation establishes this off-diagonal cancellation only through third order for $\kappa = 0$, and does not imply that it extends to higher orders of the perturbative expansion. Characterizing higher-order perturbative corrections ($r \geq 4$), extending the third-order analysis to $\kappa > 0$, and assessing the robustness of precision-matrix reconstruction to finite-sample estimation noise, matrix conditioning, and deviations beyond weak coupling lie beyond the scope of the present work.

\section{Numerical results and validations}\label{sec:numerical_results_and_validations}

\begin{figure}[ht]
    \centering
    \includegraphics[width=1.0\columnwidth]{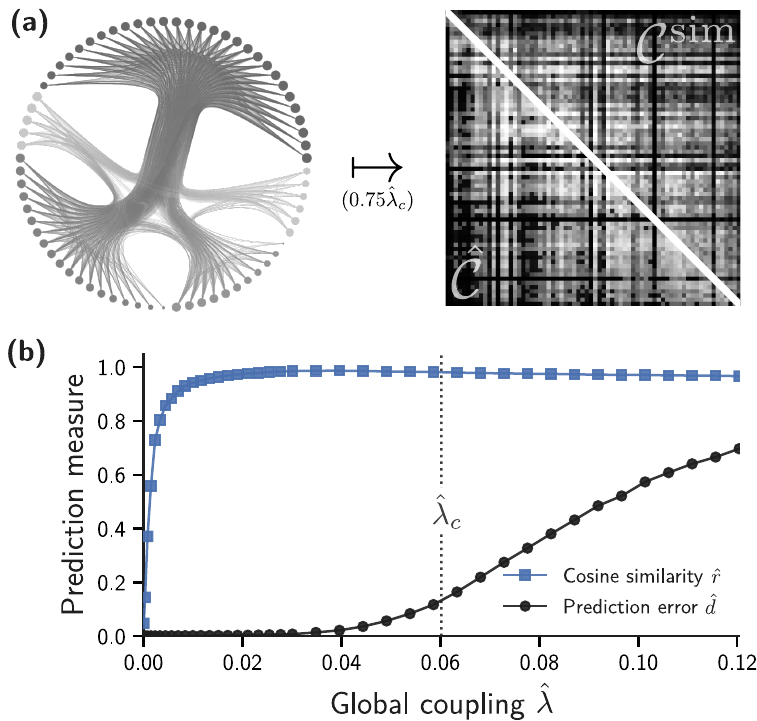}

    \subfloat{\label{fig:fig2_a}}
    \subfloat{\label{fig:fig2_b}}

    \caption{Numerical validation of the second-order prediction on the larval zebrafish connectome. (a)~Left: circular graph representation of the normalized empirical structural connectivity matrix $K$ ($N=70$, $K_{jk} \in [0,1]$; data from Ref.~\cite{legare_structural_2025}). Right: split correlation matrix evaluated at $\hat{\lambda} = 0.75\hat{\lambda}_c$, comparing the simulated correlation matrix $\mathcal{C}^{\mathrm{sim}}$ (upper triangle) with the second-order analytical prediction $\hat{\mathcal{C}}$ (lower triangle), for which $\hat{r} = 0.985$ and $\hat{d} = 0.034$. Both triangles are independently z-scored for visualization, with diagonal entries excluded. (b)~Off-diagonal prediction cosine similarity $\hat{r} = r(\hat{\mathcal{C}}, \mathcal{C}^{\mathrm{sim}})$ (blue squares) and normalized Frobenius prediction error $\hat{d} = d(\hat{\mathcal{C}}, \mathcal{C}^{\mathrm{sim}})$ (black circles) as functions of the global coupling $\hat{\lambda}$ ($\gamma = 1$). The vertical dotted line marks the spectral critical coupling $\hat{\lambda}_c = 0.060$, given for the Cauchy--Lorentz frequency ensemble by $\hat{\lambda}_c = 2\gamma/\rho(K)$, where $\rho(K)$ denotes the spectral radius of $K$~\cite{restrepo_onset_2005}. In the subcritical regime ($\hat{\lambda} < \hat{\lambda}_c$), $\hat{d}$ remains near zero while $\hat{r}$ attains its maximum; above $\hat{\lambda}_c$, $\hat{d}$ increases monotonically as higher-order contributions ($r \ge 3$) become non-negligible, while $\hat{r}$ remains above $0.95$ across the coupling range shown.}
    \label{fig:fig2_example_application}
\end{figure}

\begin{figure*}[tbp]
    \centering
    \includegraphics[width=1.0\textwidth]{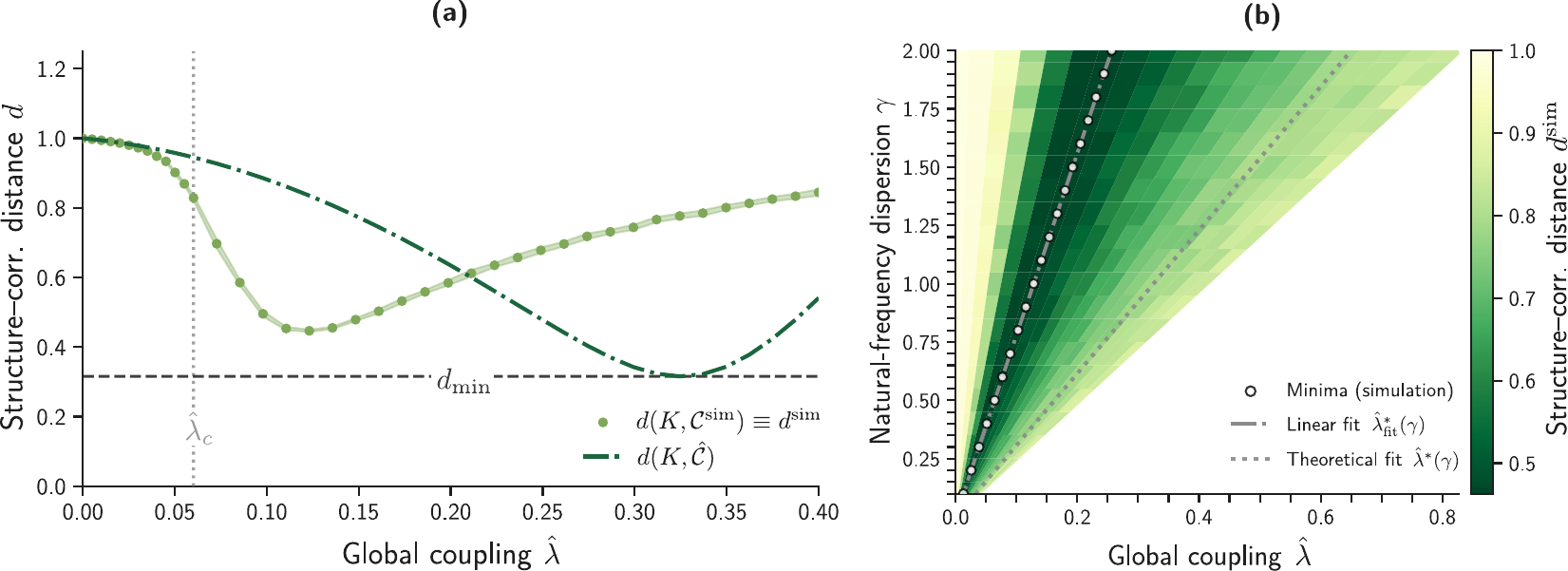}

    \subfloat{\label{fig:fig3_a}}
    \subfloat{\label{fig:fig3_b}}
    
    \caption{Structure--correlation distance as a function of the global coupling and the natural-frequency dispersion. (a)~Structure--correlation distance as a function of the global coupling $\hat{\lambda}$ ($\gamma = 1$). The theoretical structure--correlation distance $d(K, \hat{\mathcal{C}})$ (dark green, dash-dotted) and the simulated distance $d(K, \mathcal{C}^{\mathrm{sim}}) \equiv d^{\mathrm{sim}}$ (light green, circles) coincide in the weak-coupling regime ($\hat{\lambda} \ll \hat{\lambda}_c$). Beyond the spectral critical coupling $\hat{\lambda}_c$ (vertical gray dotted line)~\cite{restrepo_onset_2005}, the simulated distance reaches a finite minimum $d_{\min}^{\mathrm{sim}}$ lying above the second-order analytical minimum $d_{\min} = 0.312$ (horizontal gray dashed line). (b)~Scale invariance of the structure--correlation distance across the $(\hat{\lambda}, \gamma)$ parameter space, where the colormap encodes $d^{\mathrm{sim}}$. The simulated minima follow the linear scaling $\hat{\lambda}_{\min}^{\mathrm{sim}} = \Lambda_{\mathrm{fit}}^*\gamma$, with $\Lambda_{\mathrm{fit}}^* = 0.128$ and $R^2 = 1.00$. The dotted line shows the second-order prediction $\hat{\lambda}^* = \Lambda^*\gamma$, with $\Lambda^* = 0.325$.}
    \label{fig:reconstruction_error_zf_SC}
\end{figure*}

To validate the analytical predictions, numerical integrations of the equations of motion in Eq.~\eqref{eq:kuramoto} are performed. For each network structure $K$, the simulation protocol consists of a nested sweep over the global coupling $\hat{\lambda}$ and independent realizations of the natural frequencies $\bm\omega$ and initial phases $\bm\theta_0$. The resulting finite-time correlation matrices are averaged over the prescribed ensembles to obtain the simulated estimate $\mathcal{C}^{\mathrm{sim}}$ of the persistent correlation matrix (see Sec.~\ref{sec:numerics} of the SM for details). Initial phases are sampled from the uniform-phase limit $\kappa=0$. As illustrated in Fig.~\ref{fig:fig1_b}, simulations from both limiting initial-phase ensembles, $\kappa=0$ and $\kappa\to\infty$, approach the same persistent prediction as the observation time increases, consistent with the analytical vanishing of initialization-dependent transient contributions.

Unless otherwise specified (as in the $(\hat{\lambda}, \gamma)$ sweep of Fig.~\ref{fig:fig3_b}), $\gamma=1$ is fixed, an initial transient of duration $T_{\mathrm{disc}}=200$ is discarded, and the time-averaged cosines of the phase differences are evaluated over $t\in[T_{\mathrm{disc}}, T_{\mathrm{disc}} + T] = [200,1000]$. Based on the finite-time criterion derived in Sec.~\ref{sec:finite_integration_time_criterion} of the SM ($T_{\min}\simeq(2\gamma\epsilon_T)^{-1}$ for $\epsilon_T\ll 1$), choosing $T = 800$ at $\gamma=1$ provides a conservative upper bound of $\epsilon_T\simeq 6.3\times10^{-4}$ on the first-order relative finite-time bias, while also reducing finite-sample fluctuations.

\subsection{Validation on an empirical zebrafish connectome}\label{sec:zf_validation}
\subsubsection{Prediction accuracy}

To assess the accuracy of the analytical prediction, the structural connectome of the larval zebrafish is used as the underlying network structure~\cite{legare_structural_2025}. This empirical network constitutes a nontrivial topological benchmark, characterized by dense local substructures that are typically absent in standard random graph models such as Erdős--Rényi networks (a visualization of the associated matrix $K$ is provided in Sec.~\ref{sec:zf_visualization} of the SM). The Kuramoto dynamics are then numerically integrated to obtain the simulated correlation matrix $\mathcal{C}^{\mathrm{sim}}$.

Figure~\ref{fig:fig2_a} shows quantitative agreement between the predicted and simulated correlation matrices at $\hat{\lambda} = 0.75\hat{\lambda}_c$, with a prediction cosine similarity of $\hat{r} = 0.985$ and a prediction error of $\hat{d} = 0.034$. This agreement is further corroborated in Fig.~\ref{fig:fig2_b}, where $\hat{r}$ remains on a high plateau across the coupling range shown.
The extent of this plateau indicates that the weak-coupling prediction $\hat{\mathcal{C}}$ remains an informative surrogate for characterizing the structure--correlation correspondence beyond its immediate asymptotic regime.

\subsubsection{Structure--correlation distance} 

To systematically assess the interplay between the global coupling and the dispersion of natural frequencies, Fig.~\ref{fig:reconstruction_error_zf_SC} presents the structure--correlation distance across the $(\hat{\lambda}, \gamma)$ parameter space. First, Fig.~\ref{fig:fig3_a} shows a global-coupling sweep at fixed natural-frequency dispersion $\gamma = 1$. The theoretical structure--correlation distance $d(K, \hat{\mathcal{C}})$ agrees closely with its simulated counterpart $d^{\mathrm{sim}}$ in the weak-coupling regime ($\hat{\lambda} \ll \hat{\lambda}_c$). As the coupling approaches and exceeds the spectral critical coupling $\hat{\lambda}_c$, higher-order contributions not captured by the second-order expansion cause the theoretical and simulated distances to diverge. Throughout this sweep, $d^{\mathrm{sim}}$ remains above the second-order analytical minimum $d_{\min}(K)$ given by Eq.~\eqref{eq:minimal_error_d}.

Figure~\ref{fig:fig3_b} shows that the simulated minimizing couplings $\hat{\lambda}_{\min}^{\mathrm{sim}}$ exhibit a linear dependence on the dispersion parameter $\gamma$, consistent with the scaling relation $\hat{\lambda}^* = \Lambda^*\gamma$ dictated by the effective coupling $\Lambda = \hat{\lambda}/\gamma$. However, a quantitative discrepancy separates the theoretical slope ($\Lambda^* = 0.325$) from the fitted empirical slope ($\Lambda_{\mathrm{fit}}^* = 0.128$). This overestimation of the optimal effective coupling stems from the second-order truncation of the perturbative expansion. In the full nonlinear dynamics, higher-order contributions ($r\geq3$), including multi-step pathways of length greater than two and nonlinear saturation effects, lead to a steeper growth of pairwise correlations and of their structural departure from $K$ with $\hat{\lambda}$, shifting the minimum $d_{\min}^{\mathrm{sim}}$ to a smaller coupling than predicted by the truncated family $\hat{\mathcal{C}}(\Lambda)$. Despite this quantitative shift as third- and higher-order corrections ($r \geq 3$) become non-negligible at stronger coupling, the second-order theory captures the linear scaling between coupling and frequency dispersion.

\subsection{Assessment of the second-order analytical minimum \texorpdfstring{$d_{\min}$}{d\_min} across diverse networks}\label{sec:lower_bound_across_empirical_networks}

\begin{figure}[t]
    \centering
    \includegraphics[width=0.85\columnwidth]{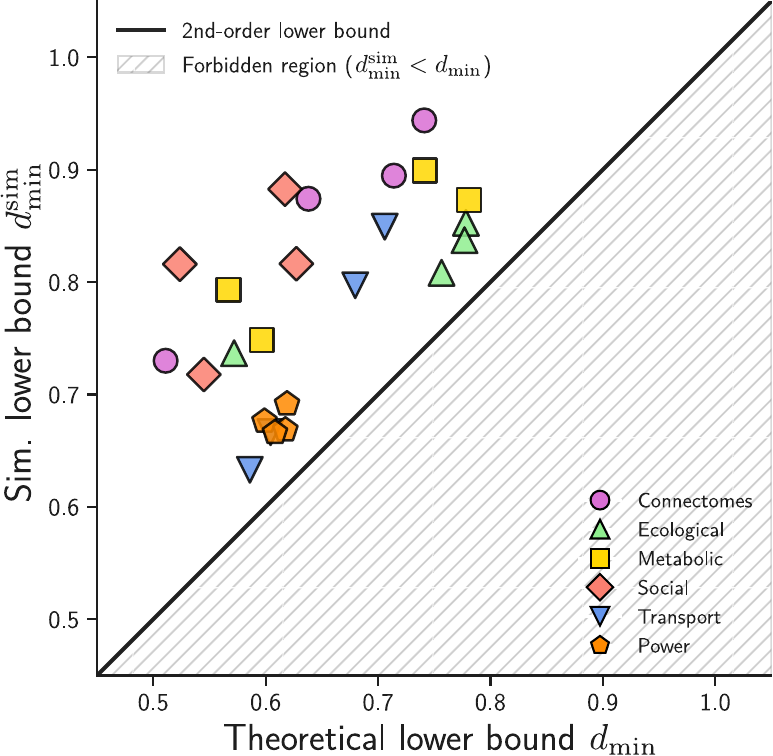}
    \caption{Numerical assessment of $d_{\min}$ as a candidate lower bound on the structure--correlation distance across empirical networks. Simulated minimum structure--correlation distance $d_{\min}^{\mathrm{sim}} :=\min_{\hat{\lambda}}d^{\mathrm{sim}}(\hat{\lambda})$ versus the network-dependent second-order analytical minimum $d_{\min}$ across 24 empirical networks spanning six domains (compiled primarily from Ref.~\cite{thibeault_low_rank_2024}; see Table~\ref{tab:empirical_networks} of the SM). The solid black line indicates $d_{\min}^{\mathrm{sim}}=d_{\min}$, and the hatched area marks the region $d_{\min}^{\mathrm{sim}}<d_{\min}$ lying below the second-order analytical minimum. Simulated minima are obtained from numerical integrations averaged over $50$ independent realizations of natural frequencies drawn from a Cauchy--Lorentz distribution ($\gamma=1$) and uniform initial phases ($\kappa=0$). To mitigate finite-sampling fluctuations when locating the minimum, each profile $d^{\mathrm{sim}}(\hat{\lambda})$ is smoothed with a second-order Savitzky--Golay filter prior to extracting $d_{\min}^{\mathrm{sim}}$.}
    \label{fig:fig4_d_min_scatter_empirical}
\end{figure}

To ensure a consistent comparison across highly heterogeneous empirical systems, standardized binarization and filtering procedures are applied. Table~\ref{tab:empirical_networks} of the SM details the network properties of the 24 empirical networks before and after these preprocessing steps (comprising global thresholding, density-based filtering, and disparity filtering~\cite{serrano_extracting_2009}). These steps place all networks on a consistent analytical basis despite their different acquisition protocols and weight normalizations. In particular, whereas the larval zebrafish connectome is evaluated in its normalized weighted form in Figs.~\ref{fig:fig2_example_application}--\ref{fig:reconstruction_error_zf_SC} ($d_{\min} = 0.312$), it is binarized and density-filtered in Fig.~\ref{fig:fig4_d_min_scatter_empirical} ($d_{\min} = 0.511$) to match the rest of the empirical cohort. Figure~\ref{fig:fig_prediction_measures_empirical_networks} of the SM reports the corresponding profiles of the off-diagonal prediction error $\hat{d}=d(\hat{\mathcal{C}}, \mathcal{C}^{\mathrm{sim}})$ and prediction cosine similarity $\hat{r}=r(\hat{\mathcal{C}}, \mathcal{C}^{\mathrm{sim}})$ as functions of the global coupling ratio $\hat{\lambda}/\hat{\lambda}_c$.

As shown in Fig.~\ref{fig:fig4_d_min_scatter_empirical}, all 24 empirical networks satisfy $d_{\min}^{\mathrm{sim}} > d_{\min}$, remaining outside the region $d_{\min}^{\mathrm{sim}} < d_{\min}$ lying below the second-order analytical minimum, with transport and power-grid networks lying closest to the analytical boundary $d_{\min}^{\mathrm{sim}} = d_{\min}$. This empirical analysis is complemented in Fig.~\ref{fig:d_min_synthetic_scatter} of the SM by a controlled evaluation across three canonical synthetic graph families at fixed mean degree: Watts--Strogatz networks~\cite{watts_collective_1998}, stochastic block models~\cite{holland_stochastic_1983}, and scale-free graphs~\cite{goh_universal_2001, chung_connected_2002}. Across all synthetic realizations, the simulated minima similarly satisfy $d_{\min}^{\mathrm{sim}} > d_{\min}$ and occupy distinct, model-dependent regions of the $(d_{\min}, d_{\min}^{\mathrm{sim}})$ plane as their structural parameters are varied.

\section{Discussion and conclusions}

On a fixed finite Kuramoto network with general connectivity, pairwise phase correlations can be predicted at weak coupling without explicitly solving for individual trajectories. The perturbative expansion separates three contributions to the ensemble-averaged correlations. Direct connections enter at first order through $K+K^\T$. At second order, two oscillators can respond to a common input ($KK^\T$), or one can influence the other along a directed path of length two ($K^2+(K^2)^\T$). Both indirect contributions arise from dyadic interactions and require no polyadic coupling~\cite{skardal_higher_2020,su_distinguishing_2025}.

The common-input term recalls correlations between drifting oscillators exposed to a fluctuating common field~\cite{peter_microscopic_2019} and between nearby passive oscillators on a nonlocally coupled ring~\cite{pikovsky_chimeras_2021}. Those studies measure the magnitude of complex phase coherence. The signed phase correlation considered here averages the cosine of the phase difference and distinguishes preferential alignment from opposition. Network walks likewise connect motifs to covariances in linear stochastic networks~\cite{schwarze_motifs_2021} and to dispersion about synchrony~\cite{lizier_analytic_2023}. Predicting correlations pair by pair complements descriptions of collective fluctuations and dynamics~\cite{crawford_amplitude_1994,strogatz_kuramoto_2000,hildebrand_kinetic_2007,ott_low_2008,pikovsky_dynamics_2015,buendia_mesoscopic_2025,gast_multi_ensemble_2026} because their average over all ordered pairs, including the diagonal, gives the mean-square global coherence. For global coupling and large but finite $N$, its leading $1/N$ term agrees through second order in coupling with the subcritical fluctuation formula~\cite{daido_intrinsic_1990,kirillov_collective_2025}.

For the finite-time coefficients, averaging over the Cauchy--Lorentz natural frequencies damps oscillatory factors through the characteristic function, while averaging over independent von Mises initial phases sets the initial moments. After these averages, the long-time limits of the first- and second-order coefficients are insensitive to how narrowly the initial phases cluster. At fixed coupling, the existence of a long-time limit of the exact ensemble mean and its asymptotic agreement with these coefficients remain separate questions. In finite observations, transients and sampling fluctuations can obscure the smaller indirect correlations (see Sec.~\ref{sec:finite_time_coefficients_supp} and Fig.~\ref{fig:fig_prediction_measures_empirical_networks} of the SM).

On the zebrafish connectome, the cosine similarity between predicted and simulated correlations remains high beyond weak coupling even as the prediction error grows (Fig.~\ref{fig:fig2_example_application}). The relative pattern across pairs is more robust than the predicted amplitudes. Across the empirical networks, larger values of $\eta_{>2}(K)$, an exploratory spectral indicator of the weight of higher matrix powers, tend to accompany faster error growth and lower or shorter similarity plateaus (Eq.~\eqref{eq:spectral_tail_indicator} and Fig.~\ref{fig:fig_prediction_measures_empirical_networks} of the SM). Longer paths and local phase locking within modules~\cite{arenas_synchronization_2006,gomez_gardenes_paths_2007,arenas_synchronization_2008} may play a role, as might Griffiths regimes in heterogeneous networks~\cite{munoz_griffiths_2010,moretti_griffiths_2013,villegas_frustrated_2014,buendia_broad_2022}. Identifying which connectivity properties govern accuracy as coupling increases remains an open problem.

Pattern and amplitude also matter when comparing correlations with the connectivity itself. For an undirected network without self-loops and with nonnegative weights, very weak coupling produces off-diagonal correlations nearly proportional to $K$, but too small in amplitude to match its weights. Stronger coupling also amplifies indirect contributions. Minimizing the normalized off-diagonal Frobenius distance $d(K,\hat{\mathcal C})$ within the second-order family selects the optimal effective coupling $\Lambda^*$, and $r_*$ is the cosine similarity evaluated there. At fixed connectivity and normalization, compensating for greater frequency dispersion requires proportionately stronger coupling, $\hat\lambda^*=\gamma\Lambda^*$. The zebrafish simulations exhibit this proportionality with a different slope. On the sampled coupling grids, the simulated minima exceed the analytical minima for all 24 empirical networks and for the three synthetic families examined. The origin of the gap and whether this ordering holds more generally remain open.

Network connectivity is identifiable from correlations if, under fixed dynamics, distinct admissible connectivities give distinct correlation matrices~\cite{liegeois_revisiting_2020,rodrigues_prediction_2026}. The real symmetric correlation matrix has fewer independent off-diagonal entries than a general directed connectivity matrix. For undirected networks the counts agree, but this alone does not establish injectivity. Matrix inversion gives a perturbative reconstruction rule for symmetric $K$ without self-loops. Suppose the initial phases are independent and uniform, and the natural frequencies are independent draws from a common Cauchy--Lorentz law of half-width $\gamma$, independent of the phases. In the inverse of the series of persistent coefficients, indirect contributions cancel off the diagonal through third order, leaving $-\Lambda K/2$, where $\Lambda=\hat\lambda/\gamma$. Estimating absolute weights this way requires a known nonzero $\Lambda$. The exact precision matrix is the inverse of the long-time ensemble mean, when defined. For two symmetrically coupled oscillators, its off-diagonal entries equal $-\Lambda K/2$ at all couplings. The cubic result alone gives no error bound for larger networks or single recordings, nor does it account for the sensitivity of matrix inversion to finite-sample estimation noise and matrix conditioning. Inference from equilibrium phase samples~\cite{cadieu_phase_2010} or time-ordered signals~\cite{matsuki_network_2025} uses different information.

Determining which higher-order coefficients exist for a given connectivity, and how they depend on the frequency and initial-phase distributions, could help identify classes of networks on which correlations uniquely determine connectivity. Matching those coefficients to the exact long-time dynamics could yield error bounds for prediction and approximate reconstruction. A complementary question is how much of the dynamics must be retained to predict a given observable. The pairwise coefficients provide a benchmark for connectivity-based dimension reductions~\cite{laurence_spectral_2019,vegue_dimension_2023}. Since the Fourier hierarchy already propagates phase observables, a Dyson expansion of the Koopman evolution operator could identify the modes needed for a given pair. Invariants and partial integration are available for particular networks~\cite{thibeault_kuramoto_2025,thibeault_operator_theoretic_2026}, as are exact trajectories for three identical globally coupled oscillators~\cite{taga_global_2026}. Whether the relevant modes admit a finite-dimensional closure for general connectivity remains open.

For directed networks, averaging the complex phase factor $e^{i(\theta_j-\theta_k)}$ over the same time window and ensemble preserves a second observable. Its antisymmetric imaginary part distinguishes opposite phase lags. Whether these lags help identify edge directions remains open~\cite{gilson_estimation_2016,seguin_inferring_2019,sipes_gene_2026,cionca_directed_2026}. This observable could clarify the effects of signed weights or of phase-lagged coupling in Kuramoto--Sakaguchi dynamics~\cite{sakaguchi_soluble_1986}. Predicting the response to changes in connectivity could also inform efforts to control correlation patterns~\cite{menara_functional_2022}.

At weak coupling, separating direct from indirect contributions explains how a finite network can sustain correlations between oscillators with no direct connection. For undirected networks with uniform initial phases, the cancellation of indirect contributions through third order in the perturbative inverse isolates the direct weights up to a common scale. This suggests how to approach the broader question of when pairwise phase correlations identify network connectivity.

\begin{acknowledgments}
A.P.L. acknowledges financial support from the Fonds de recherche du Québec (\href{https://doi.org/10.69777/2010560}{10.69777/2010560}), the UNIQUE Centre (excellence scholarship), the Centre interdisciplinaire en modélisation mathématique de l'Université Laval (interdisciplinary scholarship), and the Byron~T. Darling excellence scholarship. A.P.L. also wishes to thank B.~Claveau and V.~Thibeault for supportive and helpful feedback throughout this project, as well as É.~Villemure and S.~Gravel for kindly hosting several work retreats in Saint-Ferréol-les-Neiges. The authors express their gratitude to P.~De~Koninck's team for a fruitful collaboration over recent years. This work was supported by the Fonds de recherche du Québec---Nature et technologies (N.D., P.D.) and the Natural Sciences and Engineering Research Council of Canada (N.D., P.D.).
\end{acknowledgments}

\section*{Data availability}

All empirical network datasets analyzed in this study are obtained from previously published studies and public repositories, compiled primarily from Refs.~\cite{thibeault_low_rank_2024, legare_structural_2025} (see Table~\ref{tab:empirical_networks} of the SM for individual sources). All simulated data and numerical results supporting the findings of this study can be reproduced using the open-source simulation package SIMBA~\cite{simba_2026}, released under the MIT license and publicly available through GitHub and an archived Zenodo release.

\section*{Declaration of AI usage}

All analytical derivations were performed by hand and all theoretical arguments, mathematical proofs and scientific conclusions were developed exclusively by the authors from 2023 to 2026. Standard generative artificial intelligence tools (Gemini and ChatGPT) were used for technical assistance with LaTeX formatting and the review of simulation code.

\bibliography{references}


\clearpage
\onecolumngrid
\pdfbookmark[0]{Supplementary Material}{sm}

\begin{center}
    \textbf{\large Supplementary Material: Analytical prediction of correlations from connectivity in phase-oscillator networks} \\[0.6em]
    \textnormal{Arthur P. Légaré, Antoine Légaré, Nicolas Doyon, and Patrick Desrosiers}
\end{center}
\vspace{1.2em}

\setcounter{section}{0}
\setcounter{equation}{0}
\setcounter{figure}{0}
\setcounter{table}{0}
\setcounter{proposition}{0}
\setcounter{lemma}{0}
\setcounter{remark}{0}
\setcounter{conjecture}{0}
\setcounter{theorem}{0}
\setcounter{corollary}{0}

\renewcommand{\thesection}{\Roman{section}}
\renewcommand{\theequation}{S\arabic{equation}}
\renewcommand{\thefigure}{S\arabic{figure}}
\renewcommand{\thetable}{S\arabic{table}}

\renewcommand{\theHsection}{SM.\arabic{section}}
\renewcommand{\theHequation}{SM.\arabic{equation}}
\renewcommand{\theHfigure}{SM.\arabic{figure}}
\renewcommand{\theHtable}{SM.\arabic{table}}

\noindent This Supplementary Material is organized as follows:
\begin{itemize}
    \itemsep0em 
    \item \textit{Fourier--Duhamel expansion:} Derivation of the differential Fourier-mode hierarchy, its perturbative Duhamel recursion, and explicit mode expansions through second order (Sec.~\ref{sec:fourier_hierarchy}).
    \item \textit{Natural-frequency ensemble averaging, zero-mode selection, and finite-time coefficients:} Justification of the finite-time Fubini exchange, proof of exponential decay for nonclosing mode sequences, exact finite-time and persistent correlation coefficients, equivalence with sinusoidal coactivity, relation to the mean-square global coherence, exact two-oscillator Adler solution, and demonstration of the non-commutativity of the $T\to\infty$ limit with natural-frequency averaging (Sec.~\ref{sec:path_classification_supp}).
    \item \textit{Minimum structure--correlation distance:} Analytical derivations of the optimal effective coupling $\Lambda^*$, minimum structure--correlation distance $d_{\min}$, and associated cosine similarity $r_*$ (Sec.~\ref{sec:optimal_sc_fc}).
    \item \textit{Third-order persistent correlations:} Derivation of the third-order persistent correlation coefficient $\mathcal{C}^{[3]}$ for undirected networks without self-loops and uniform initial phases via the Fourier--Duhamel recursion (Sec.~\ref{sec:third_order}).
    \item \textit{Precision-matrix closure and inverse reconstruction:} Variational direct closure and closed-form inverse precision-matrix relation for undirected networks, exact $N=2$ validation, order-by-order perturbative consistency through third order, and variational well-posedness via log-determinant optimization (Sec.~\ref{sec:inverse_recon_app}).
    \item \textit{Numerical methods and validations:} Finite observation-time criterion, simulation protocol, and Frobenius-projection validation of the global scaling prefactors (Sec.~\ref{sec:numerics}).
    \item \textit{Empirical and synthetic networks:} Larval zebrafish connectome visualization, preprocessing and properties of the 24 empirical networks, prediction accuracy via $\eta_{>2}(K)$, and synthetic-network assessment of $d_{\min}$ (Sec.~\ref{sec:empirical_networks}).
    \item \textit{Supporting code:} Standalone Python functions for evaluating the structure--correlation metrics $(\Lambda^*, d_{\min}, r_{*})$ and the second-order predictions $\hat{\mathcal{C}}$ and $\hat{\mathcal{U}}_2$ (Sec.~\ref{sec:supporting_code}).
\end{itemize}

\section{Fourier--Duhamel expansion}\label{sec:fourier_hierarchy}
\subsection{Model, statistical ensemble, and characteristic functions}\label{sec:kuramoto_dynamics}
We consider a finite directed network of $N \geq 2$ coupled phase oscillators governed by the deterministic Kuramoto dynamics~\cite{kuramoto_chemical_1984, acebron_kuramoto_2005, arenas_synchronization_2008},
\begin{equation}\label{eq:kuramoto_supp}
    \dv{\theta_j}{t} = \omega_j + \hat{\lambda}\sum_{l=1}^N K_{jl}\sin\big(\theta_l - \theta_j\big), \qquad \theta_{0j} := \theta_j(0), \qquad \hat{\lambda} := \frac{\lambda}{N},
\end{equation}
where $\hat{\lambda} \in \mathbb{R}_{\geq 0}$ is the global coupling parameter, $\lambda = N\hat{\lambda}$ is the unnormalized (extensive) coupling parameter, $\theta_j(t) \in \mathbb{R}$ is the phase of oscillator $j \in \{1, \dots, N\}$, $\omega_j \in \mathbb{R}$ is its natural frequency, and $K \in \mathbb{R}^{N\times N}$ is the structural connectivity matrix with zero diagonal ($K_{jj} = 0$). Both $N$ and $K$ are held fixed. For any fixed natural-frequency realization $\bm{\omega} = [\omega_1, \dots, \omega_N]^\T$ and structural connectivity matrix $K$, the right-hand side of Eq.~\eqref{eq:kuramoto_supp} is smooth and globally Lipschitz on $\mathbb{R}^N$ with respect to the $\ell_\infty$ norm, with Lipschitz constant $L_F = 2|\hat{\lambda}|\|K\|_\infty$ (where $\|K\|_\infty := \max_j \sum_{l=1}^N |K_{jl}|$). Consequently, the initial value problem admits a unique global solution $\bm{\theta}(t;\hat{\lambda})$ on any finite time interval $[0,T]$, which is infinitely differentiable with respect to $\hat{\lambda}$.

The initial phases $\bm{\theta}_0 = [\theta_{01}, \dots, \theta_{0N}]^\T$ and natural frequencies $\bm{\omega}$ are drawn independently from the factorized joint probability density $P(\bm{\theta}_0, \bm{\omega}) = \prod_{l=1}^N \rho_\kappa(\theta_{0l})\rho(\omega_l)$, where
\begin{equation}\label{eq:laws_supp}
    \rho_{\kappa}(\theta_{0l}) = \frac{e^{\kappa\cos(\theta_{0l}-\mu_0)}}{2\pi I_0(\kappa)}, \qquad
    \rho(\omega_l) = \frac{\gamma}{\pi\big[(\omega_l - \omega_c)^2 + \gamma^2\big]},
\end{equation}
with common initial-phase location $\mu_0 \in [0,2\pi)$, concentration $\kappa \in [0,\infty)$ (where $\kappa = 0$ yields the uniform distribution, while the distribution converges in the limit $\kappa \to \infty$ to the identical-phase point mass $\delta(\theta_{0l}-\mu_0)$ with $\chi_m(\infty) = 1$), natural-frequency center $\omega_c \in \mathbb{R}$, and half-width dispersion $\gamma > 0$.

\begin{lemma}[characteristic functions of the prescribed ensembles]\label{lem:char_functions_supp}
    For any integer mode vector $\bm{m} = [m_1, \dots, m_N]^\T \in \mathbb{Z}^N$ and any real vector of signed exposure times $\bm{\tau} = [\tau_1, \dots, \tau_N]^\T \in \mathbb{R}^N$, the joint characteristic functions of the initial-phase and natural-frequency ensembles are
    \begin{align}
        \moy{e^{i\bm{m}^\T \bm{\theta}_0}}{\bm{\theta}_0} &= e^{i\mu_0\sum_{l=1}^N m_l}\prod_{l=1}^N \chi_{m_l}(\kappa), \qquad \chi_m(\kappa) := \frac{I_{|m|}(\kappa)}{I_0(\kappa)}, \label{eq:phase_char_supp}\\
        \moy{e^{i\bm{\tau}^\T \bm{\omega}}}{\bm{\omega}} &= e^{i\omega_c\sum_{l=1}^N \tau_l - \gamma\|\bm{\tau}\|_1}, \qquad \|\bm{\tau}\|_1 := \sum_{l=1}^N |\tau_l|. \label{eq:freq_char_supp}
    \end{align}
    Hereafter, we abbreviate $\chi_m \equiv \chi_m(\kappa)$ whenever the dependence on $\kappa$ is unambiguous.
\end{lemma}

\begin{proof}
    Since the components of $\bm{\theta}_0$ are independent and identically distributed (i.i.d.), $\moy{e^{i\bm{m}^\T\bm{\theta}_0}}{\bm{\theta}_0} = \prod_{l=1}^N \moy{e^{im_l\theta_{0l}}}{\theta_{0l}}$. Changing variables to $\psi = \theta_{0l} - \mu_0 \in [-\pi,\pi]$ gives $\moy{e^{im_l\theta_{0l}}}{\theta_{0l}} = e^{im_l\mu_0}\moy{e^{im_l\psi}}{\psi}$. Because $\rho_\kappa(\mu_0+\psi)$ is an even function of $\psi$, the odd imaginary part $\sin(m_l\psi)$ integrates to zero on $[-\pi,\pi]$, while the even real part $\cos(m_l\psi)$ yields the modified Bessel function $I_{|m_l|}(\kappa) = \frac{1}{2\pi}\int_{-\pi}^\pi e^{\kappa\cos\psi}\cos(m_l\psi)\dd\psi$. Hence $\moy{e^{im_l\theta_{0l}}}{\theta_{0l}} = e^{im_l\mu_0}I_{|m_l|}(\kappa)/I_0(\kappa) \equiv e^{im_l\mu_0}\chi_{m_l}(\kappa)$, proving Eq.~\eqref{eq:phase_char_supp}.
    Similarly, for each independent component $\omega_l$, evaluating the Fourier transform of the Cauchy--Lorentz density yields $\moy{e^{i\tau_l\omega_l}}{\omega_l} = \int_{\mathbb{R}}e^{i\tau_l\omega_l}\rho(\omega_l)\dd\omega_l = e^{i\omega_c\tau_l - \gamma |\tau_l|}$, whose product over $l=1,\dots,N$ gives Eq.~\eqref{eq:freq_char_supp}.
\end{proof}

In particular, whenever the exposure vector has zero component sum, $\bm{1}^\T\bm{\tau} = \sum_{l=1}^N \tau_l = 0$, Eq.~\eqref{eq:freq_char_supp} reduces to the purely real exponential damping law
\begin{equation}\label{eq:freq_char_zero_sum_supp}
    \moy{ e^{i\bm{\tau}^\T\bm{\omega}} }{\bm{\omega}} = e^{-\gamma\|\bm{\tau}\|_1}.
\end{equation}

\subsection{Pairwise cosine correlation and exact differential Fourier hierarchy}\label{sec:exact_hierarchy_derivation_supp}
To relate pairwise phase correlations to the structural connectivity matrix $K$, we consider for any pair of oscillators $(j,k)$ and finite observation time $T > 0$ the finite-time correlation matrix
\begin{equation}\label{eq:cosine_obs_def_supp}
    C_{jk}(T;\hat{\lambda}) := \frac{1}{T}\int_0^T \cos\big(\theta_j(t;\hat{\lambda}) - \theta_k(t;\hat{\lambda})\big)\dd t.
\end{equation}
Each phase can be represented by the planar unit vector
\begin{equation}
    \bm{u}_j(t) = (\cos\theta_j(t), \sin\theta_j(t))^\T,
\end{equation}
allowing Eq.~\eqref{eq:cosine_obs_def_supp} to be equivalently written as
\begin{equation}
    C_{jk}(T;\hat{\lambda}) = \frac{1}{T}\int_0^T \bm{u}_j(t)^\T \bm{u}_k(t)\dd t.
\end{equation}
Thus, $C(T; \hat{\lambda})$ is the time average of a family of Gram matrices. It is therefore symmetric and positive semidefinite, as well as invariant under global phase rotations. It also satisfies $C_{ll}(T;\hat{\lambda}) = 1$ and $C_{jk}(T;\hat{\lambda}) \in [-1,1]$ at all observation times $T > 0$. Equation~\eqref{eq:cosine_obs_def_supp} can be expanded perturbatively in powers of the global coupling $\hat{\lambda}$ at fixed $T$ and $\bm{\omega}$,
\begin{equation}\label{eq:C_taylor_def_supp}
    C_{jk}(T;\hat{\lambda}) = C_{jk}^{[0]}(T) + \hat{\lambda}C_{jk}^{[1]}(T) + \hat{\lambda}^2 C_{jk}^{[2]}(T) + \bigO_T(\hat{\lambda}^3),
\end{equation}
where the coefficients are defined by
\begin{equation}
    C_{jk}^{[r]}(T) := \frac{1}{r!}\eval{\pdv[r]{C_{jk}(T;\hat{\lambda})}{\hat{\lambda}}}_{\hat{\lambda}=0}.
\end{equation}
Because $\cos(\theta_j - \theta_k) = \Re\big\{e^{i(\theta_j - \theta_k)}\big\}$, averaging Eq.~\eqref{eq:cosine_obs_def_supp} over the initial phases $\bm{\theta}_0$ leads us to introduce, at fixed natural frequencies $\bm{\omega}$, the general family of initial-phase-averaged Fourier modes for any integer index vector $\bm{m} = [m_1,\dots,m_N]^\T \in \mathbb{Z}^N$:
\begin{equation}\label{eq:mode_def_supp}
    \mathcal{F}_{\bm{m}}(t \mid \bm{\omega}; \hat{\lambda}) := \moy{e^{i\bm{m}^\T\bm{\theta}(t;\hat{\lambda})}}{\bm{\theta}_0},
\end{equation}
with perturbative coefficients defined by
\begin{equation}\label{eq:mode_extract_def_supp}
    \mathcal{F}_{\bm{m}}^{[r]}(t \mid \bm{\omega}) := \frac{1}{r!}\eval{\pdv[r]{\mathcal{F}_{\bm{m}}(t\mid\bm{\omega};\hat{\lambda})}{\hat{\lambda}}}_{\hat{\lambda}=0}.
\end{equation}

\begin{lemma}[Fourier-mode representation of the pairwise correlation coefficients]\label{lem:observable_to_fourier_supp}
    For any finite observation time $T \in (0,\infty)$, fixed natural frequencies $\bm{\omega} \in \mathbb{R}^N$, and oscillator pair $(j,k)$ with pairwise index vector $\bm{n} := \bm{e}_j - \bm{e}_k$ (where $\bm{e}_q$ denotes the canonical unit vector at node $q\in \{1,\dots, N\}$), the initial-phase-averaged correlation and its perturbative coefficients of order $r \geq 0$ satisfy
    \begin{subequations}\label{eq:C_from_Fn_supp}
    \begin{align}
        \moy{C_{jk}(T;\hat{\lambda})}{\bm{\theta}_0} &= \frac{1}{T}\int_0^T \Re\left\{\mathcal{F}_{\bm{n}}(t \mid \bm{\omega}; \hat{\lambda})\right\}\dd t, \label{eq:C_full_from_Fn_supp}\\
        \moy{C_{jk}^{[r]}(T)}{\bm{\theta}_0} &= \frac{1}{T}\int_0^T \Re\left\{\mathcal{F}_{\bm{n}}^{[r]}(t \mid \bm{\omega})\right\}\dd t. \label{eq:Cr_coeff_from_Fn_supp}
    \end{align}
    \end{subequations}
\end{lemma}

\begin{proof}
    The right-hand side of Eq.~\eqref{eq:kuramoto_supp} and all its partial derivatives with respect to $\bm{\theta}$ and $\hat{\lambda}$ are continuous and uniformly bounded on the compact domain $[0,2\pi]^N \times [0,T]$ at any fixed $T < \infty$. By classical smooth dependence of ODE solutions on parameters and Leibniz's rule for differentiation under the integral sign over compact domains, $\hat{\lambda}$-derivatives at $\hat{\lambda}=0$ commute with both the finite time integral $\frac{1}{T}\int_0^T (\cdot)\dd t$ and the compact initial-phase expectation $\moy{\cdot}{\bm{\theta}_0}$ (though not with the $T\to\infty$ limit; see Remark~\ref{rem:non_commutation_supp}). Applying this interchange to $\cos(\theta_j - \theta_k) = \Re\big\{e^{i\bm{n}^\T\bm{\theta}}\big\}$ yields Eq.~\eqref{eq:C_from_Fn_supp}.
\end{proof}

While Lemma~\ref{lem:observable_to_fourier_supp} shows that $C_{jk}(T;\hat{\lambda})$ depends only on the pairwise mode $\bm{n} = \bm{e}_j - \bm{e}_k$, differentiating $\mathcal{F}_{\bm{n}}(t\mid\bm{\omega};\hat{\lambda})$ along the nonlinear Kuramoto dynamics couples $\bm{n}$ to shifted multi-node modes $\bm{m} \in \mathbb{Z}^N$, motivating the exact differential hierarchy below.

\begin{lemma}[exact differential Fourier-mode hierarchy]\label{lem:exact_hierarchy_supp}
    Along the solutions of the Kuramoto dynamics~\eqref{eq:kuramoto_supp}, the family of initial-phase-averaged Fourier modes $\{\mathcal{F}_{\bm{m}}(t \mid \bm{\omega}; \hat{\lambda})\}_{\bm{m}\in\mathbb{Z}^N}$ satisfies the exact infinite-dimensional linear differential system
    \begin{equation}\label{eq:hierarchy_supp}
        \dv{}{t}\mathcal{F}_{\bm{m}} = i(\bm{m}^\T\bm{\omega})\mathcal{F}_{\bm{m}} + \frac{\hat{\lambda}}{2}\sum_{q \neq l}\sum_{\sigma = \pm 1} \sigma m_q K_{ql} \mathcal{F}_{\bm{m} + \sigma(\bm{e}_l - \bm{e}_q)}.
    \end{equation}
    Every mode transition $\bm{m} \mapsto \bm{m} + \sigma(\bm{e}_l - \bm{e}_q)$ driven by a directed link $l\to q$ (weighted by $K_{ql}$) conserves the total index sum $\bm{1}^\T\bm{m}$. Moreover, the zero mode $\bm{m} = \bm{0}$ is an absorbing fixed point of the hierarchy: $\dv{}{t}\mathcal{F}_{\bm{0}} = 0$ and $\mathcal{F}_{\bm{0}}(t \mid \bm{\omega}; \hat{\lambda}) \equiv 1$ for all $t \geq 0$ and $\hat{\lambda} \in \mathbb{R}$. 
\end{lemma}

\begin{proof}
    Differentiating $e^{i\bm{m}^\T\bm{\theta}(t;\hat{\lambda})}$ with respect to $t$ along a trajectory of Eq.~\eqref{eq:kuramoto_supp} gives
    \begin{align}\label{eq:exp_derivative_supp}
        \dv{}{t}e^{i\bm{m}^\T\bm{\theta}} &= i\sum_{q=1}^N m_q \dv{\theta_q}{t} e^{i\bm{m}^\T\bm{\theta}} \notag\\
        &= i(\bm{m}^\T\bm{\omega})e^{i\bm{m}^\T\bm{\theta}} + i\hat{\lambda}\sum_{q \neq l} m_q K_{ql}\sin(\theta_l - \theta_q)e^{i\bm{m}^\T\bm{\theta}},
    \end{align}
    where $q$ labels the receiving node and $l$ labels the source node. Writing $i\sin(\theta_l - \theta_q) = \frac{1}{2}\big[e^{i(\theta_l-\theta_q)} - e^{-i(\theta_l-\theta_q)}\big]$ converts the interaction product into a linear combination of shifted Fourier modes,
    \begin{equation}
        i m_q K_{ql}\sin(\theta_l - \theta_q)e^{i\bm{m}^\T\bm{\theta}} = \frac{m_q K_{ql}}{2}\sum_{\sigma = \pm 1} \sigma e^{i\big(\bm{m} + \sigma(\bm{e}_l - \bm{e}_q)\big)^\T\bm{\theta}}.
    \end{equation}
    Taking the expectation $\moy{\cdot}{\bm{\theta}_0}$ at fixed $\bm{\omega}$ and interchanging $\dv{}{t}$ with integration over the compact $N$-torus $\mathbb{T}^N = (\mathbb{R}/2\pi\mathbb{Z})^N$ yields Eq.~\eqref{eq:hierarchy_supp}. Finally, each transition $\bm{m}\mapsto \bm{m} + \sigma(\bm{e}_l - \bm{e}_q)$ preserves the component sum $\bm{1}^\T\big[\bm{m} + \sigma(\bm{e}_l - \bm{e}_q)\big] = \bm{1}^\T\bm{m}$, and setting $\bm{m} = \bm{0}$ gives $m_q = 0$ for all $q$, so $\dv{}{t}\mathcal{F}_{\bm{0}} = 0$ and $\mathcal{F}_{\bm{0}}(t \mid \bm{\omega}; \hat{\lambda}) \equiv 1$.
\end{proof}

\subsection{Perturbative ODE hierarchy and Duhamel integral recursion}\label{sec:duhamel_recursion_supp}
At fixed $t\in[0,T]$ and natural frequencies $\bm{\omega}$, we expand each Fourier mode $\mathcal{F}_{\bm{m}}(t \mid \bm{\omega}; \hat{\lambda})$ defined in Eq.~\eqref{eq:mode_def_supp} in powers of $\hat{\lambda}$:
\begin{equation}\label{eq:mode_expansion_supp}
    \mathcal{F}_{\bm{m}}(t \mid \bm{\omega}; \hat{\lambda}) = \mathcal{F}_{\bm{m}}^{[0]}(t \mid \bm{\omega}) + \hat{\lambda}\mathcal{F}_{\bm{m}}^{[1]}(t \mid \bm{\omega}) + \hat{\lambda}^2\mathcal{F}_{\bm{m}}^{[2]}(t \mid \bm{\omega}) + \bigO_t(\hat{\lambda}^3),
\end{equation}
where each coefficient includes by definition the $1/r!$ factor in Eq.~\eqref{eq:mode_extract_def_supp}. Hereafter, we suppress the conditioning argument $\bm{\omega}$ whenever unambiguous.

\begin{lemma}[perturbative differential hierarchy]\label{lem:perturbative_ode_supp}
    For any integer mode vector $\bm{m}\in\mathbb{Z}^N$, the perturbative Fourier coefficients $\{\mathcal{F}_{\bm{m}}^{[r]}(t) \}_{r\geq 0}$ satisfy the following system of linear ordinary differential equations:
    \begin{subequations}\label{eq:ode_orders_supp}
    \begin{align}
        \dv{}{t}\mathcal{F}_{\bm{m}}^{[0]} &= i(\bm{m}^\T\bm{\omega})\mathcal{F}_{\bm{m}}^{[0]}, \label{eq:ode0_supp}\\
        \dv{}{t}\mathcal{F}_{\bm{m}}^{[r]} &= i(\bm{m}^\T\bm{\omega})\mathcal{F}_{\bm{m}}^{[r]} + \frac{1}{2}\sum_{q \neq l}\sum_{\sigma = \pm 1} \sigma m_q K_{ql}\mathcal{F}_{\bm{m} + \sigma(\bm{e}_l - \bm{e}_q)}^{[r-1]}, \qquad r \geq 1, \label{eq:oder_supp}
    \end{align}
    \end{subequations}
    subject to the exact initial conditions at $t = 0$:
    \begin{equation}\label{eq:initial_orders_supp}
        \mathcal{F}_{\bm{m}}^{[0]}(0) = e^{i\mu_0\sum_{l=1}^N m_l}\prod_{l=1}^N \chi_{m_l}(\kappa), \qquad \mathcal{F}_{\bm{m}}^{[r]}(0) = 0 \quad (r \geq 1).
    \end{equation}
\end{lemma}

\begin{proof}
    Because the initial state $\bm{\theta}(0;\hat{\lambda}) = \bm{\theta}_0$ is independent of $\hat{\lambda}$, Lemma~\ref{lem:char_functions_supp} gives $\mathcal{F}_{\bm{m}}(0 \mid \bm{\omega}; \hat{\lambda}) = \moy{e^{i\bm{m}^\T\bm{\theta}_0}}{\bm{\theta}_0} = e^{i\mu_0\sum_{l=1}^N m_l}\prod_{l=1}^N \chi_{m_l}(\kappa)$ for all $\hat{\lambda}$. Evaluating Eq.~\eqref{eq:mode_expansion_supp} at $t=0$ and equating powers of $\hat{\lambda}$ yields Eq.~\eqref{eq:initial_orders_supp}. Substituting the power series~\eqref{eq:mode_expansion_supp} into the exact differential hierarchy~\eqref{eq:hierarchy_supp} of Lemma~\ref{lem:exact_hierarchy_supp} and matching coefficients of $\hat{\lambda}^r$ for $r=0$ and $r \geq 1$ directly yields Eqs.~\eqref{eq:ode0_supp} and \eqref{eq:oder_supp}, where the factor $\hat{\lambda}$ multiplying the interaction sum shifts the forcing modes to order $r-1$.
\end{proof}

\begin{theorem}[Duhamel integral recursion]\label{thm:duhamel_recursion_supp}
    For any integer mode vector $\bm{m} \in \mathbb{Z}^N$, the perturbative Fourier coefficients defined in Eq.~\eqref{eq:mode_expansion_supp} are uniquely given at zeroth order ($r=0$) by the uncoupled evolution
    \begin{equation}\label{eq:F0_solution_supp}
        \mathcal{F}_{\bm{m}}^{[0]}(t) = e^{i\mu_0\sum_{l=1}^N m_l}\left(\prod_{l=1}^N \chi_{m_l}(\kappa)\right) e^{it\bm{m}^\T\bm{\omega}},
    \end{equation}
    and for all higher orders ($r \geq 1$) by Duhamel's recursion
    \begin{equation}\label{eq:recursion_supp}
        \mathcal{F}_{\bm{m}}^{[r]}(t) = \frac{1}{2}\sum_{q \neq l}\sum_{\sigma = \pm 1} \sigma m_q K_{ql}\int_0^t e^{i(t-s)\bm{m}^\T\bm{\omega}}\mathcal{F}_{\bm{m} + \sigma(\bm{e}_l - \bm{e}_q)}^{[r-1]}(s)\dd s.
    \end{equation}
    Consequently, at any fixed perturbative order $r \geq 0$, $\mathcal{F}_{\bm{m}}^{[r]}(t)$ expands into a finite sum of at most $[2N(N-1)]^r$ mode transition sequences.
\end{theorem}

\begin{proof}
    We solve the recursive differential system~\eqref{eq:ode_orders_supp} of Lemma~\ref{lem:perturbative_ode_supp} subject to the initial conditions~\eqref{eq:initial_orders_supp}. At order $r=0$, multiplying Eq.~\eqref{eq:ode0_supp} by the integrating factor $e^{-it\bm{m}^\T\bm{\omega}}$ gives $\dv{}{t}\big[e^{-it\bm{m}^\T\bm{\omega}}\mathcal{F}_{\bm{m}}^{[0]}(t)\big] = 0$, which integrates with $\mathcal{F}_{\bm{m}}^{[0]}(0)$ in Eq.~\eqref{eq:initial_orders_supp} to yield the uncoupled evolution~\eqref{eq:F0_solution_supp}. At order $r \geq 1$, multiplying Eq.~\eqref{eq:oder_supp} by the same integrating factor $e^{-it\bm{m}^\T\bm{\omega}}$ gives
    \begin{equation}
        \dv{}{t}\Big[e^{-it\bm{m}^\T\bm{\omega}}\mathcal{F}_{\bm{m}}^{[r]}(t)\Big] = \frac{1}{2}\sum_{q \neq l}\sum_{\sigma = \pm 1} \sigma m_q K_{ql}\;e^{-it\bm{m}^\T\bm{\omega}}\mathcal{F}_{\bm{m} + \sigma(\bm{e}_l - \bm{e}_q)}^{[r-1]}(t).
    \end{equation}
    Integrating this identity over $s \in [0,t]$ with the homogeneous initial condition $\mathcal{F}_{\bm{m}}^{[r]}(0) = 0$ from Eq.~\eqref{eq:initial_orders_supp} and multiplying through by $e^{it\bm{m}^\T\bm{\omega}}$ yields Duhamel's recursion formula~\eqref{eq:recursion_supp}. Finally, because Eq.~\eqref{eq:recursion_supp} sums over $N(N-1)$ off-diagonal pairs $q \neq l$ ($K_{qq} = 0$) and two signs $\sigma = \pm 1$, each recursion step branches into at most $2N(N-1)$ shifted modes; iterating Eq.~\eqref{eq:recursion_supp} $r$ times down to $\mathcal{F}^{[0]}$ therefore generates at most $[2N(N-1)]^r$ mode transition sequences.
\end{proof}

A notable consequence of Theorem~\ref{thm:duhamel_recursion_supp} is that the natural-frequency dependence of each $r$-step iteration of Eq.~\eqref{eq:recursion_supp} is confined to a single phase factor $e^{i\bm{\tau}^\T \bm{\omega}}$. At finite $T$, the Cauchy--Lorentz expectation $\moy{\cdot}{\bm{\omega}}$ can therefore be interchanged with the integrals over the bounded ordered-time domain, as justified in Sec.~\ref{sec:fubini_order_supp}. For any zero-sum initial mode ($\bm{1}^\T\bm{m} = 0$, which enforces $\bm{1}^\T\bm{\tau} = 0$ by Lemma~\ref{lem:exact_hierarchy_supp}), the oscillatory phase factor is then replaced, before time integration, by the real exponential damping $e^{-\gamma\|\bm{\tau}\|_1}$ of Eq.~\eqref{eq:freq_char_zero_sum_supp}. Note also that these integral formulas hold even when distinct oscillators share identical natural frequencies, avoiding the small-divisor singularities of trajectory-based perturbative expansions.

\subsection{Explicit mode expansions for the pairwise correlation}\label{sec:explicit_pairwise_modes_supp}
By Lemma~\ref{lem:observable_to_fourier_supp}, evaluating the initial-phase-averaged perturbative correlation coefficients $\moy{C_{jk}^{[r]}(T)}{\bm{\theta}_0}$ for any off-diagonal pair $j \neq k$ reduces to computing $\mathcal{F}_{\bm{n}}^{[r]}(t \mid \bm{\omega})$ for the pairwise mode $\bm{n} = \bm{e}_j - \bm{e}_k$ via Theorem~\ref{thm:duhamel_recursion_supp}.

At order $r=0$, Eq.~\eqref{eq:F0_solution_supp} gives immediately $\mathcal{F}_{\bm{n}}^{[0]}(t) = \chi_1^2 e^{it(\omega_j - \omega_k)}$.

At order $r=1$, only the active nodes $q \in \{j,k\}$ ($n_j = 1$, $n_k = -1$) contribute to Eq.~\eqref{eq:recursion_supp}. Separating the direct links between $j$ and $k$ from links involving a third intermediate node $l \notin \{j,k\}$ gives
\begin{align}\label{eq:F1_explicit_supp}
    \mathcal{F}_{\bm{n}}^{[1]}(t) &= \frac{K_{jk}+K_{kj}}{2}\int_0^t e^{i(t-s_1)(\omega_j-\omega_k)}\Big[1 - \mathcal{F}_{2\bm{n}}^{[0]}(s_1)\Big]\dd s_1 \notag\\
    &\quad + \frac{1}{2}\sum_{l \notin \{j,k\}}\int_0^t e^{i(t-s_1)(\omega_j-\omega_k)}\Big( K_{jl}\Big[\mathcal{F}_{\bm{e}_l-\bm{e}_k}^{[0]}(s_1) - \mathcal{F}_{2\bm{e}_j-\bm{e}_k-\bm{e}_l}^{[0]}(s_1)\Big] + K_{kl}\Big[\mathcal{F}_{\bm{e}_j-\bm{e}_l}^{[0]}(s_1) - \mathcal{F}_{\bm{e}_j-2\bm{e}_k+\bm{e}_l}^{[0]}(s_1)\Big]\Big)\dd s_1,
\end{align}
where the six zeroth-order inputs are given by Eq.~\eqref{eq:F0_solution_supp} as
\begin{subequations}\label{eq:F1_inputs_supp}
\begin{align}
    \mathcal{F}_{\bm{0}}^{[0]}(s_1) &= 1, & \mathcal{F}_{2\bm{n}}^{[0]}(s_1) &= \chi_2^2 e^{2is_1(\omega_j-\omega_k)},\\
    \mathcal{F}_{\bm{e}_l-\bm{e}_k}^{[0]}(s_1) &= \chi_1^2 e^{is_1(\omega_l-\omega_k)}, & \mathcal{F}_{2\bm{e}_j-\bm{e}_k-\bm{e}_l}^{[0]}(s_1) &= \chi_1^2 \chi_2 e^{is_1(2\omega_j-\omega_k-\omega_l)},\\
    \mathcal{F}_{\bm{e}_j-\bm{e}_l}^{[0]}(s_1) &= \chi_1^2 e^{is_1(\omega_j-\omega_l)}, & \mathcal{F}_{\bm{e}_j-2\bm{e}_k+\bm{e}_l}^{[0]}(s_1) &= \chi_1^2 \chi_2 e^{is_1(\omega_j-2\omega_k+\omega_l)}.
\end{align}
\end{subequations}

At order $r=2$, Eq.~\eqref{eq:recursion_supp} replaces each zeroth-order mode $\mathcal{F}_{\bm{m}}^{[0]}(s_1)$ on the right-hand side of Eq.~\eqref{eq:F1_explicit_supp} by its first-order counterpart $\mathcal{F}_{\bm{m}}^{[1]}(s_1)$. Because $\mathcal{F}_{\bm{0}}^{[1]}(s_1) = 0$ identically, only the five nonzero intermediate modes contribute, so that the second-order mode reads
\begin{align}\label{eq:F2_five_modes_supp}
    \mathcal{F}_{\bm{n}}^{[2]}(t) &= -\frac{K_{jk}+K_{kj}}{2}\int_0^t e^{i(t-s_1)(\omega_j-\omega_k)}\mathcal{F}_{2\bm{n}}^{[1]}(s_1)\dd s_1 \notag\\
    &\quad + \frac{1}{2}\sum_{l \notin \{j,k\}}\int_0^t e^{i(t-s_1)(\omega_j-\omega_k)}\Big( K_{jl}\Big[\mathcal{F}_{\bm{e}_l-\bm{e}_k}^{[1]}(s_1) - \mathcal{F}_{2\bm{e}_j-\bm{e}_k-\bm{e}_l}^{[1]}(s_1)\Big] + K_{kl}\Big[\mathcal{F}_{\bm{e}_j-\bm{e}_l}^{[1]}(s_1) - \mathcal{F}_{\bm{e}_j-2\bm{e}_k+\bm{e}_l}^{[1]}(s_1)\Big]\Big)\dd s_1.
\end{align}
Expanding each $\mathcal{F}_{\bm{m}}^{[1]}(s_1)$ via Eq.~\eqref{eq:recursion_supp} with integration variable $s_2 \in [0,s_1]$ expresses $\mathcal{F}_{\bm{n}}^{[2]}(t)$ as a sum over two-step mode transition sequences $\bm{n} \to \bm{m} \to \bm{p}$ with $\bm{m} = \bm{n} + \sigma_1(\bm{e}_{l_1}-\bm{e}_{q_1})$ and $\bm{p} = \bm{m} + \sigma_2(\bm{e}_{l_2}-\bm{e}_{q_2})$:
\begin{align}\label{eq:F2_general_sum_supp}
    \mathcal{F}_{\bm{n}}^{[2]}(t) = \frac{1}{4}\sum_{\substack{q_1 \neq l_1,\; q_2 \neq l_2 \\ \sigma_1, \sigma_2 = \pm 1}} &\sigma_1\sigma_2 n_{q_1} m_{q_2} K_{q_1 l_1} K_{q_2 l_2}\left(\prod_{v=1}^N \chi_{p_v}(\kappa)\right)\notag\\
    &\times \int_0^t \dd s_1 \int_0^{s_1} \dd s_2\; e^{i\big[(t-s_1)\bm{n} + (s_1-s_2)\bm{m} + s_2\bm{p}\big]^\T\bm{\omega}}.
\end{align}

\section{Natural-frequency ensemble averaging, zero-mode selection, and finite-time coefficients}\label{sec:path_classification_supp}

\subsection{Order of operations and Fubini exchange at finite observation time}\label{sec:fubini_order_supp}
The persistent perturbative coefficients defined in the main text follow the operational sequence
\begin{equation}\label{eq:operational_sequence_supp}
    \mathcal{C}_{jk}^{[r]} := \lim_{T\to\infty} \moy{C_{jk}^{[r]}(T)}{\bm{\theta}_0, \bm{\omega}} = \lim_{T\to\infty} \moy{\frac{1}{T}\int_0^T \Re\left\{\mathcal{F}_{\bm{n}}^{[r]}(t \mid \bm{\omega})\right\}\dd t}{\bm{\omega}}, \qquad r = 0, 1, 2.
\end{equation}

\begin{lemma}[finite-time Fubini exchange with natural-frequency ensemble averaging]\label{lem:fubini_exchange_supp}
    At any fixed, finite observation time $T \in (0,\infty)$, the natural-frequency expectation $\moy{\cdot}{\bm{\omega}}$ commutes with both the observation-time average $\frac{1}{T}\int_0^T (\cdot)\dd t$ and the $r$-step Duhamel integrals in $\mathcal{F}_{\bm{n}}^{[r]}(t \mid \bm{\omega})$ ($r \geq 0$):
    \begin{equation}\label{eq:general_fubini_supp}
        \moy{C_{jk}^{[r]}(T)}{\bm{\theta}_0, \bm{\omega}} = \frac{1}{T}\int_0^T \Re\left\{\moy{\mathcal{F}_{\bm{n}}^{[r]}(t \mid \bm{\omega})}{\bm{\omega}}\right\}\dd t.
    \end{equation}
    In particular, for any off-diagonal pair $\bm{n} = \bm{e}_j - \bm{e}_k$ ($j \neq k$) at second order ($r = 2$),
    \begin{align}\label{eq:fubini_exchange_supp}
        \moy{C_{jk}^{[2]}(T)}{\bm{\theta}_0, \bm{\omega}} = \frac{1}{4}\sum_{\substack{q_1 \neq l_1,\; q_2 \neq l_2 \\ \sigma_1, \sigma_2 = \pm 1}}& \sigma_1\sigma_2 n_{q_1} m_{q_2} K_{q_1 l_1} K_{q_2 l_2}\left(\prod_{v=1}^N \chi_{p_v}(\kappa)\right)\notag\\
        &\times \frac{1}{T}\int_0^T \dd t \int_0^t \dd s_1 \int_0^{s_1} \dd s_2\; e^{-\gamma\|\bm{\tau}\|_1},
    \end{align}
    where $\bm{\tau} = (t-s_1)\bm{n} + (s_1-s_2)\bm{m} + s_2\bm{p}$ denotes the signed exposure-time vector.
\end{lemma}

\begin{proof}
    By Theorem~\ref{thm:duhamel_recursion_supp}, expanding $\mathcal{F}_{\bm{n}}^{[r]}(t \mid \bm{\omega})$ at any fixed order $r \geq 0$ produces a finite sum of at most $[2N(N-1)]^r$ mode transition sequences. Along each sequence, the integrand is the product of a real, time-independent coupling prefactor bounded by $\frac{r!}{2^r}\big(\max_{q,l}\vert{}K_{ql}\vert{}\big)^r$, a real von Mises moment $\prod_{v=1}^N \chi_{p_v}(\kappa) \in [0,1]$, and a complex exponential $e^{i\bm{\tau}^\T\bm{\omega}}$ of unit modulus ($\vert{}e^{i\bm{\tau}^\T\bm{\omega}}\vert{} = 1$). Because the ordered time domain has finite volume $\frac{1}{T}\int_0^T \frac{t^r}{r!}\dd t = \frac{T^r}{(r+1)!} < \infty$ at any finite $T < \infty$ and $\prod_{l=1}^N \rho(\omega_l)\dd\omega_l$ is a probability measure on $\mathbb{R}^N$, each term is absolutely integrable with respect to the product measure on $\mathbb{R}^N \times \{0 \leq s_r \leq \dots \leq s_1 \leq t \leq T\}$. Fubini's theorem therefore justifies interchanging $\moy{\cdot}{\bm{\omega}}$ with the finite-time integrals, establishing Eq.~\eqref{eq:general_fubini_supp}. Finally, because index-sum conservation ensures $\bm{1}^\T\bm{\tau} = 0$, Eq.~\eqref{eq:freq_char_zero_sum_supp} gives $\moy{e^{i\bm{\tau}^\T\bm{\omega}}}{\bm{\omega}} = e^{-\gamma\|\bm{\tau}\|_1} \in \mathbb{R}$, so the real-part operator $\Re$ is redundant and Eq.~\eqref{eq:F2_general_sum_supp} yields Eq.~\eqref{eq:fubini_exchange_supp}.
\end{proof}

\begin{remark}[non-commutativity of the limit $T\to\infty$ with $\moy{\cdot}{\bm{\omega}}$]\label{rem:non_commutation_supp}
While Lemma~\ref{lem:fubini_exchange_supp} guarantees that $\moy{\cdot}{\bm{\omega}}$ commutes with the time integrals at any finite $T$, the limit of infinite observation time $T\to\infty$ does not commute with the frequency expectation for the individual perturbative coefficients $C_{jk}^{[r]}(T)$, whose bounds are not uniform in $T$ across the shrinking near-resonant band $|\omega_j - \omega_k| = \bigO(T^{-1})$. As demonstrated for the exactly solvable $N=2$ system in Sec.~\ref{sec:N=2_exact_validation_for_order1}, taking the limit $T\to\infty$ prior to natural-frequency ensemble averaging yields a vanishing first-order coefficient, $\moy{\lim_{T\to\infty}C_{12}^{[1]}(T)}{\bm{\theta}_0,\bm{\omega}} = 0$, whereas following the operational sequence prescribed by Eq.~\eqref{eq:operational_sequence_supp} recovers $\lim_{T\to\infty}\moy{C_{12}^{[1]}(T)}{\bm{\theta}_0,\bm{\omega}} = \frac{K_{12}+K_{21}}{4\gamma}$, in exact agreement with the weak-coupling Taylor expansion of the exact ensemble-averaged persistent correlation. For general networks ($N \geq 3$), however, let $R_3(T;\hat{\lambda}) := C(T;\hat{\lambda}) - \sum_{r=0}^2 \hat{\lambda}^r C^{[r]}(T)$ denote the third-order perturbative remainder. Proving that $\moy{R_3(T;\hat{\lambda})}{\bm{\theta}_0,\bm{\omega}}$ remains uniformly $\bigO(\hat{\lambda}^3)$ as $T\to\infty$ is an open analytical problem. Such a uniform bound would justify commuting the second-order weak-coupling expansion with the limit $T\to\infty$, a property supported here numerically.
\end{remark}

\subsection{Direct proof of zero-mode selection}\label{sec:zero_mode_proof_supp}
Before evaluating all finite-time transient integrals explicitly, we prove directly from the signed exposure-time vector $\bm{\tau}$ that any mode sequence failing to close onto the zero mode ($\bm{m} \neq \bm{0}$ at order $1$, or $\bm{p} \neq \bm{0}$ at order $2$) decays exponentially in $t$ under $\moy{\cdot}{\bm{\omega}}$.

\begin{lemma}[exponential decay of nonclosing mode sequences]\label{lem:nonclosing_decay_supp}
Let $\bm{n} = \bm{e}_j - \bm{e}_k$ ($j \neq k$).
\begin{enumerate}
    \item At first order ($r=1$), every intermediate mode $\bm{m} \neq \bm{0}$ in Eq.~\eqref{eq:F1_explicit_supp} satisfies $\|\bm{\tau}\|_1 = \|(t-s_1)\bm{n} + s_1\bm{m}\|_1 \geq 2t$ for all $0 \leq s_1 \leq t$.
    \item At second order ($r=2$), every two-step sequence $\bm{n} \to \bm{m} \to \bm{p}$ in Eq.~\eqref{eq:F2_general_sum_supp} with $\bm{m} \neq \bm{0}$ and $\bm{p} \neq \bm{0}$ satisfies
    \begin{equation}\label{eq:c_seq_bound_supp}
        \|\bm{\tau}\|_1 = \|(t-s_1)\bm{n} + (s_1-s_2)\bm{m} + s_2\bm{p}\|_1 \geq \frac{2}{3}t, \qquad \forall\; 0 \leq s_2 \leq s_1 \leq t.
    \end{equation}
\end{enumerate}
Consequently, all nonclosing sequences are bounded after natural-frequency ensemble averaging by $\bigO(t^r e^{-c_{\mathrm{seq}}\gamma t})$ (with $c_{\mathrm{seq}} = 2$ at $r=1$ and $c_{\mathrm{seq}} = 2/3$ at $r=2$), and their observation-time averages over $[0,T]$ vanish as $\bigO((\gamma T)^{-1})$ as $T\to\infty$.
\end{lemma}

\begin{proof}
Because every mode vector has zero component sum ($\bm{1}^\T\bm{\tau} = 0$), the sum of the positive entries of $\bm{\tau}$ equals the sum of the magnitudes of its negative entries. This implies the single-node lower bound
\begin{equation}\label{eq:single_node_bound_supp}
    \|\bm{\tau}\|_1 \geq 2|\tau_q|, \qquad \forall\; q \in \{1,\dots,N\}.
\end{equation}

\paragraph{First order ($r=1$).}
For the five nonzero intermediate modes $\bm{m} \neq \bm{0}$ in Eq.~\eqref{eq:F1_inputs_supp}, the exposure-time vector $\bm{\tau} = (t-s_1)\bm{n} + s_1\bm{m}$ ($0 \leq s_1 \leq t$) satisfies:
\begin{itemize}
    \item For $\bm{m} \in \{2\bm{n},\; 2\bm{e}_j - \bm{e}_k - \bm{e}_l\}$, we have
    \begin{equation}
        \tau_j = (t-s_1) + 2s_1 = t+s_1 \geq t,
    \end{equation}
    so that Eq.~\eqref{eq:single_node_bound_supp} gives $\|\bm{\tau}\|_1 \geq 2(t+s_1) \geq 2t$.
    \item For $\bm{m} = \bm{e}_l - \bm{e}_k$, we similarly have
    \begin{equation}
        \tau_k = -(t-s_1) - s_1 = -t,
    \end{equation}
    so that Eq.~\eqref{eq:single_node_bound_supp} gives $\|\bm{\tau}\|_1 \geq 2|\tau_k| = 2t$.
\end{itemize}
The remaining two modes proportional to $K_{kl}$ satisfy the same bound $\|\bm{\tau}\|_1 \geq 2t$ by symmetry under the exchange $j \leftrightarrow k$.

\paragraph{Second order ($r=2$).}
Let $v = t-s_1 \geq 0$, $w = s_1-s_2 \geq 0$, and $z = s_2 \geq 0$, so that $v+w+z = t$ and $\bm{\tau} = v\bm{n} + w\bm{m} + z\bm{p}$. We partition the five nonzero intermediate modes $\bm{m}$ in Eq.~\eqref{eq:F2_five_modes_supp} into two classes:
\begin{itemize}
    \item \textit{Modes with a $\pm 2$ coordinate ($\bm{m} \in \{2\bm{n},\; 2\bm{e}_j-\bm{e}_k-\bm{e}_l,\; \bm{e}_j-2\bm{e}_k+\bm{e}_l\}$):}
    If $m_j = 2$ (alongside $n_j = 1$), a single transition shift alters the $j$-th coordinate by at most $\pm 1$, enforcing $p_j \geq 1$. Consequently, $\tau_j = v + 2w + z p_j \geq v + 2w + z \geq t$, and Eq.~\eqref{eq:single_node_bound_supp} yields $\|\bm{\tau}\|_1 \geq 2\tau_j \geq 2t$. By $j \leftrightarrow k$ symmetry, $m_k = -2$ likewise enforces $|\tau_k| \geq t$ and $\|\bm{\tau}\|_1 \geq 2t$.

    \item \textit{Simple-difference modes ($\bm{m} \in \{\bm{e}_l - \bm{e}_k,\; \bm{e}_j - \bm{e}_l\}$ with $l \notin \{j,k\}$) and $\bm{p} \neq \bm{0}$:}
    Set $h := v+w = t-z \in [0,t]$. For $\bm{m} = \bm{e}_l - \bm{e}_k$, we have $n_k = m_k = -1$; since the second shift alters the $k$-th coordinate by at most $+1$, every terminal mode satisfies $p_k \in \{-2, -1, 0\} \leq 0$. Hence $\tau_k = -h + z p_k \leq -h \leq 0$, and Eq.~\eqref{eq:single_node_bound_supp} gives a first unconditional bound, $\|\bm{\tau}\|_1 \geq 2|\tau_k| \geq 2h$ (and symmetrically via $\tau_j \geq h$ for $\bm{m} = \bm{e}_j - \bm{e}_l$).
    Second, $\|v\bm{n} + w\bm{m}\|_1 = 2h$, and any nonzero integer vector $\bm{p} \neq \bm{0}$ with $\bm{1}^\T\bm{p} = 0$ satisfies $\|\bm{p}\|_1 \geq 2$. The reverse triangle inequality therefore yields a complementary bound, $\|\bm{\tau}\|_1 \geq z\|\bm{p}\|_1 - \|v\bm{n} + w\bm{m}\|_1 \geq 2(t-h) - 2h = 2t - 4h$. Combining both bounds gives
    \begin{equation}\label{eq:time_exposure_vec_bound}
        \|\bm{\tau}\|_1 \geq \max\{2h,\; 2t - 4h\} \geq \frac{2}{3}t,
    \end{equation}
    where the minimum is attained at $h = t/3$.
\end{itemize}

\paragraph{Time-averaging decay bound.}
For $r \in \{1,2\}$, integrating $e^{-\gamma\|\bm{\tau}\|_1} \leq e^{-c_{\mathrm{seq}}\gamma t}$ over the ordered interaction times (of volume $t^r/r!$) bounds the time integral of each nonclosing sequence at time $t$ by $\frac{t^r}{r!}e^{-c_{\mathrm{seq}}\gamma t}$. Its observation-time average over $[0,T]$ is bounded by $\frac{1}{T}\int_0^\infty \frac{t^r}{r!}e^{-c_{\mathrm{seq}}\gamma t}\dd t = \frac{1}{(c_{\mathrm{seq}}\gamma)^{r+1} T} = \bigO\big((\gamma T)^{-1}\big)$, which vanishes as $T \to \infty$.
\end{proof}

\subsection{Complete finite-time and persistent coefficients at orders \texorpdfstring{$r=0, 1, 2$}{r=0,1,2}}\label{sec:finite_time_coefficients_supp}

Combining the Duhamel integral recursion (Theorem~\ref{thm:duhamel_recursion_supp}), the finite-time Fubini exchange (Lemma~\ref{lem:fubini_exchange_supp}), and the exponential decay of nonclosing mode sequences (Lemma~\ref{lem:nonclosing_decay_supp}) yields the main perturbative result of this work.

\begin{theorem}[persistent correlation coefficients through second order]\label{thm:persistent_coefficients_supp}
    Consider any finite directed network of $N \geq 2$ deterministic Kuramoto oscillators with real zero-diagonal structural connectivity matrix $K \in \mathbb{R}^{N\times N}$, Cauchy--Lorentz natural-frequency dispersion $\gamma > 0$, and arbitrary von Mises initial-phase parameters $\kappa \in [0,\infty)$ and $\mu_0 \in [0,2\pi)$. In the perturbative expansion $C(T;\hat{\lambda}) = \sum_{r=0}^2 \hat{\lambda}^r C^{[r]}(T) + \bigO_T(\hat{\lambda}^3)$ in powers of the global coupling $\hat{\lambda} = \lambda/N$, the persistent coefficient matrices $\mathcal{C}^{[r]} := \lim_{T\to\infty}\moy{C^{[r]}(T)}{\bm{\theta}_0,\bm{\omega}}$ defined by the operational sequence~\eqref{eq:operational_sequence_supp} are independent of $\kappa$ and $\mu_0$ for $r \in \{0,1,2\}$, and are given by
    \begin{subequations}\label{eq:main_thm_C012_supp}
    \begin{align}
        \mathcal{C}^{[0]} &= \I, \label{eq:thm_C0_supp}\\
        \mathcal{C}^{[1]} &= \frac{1}{4\gamma}\big(K + K^\T\big), \label{eq:thm_C1_supp}\\
        \mathcal{C}^{[2]} &= \frac{1}{8\gamma^2}\,\off\!\big(KK^\T\big) + \frac{1}{16\gamma^2}\,\off\!\Big(K^2 + (K^2)^\T\Big), \label{eq:thm_C2_supp}
    \end{align}
    \end{subequations}
    where $\off(X) := X - \diag(X)$ denotes the off-diagonal projection operator. Moreover, for fixed $K$ and $\kappa$, the finite-time ensemble-averaged coefficients satisfy $\moy{C^{[r]}(T)}{\bm{\theta}_0,\bm{\omega}} = \mathcal{C}^{[r]} + \bigO((2\gamma T)^{-1})$ as $T \to \infty$ for $r \in \{0,1,2\}$.
\end{theorem}

\begin{proof}
We evaluate $\moy{C_{jk}^{[r]}(T)}{\bm{\theta}_0,\bm{\omega}}$ for $r \in \{0,1,2\}$ in terms of the dimensionless observation time $\tilde{T} := 2\gamma T$ according to Lemma~\ref{lem:fubini_exchange_supp} and take the limit $\tilde{T} \to \infty$. On the diagonal ($j = k$), $C_{jj}(T;\hat{\lambda}) = 1$ identically for all $\hat{\lambda}$ and $T > 0$, which enforces $\mathcal{C}_{jj}^{[0]} = 1$ and $\mathcal{C}_{jj}^{[r]} = 0$ for all $r \geq 1$. We therefore restrict attention below to off-diagonal pairs $j \neq k$ with $\bm{n} = \bm{e}_j - \bm{e}_k$.

\paragraph{Zeroth and first orders ($r=0, 1$).}
At order $r=0$, Theorem~\ref{thm:duhamel_recursion_supp} and Lemma~\ref{lem:char_functions_supp} give $\moy{\mathcal{F}_{\bm{n}}^{[0]}(t)}{\bm{\omega}} = \chi_1^2 e^{-2\gamma t}$, so that
\begin{equation}\label{eq:C0_finite_supp}
    \moy{C_{jk}^{[0]}(T)}{\bm{\theta}_0,\bm{\omega}} = \frac{\chi_1^2}{T}\int_0^T e^{-2\gamma t}\dd t = \chi_1^2\;\frac{1 - e^{-\tilde{T}}}{\tilde{T}} \xrightarrow[\tilde{T}\to\infty]{} 0 \qquad (j \neq k),
\end{equation}
which, combined with $\mathcal{C}_{jj}^{[0]} = 1$, proves Eq.~\eqref{eq:thm_C0_supp}.

At order $r=1$, taking the frequency average of the six terms in Eq.~\eqref{eq:F1_explicit_supp} yields
\begin{align}\label{eq:F1_freq_avg_supp}
    \moy{\mathcal{F}_{\bm{n}}^{[1]}(t)}{\bm{\omega}} &= \frac{K_{jk}+K_{kj}}{2}\left[\int_0^t e^{-2\gamma(t-s_1)}\dd s_1 - \chi_2^2\int_0^t e^{-2\gamma(t+s_1)}\dd s_1\right] \notag\\
    &\quad + \frac{1}{2}\sum_{l \notin \{j,k\}}(K_{jl}+K_{kl})\left[\chi_1^2 t e^{-2\gamma t} - \chi_1^2 \chi_2\int_0^t e^{-2\gamma(t+s_1)}\dd s_1\right].
\end{align}
Averaging Eq.~\eqref{eq:F1_freq_avg_supp} over $t \in [0,T]$ gives the exact finite-$T$ first-order coefficient, partitioning the six elementary transitions into the persistent direct-link motif and the transient degree-coupling motif:
\begin{align}\label{eq:C1_finite_supp}
    \moy{C_{jk}^{[1]}(T)}{\bm{\theta}_0,\bm{\omega}} &= \underbrace{\frac{1}{2}}_{\substack{\text{trig. id.}\\ \text{factor}}} \times \underbrace{\frac{1}{2\gamma}}_{\substack{\text{dephasing}\\ \text{scale}}} \Bigg\{ \big(K_{jk} + K_{kj}\big) \Bigg[ \underbrace{1 - \frac{1-e^{-\tilde{T}}}{\tilde{T}}}_{\text{mode }\bm{m}=\bm{0}} \;\; \underbrace{- \; \chi_2^2\;\frac{(1-e^{-\tilde{T}})^2}{2\tilde{T}}}_{\text{mode }\bm{m}=2\bm{n}} \Bigg] \notag\\
    &\phantom{= \underbrace{\frac{1}{2}}_{\substack{\text{trig. id.}\\ \text{factor}}} \times \underbrace{\frac{1}{2\gamma}}_{\substack{\text{dephasing}\\ \text{scale}}} \Bigg\{}\; + \sum_{l \notin \{j,k\}} \big(K_{jl} + K_{kl}\big) \Bigg[ \underbrace{\chi_1^2\;\frac{1-(1+\tilde{T})e^{-\tilde{T}}}{\tilde{T}}}_{\text{2-node modes }\bm{e}_l-\bm{e}_k,\;\bm{e}_j-\bm{e}_l} \;\; \underbrace{- \; \chi_1^2 \chi_2\;\frac{(1-e^{-\tilde{T}})^2}{2\tilde{T}}}_{\text{3-node modes }2\bm{e}_j-\bm{e}_k-\bm{e}_l,\text{ etc.}} \Bigg] \Bigg\}.
\end{align}
At $\kappa = 0$, $\chi_1(0) = \chi_2(0) = 0$, so the degree-coupling sum and the harmonic $2\bm{n}$ term vanish identically at all times $T > 0$. For $\kappa > 0$, these terms are active at finite $T$ but decay as $\bigO(\tilde{T}^{-1})$ as $\tilde{T} \to \infty$, leaving only the zero-mode contribution (since $K_{jj} = 0$ and $\mathcal{C}_{jj}^{[1]} = 0$):
\begin{equation}\label{eq:C1_limit_supp}
    \mathcal{C}_{jk}^{[1]} = \lim_{T\to\infty}\moy{C_{jk}^{[1]}(T)}{\bm{\theta}_0,\bm{\omega}} = \frac{K_{jk}+K_{kj}}{4\gamma} \quad \Longrightarrow \quad \mathcal{C}^{[1]} = \frac{1}{4\gamma}\big(K + K^\T\big).
\end{equation}

\paragraph{Second order ($r=2$): closing sequences and origin of the 2:1 motif ratio.}
At order $r=2$, reaching the zero mode $\bm{p} = \bm{0}$ in Eq.~\eqref{eq:F2_five_modes_supp} is only possible through the two simple-difference intermediate modes $\bm{m} = \bm{e}_l - \bm{e}_k$ and $\bm{m} = \bm{e}_j - \bm{e}_l$ ($l \notin \{j,k\}$), for which Eq.~\eqref{eq:recursion_supp} gives
\begin{subequations}\label{eq:two_inner_zero_mode_supp}
\begin{align}
    \mathcal{F}_{\bm{e}_l-\bm{e}_k}^{[1]}(s_1) &= \frac{K_{lk}+K_{kl}}{2}\int_0^{s_1} e^{i(s_1-s_2)(\omega_l-\omega_k)}\dd s_2 + (\text{terms with }\bm{p}\neq\bm{0}),\\
    \mathcal{F}_{\bm{e}_j-\bm{e}_l}^{[1]}(s_1) &= \frac{K_{jl}+K_{lj}}{2}\int_0^{s_1} e^{i(s_1-s_2)(\omega_j-\omega_l)}\dd s_2 + (\text{terms with }\bm{p}\neq\bm{0}).
\end{align}
\end{subequations}
Substituting Eq.~\eqref{eq:two_inner_zero_mode_supp} into Eq.~\eqref{eq:F2_five_modes_supp} isolates the four closing sequences per intermediate node $l \notin \{j,k\}$:
\begin{align}\label{eq:F2_zero_terms_supp}
    \eval{\mathcal{F}_{\bm{n}}^{[2]}(t)}_{\bm{p}=\bm{0}} &= \frac{1}{4}\sum_{l \notin \{j,k\}} K_{jl}(K_{lk}+K_{kl})\int_0^t \dd s_1 \int_0^{s_1} \dd s_2\; e^{i\big[(t-s_1)(\omega_j-\omega_k) + (s_1-s_2)(\omega_l-\omega_k)\big]} \notag\\
    &\quad + \frac{1}{4}\sum_{l \notin \{j,k\}} K_{kl}(K_{jl}+K_{lj})\int_0^t \dd s_1 \int_0^{s_1} \dd s_2\; e^{i\big[(t-s_1)(\omega_j-\omega_k) + (s_1-s_2)(\omega_j-\omega_l)\big]}.
\end{align}
For $0 \leq s_2 \leq s_1 \leq t$, the frequency exposure vectors in the first and second integrals are $(t-s_1)\bm{e}_j + (s_1-s_2)\bm{e}_l - (t-s_2)\bm{e}_k$ and $(t-s_2)\bm{e}_j - (t-s_1)\bm{e}_k - (s_1-s_2)\bm{e}_l$, respectively. Both have $\ell_1$-norm $(t-s_1) + (s_1-s_2) + (t-s_2) = 2(t-s_2)$, so their Cauchy--Lorentz natural-frequency average is identically $e^{-2\gamma(t-s_2)}$. Exchanging the finite integration order over the triangle $0 \leq s_2 \leq s_1 \leq t$ gives
\begin{equation}\label{eq:Q_integral_supp}
    Q(t) := \int_0^t \dd s_1 \int_0^{s_1} \dd s_2\; e^{-2\gamma(t-s_2)} = \int_0^t (t-s_2)e^{-2\gamma(t-s_2)}\dd s_2 = \frac{1 - (1+2\gamma t)e^{-2\gamma t}}{4\gamma^2},
\end{equation}
whose observation-time average over $t \in [0,T]$ is
\begin{equation}\label{eq:Q_time_avg_supp}
    \frac{1}{T}\int_0^T Q(t)\dd t = \frac{A(\tilde{T})}{4\gamma^2}, \qquad A(\tilde{T}) := 1 - \frac{2 - (\tilde{T}+2)e^{-\tilde{T}}}{\tilde{T}} \xrightarrow[\tilde{T}\to\infty]{} 1.
\end{equation}
By Lemma~\ref{lem:nonclosing_decay_supp}, all nonclosing sequences ($\bm{p}\neq\bm{0}$) decay as $\bigO(\tilde{T}^{-1})$ and thus vanish as $T\to\infty$. In Eq.~\eqref{eq:F2_zero_terms_supp}, the common-input product $K_{jl}K_{kl} = [KK^\T]_{jk}$ receives identical contributions from \textit{both} intermediate modes (corresponding to the two admissible time-orderings of $l \to k$ and $l \to j$ on $0 \leq s_2 \leq s_1 \leq t$), whereas each directed two-step pathway $K_{jl}K_{lk} = [K^2]_{jk}$ and $K_{kl}K_{lj} = [(K^2)^\T]_{jk}$ enforces a unique causal ordering:
\begin{align}\label{eq:C2_net_assembly_supp}
    \mathcal{C}_{jk}^{[2]} &= \sum_{l \notin \{j,k\}} \underbrace{\left(\frac{1}{2}\right)^2}_{\text{two-step seq.}} \times \underbrace{\frac{1}{4\gamma^2}}_{\text{double time integral}} \times \Bigg[ \underbrace{K_{jl}K_{lk}}_{\substack{k\to l\to j\\ (\text{via }\bm{e}_l-\bm{e}_k)}} + \underbrace{K_{kl}K_{lj}}_{\substack{j\to l\to k\\ (\text{via }\bm{e}_j-\bm{e}_l)}} + \underbrace{K_{jl}K_{kl}}_{\substack{l\to k \text{ at }s_2,\; l\to j \text{ at }s_1\\ (\text{via }\bm{e}_l-\bm{e}_k)}} + \underbrace{K_{kl}K_{jl}}_{\substack{l\to j \text{ at }s_2,\; l\to k \text{ at }s_1\\ (\text{via }\bm{e}_j-\bm{e}_l)}} \Bigg] \notag\\
    &= \frac{1}{8\gamma^2}\big(KK^\T\big)_{jk} + \frac{1}{16\gamma^2}\Big(K^2 + (K^2)^\T\Big)_{jk} \qquad (j \neq k).
\end{align}

Because $K_{jj} = K_{kk} = 0$, extending the sum over $l \notin \{j,k\}$ to all $l \in \{1,\dots,N\}$ leaves the off-diagonal entries unchanged. Applying the off-diagonal projector $\off(\cdot)$ to enforce $\mathcal{C}_{jj}^{[2]} = 0$ yields Eq.~\eqref{eq:thm_C2_supp} and completes the proof of Theorem~\ref{thm:persistent_coefficients_supp}.
\end{proof}

\subsubsection{Complete finite-time decomposition at second order}
To obtain the complete finite-$T$ expression including all $\bm{p} \neq \bm{0}$ terms, we rescale the three nonnegative durations as $a = 2\gamma(t-s_1)$, $b = 2\gamma(s_1-s_2)$, and $c = 2\gamma s_2$ ($a+b+c \leq \tilde{T} = 2\gamma T$), with Jacobian $\frac{1}{T}\dd t\dd s_1\dd s_2 = \frac{1}{4\gamma^2\tilde{T}}\dd a\dd b\dd c$. For frequency combinations with fixed signs on the ordered time domain, the integral reduces to $f_{\alpha\beta\delta}(\tilde{T}) := \frac{1}{\tilde{T}}\int_{a+b+c\leq\tilde{T}} e^{-\alpha a - \beta b - \delta c}\dd a\dd b\dd c$; when a frequency coefficient changes sign across $a = c$, splitting the domain into the two symmetric subdomains $a \geq c$ and $c \geq a$ via $d = |a-c|$ and $v = 2\min(a,c)$ reduces $\frac{1}{\tilde{T}}\int_{a+b+c\leq\tilde{T}} e^{-a-b-c+\min(a,c)}\dd a\dd b\dd c$ to $f_{1,1,1/2}(\tilde{T})$. Overall, the six following elementary basis functions suffice:
\begin{equation}\label{eq:six_basis_functions_supp}
\begin{aligned}
    A(\tilde{T}) &= f_{110}(\tilde{T}) = 1 - \frac{2-(\tilde{T}+2)e^{-\tilde{T}}}{\tilde{T}}, & B(\tilde{T}) &= f_{112}(\tilde{T}) = \frac{1-2\tilde{T} e^{-\tilde{T}}-e^{-2\tilde{T}}}{2\tilde{T}},\\
    C(\tilde{T}) &= f_{111}(\tilde{T}) = \frac{1-(1+\tilde{T}+\tilde{T}^2/2)e^{-\tilde{T}}}{\tilde{T}}, & D(\tilde{T}) &= f_{122}(\tilde{T}) = \frac{1-4e^{-\tilde{T}}+(3+2\tilde{T})e^{-2\tilde{T}}}{4\tilde{T}},\\
    E(\tilde{T}) &= f_{123}(\tilde{T}) = \frac{(1-e^{-\tilde{T}})^3}{6\tilde{T}}, & F(\tilde{T}) &= f_{1,1,1/2}(\tilde{T}) = \frac{2+(2\tilde{T}+6)e^{-\tilde{T}}-8e^{-\tilde{T}/2}}{\tilde{T}}.
\end{aligned}
\end{equation}
For instance, expanding Eq.~\eqref{eq:F2_five_modes_supp} for the directed two-step pathway $K_{jl}K_{lk}$ ($l \notin \{j,k\}$) generates four transition sequences whose three-node transients cancel out at all times $T > 0$:
\begin{align}\label{eq:K2_pedagogical_assembly_supp}
    \eval{\moy{C_{jk}^{[2]}(T)}{\bm{\theta}_0,\bm{\omega}}}_{K_{jl}K_{lk}} &= \frac{K_{jl}K_{lk}}{4\gamma^2} \Bigg[ \underbrace{+\frac{1}{4}\;A(\tilde{T})}_{\bm{e}_l-\bm{e}_k \to \bm{0}} \;\; \underbrace{-\frac{1}{4}\;\chi_2^2 B(\tilde{T})}_{\bm{e}_l-\bm{e}_k \to 2(\bm{e}_l-\bm{e}_k)} \;\; \underbrace{-\frac{1}{4}\;\chi_2^2 D(\tilde{T})}_{\substack{2\bm{e}_j-\bm{e}_k-\bm{e}_l\\ \to 2(\bm{e}_j-\bm{e}_k)}} \;\; \underbrace{+\frac{1}{4}\;\chi_2^2 D(\tilde{T})}_{\substack{2\bm{e}_j-\bm{e}_k-\bm{e}_l\\ \to 2(\bm{e}_j-\bm{e}_l)}} \Bigg] \notag\\
    &= \frac{K_{jl}K_{lk}}{16\gamma^2}\Big[ A(\tilde{T}) - \chi_2^2 B(\tilde{T}) \Big].
\end{align}
Grouping all products of two coupling entries into the persistent structural combination
\begin{equation}\label{eq:M0_def_supp}
    \mathcal{M}_{0,jk} := \sum_{l \notin \{j,k\}} \Big( 2K_{jl}K_{kl} + K_{jl}K_{lk} + K_{kl}K_{lj} \Big)
\end{equation}
and the seven transient quadratic combinations ($L := \{1,\dots,N\}\setminus\{j,k\}$)
\begin{equation}\label{eq:M1_M7_def_supp}
\begin{aligned}
    \mathcal{M}_{1,jk} &= (K_{jk}+K_{kj})^2, & \mathcal{M}_{2,jk} &= \sum_{l\in L}(K_{jk}K_{jl}+K_{kj}K_{kl}),\\
    \mathcal{M}_{3,jk} &= \sum_{l\in L}(K_{jk}K_{kl}+K_{kj}K_{jl}), & \mathcal{M}_{4,jk} &= \sum_{l\in L}(K_{jl}^2+K_{kl}^2),\\
    \mathcal{M}_{5,jk} &= \sum_{\substack{l,h\in L\\ l<h}}(K_{jl}K_{jh}+K_{kl}K_{kh}), & \mathcal{M}_{6,jk} &= \sum_{l\in L}(K_{jl}K_{lj}+K_{kl}K_{lk}),\\
    \mathcal{M}_{7,jk} &= \sum_{\substack{l,h\in L\\ l\neq h}}\big[(K_{jl}+K_{kl})K_{lh} + 2K_{jl}K_{kh}\big],
\end{aligned}
\end{equation}
yields the exact ensemble-averaged second-order coefficient at finite observation time $T$:
\begin{equation}\label{eq:C2_finite_exact_supp}
    \moy{C_{jk}^{[2]}(T)}{\bm{\theta}_0,\bm{\omega}} = \frac{1}{16\gamma^2}\left[ P(\tilde{T},\kappa)\mathcal{M}_{0,jk} + \sum_{a=1}^7 b_a(\tilde{T},\kappa)\mathcal{M}_{a,jk} \right] \qquad (j \neq k),
\end{equation}
where the scalar prefactors are given explicitly by
\begin{equation}\label{eq:P_and_ba_supp}
\begin{aligned}
    P(\tilde{T},\kappa) &= A(\tilde{T}) - \chi_2^2 B(\tilde{T}),\\
    b_1(\tilde{T},\kappa) &= 2(\chi_3^2 E - \chi_1^2 B),\\
    b_2(\tilde{T},\kappa) &= -2\chi_1^2 B - 2\chi_1^2 \chi_2 D + 4\chi_1 \chi_2 \chi_3 E,\\
    b_3(\tilde{T},\kappa) &= \chi_1^2 F - (1+\chi_2)\chi_1^2 B - 2\chi_1^2 \chi_2 D + 3\chi_1 \chi_2 \chi_3 E,\\
    b_4(\tilde{T},\kappa) &= -2\chi_1^2 B + 2\chi_1 \chi_2 \chi_3 E,\\
    b_5(\tilde{T},\kappa) &= -4\chi_1^4 D + 4\chi_1^3 \chi_3 E,\\
    b_6(\tilde{T},\kappa) &= \chi_1^2\big[(1-\chi_2/2)C - (1+\chi_2/2)B\big] + \chi_1 \chi_2 \chi_3 E,\\
    b_7(\tilde{T},\kappa) &= \chi_1^2\big(C - \chi_2 B - \chi_2 D + \chi_2^2 E\big).
\end{aligned}
\end{equation}
As $\tilde{T} = 2\gamma T \to \infty$, Eq.~\eqref{eq:six_basis_functions_supp} gives $A(\tilde{T}) \to 1$ and $B(\tilde{T}), C(\tilde{T}), D(\tilde{T}), E(\tilde{T}), F(\tilde{T}) \to 0$ as $\bigO(\tilde{T}^{-1})$. Consequently, $P(\tilde{T},\kappa) \to 1$ and $b_a(\tilde{T},\kappa) \to 0$ for all $a \in \{1,\dots,7\}$ and all $\kappa \in [0,\infty)$, recovering Eq.~\eqref{eq:C2_net_assembly_supp} and Theorem~\ref{thm:persistent_coefficients_supp}.

\begin{remark}[finite-time transient correlations]\label{rem:finite_time_fc_supp}
    Apart from providing the long-time limit $\tilde{T} \to \infty$ summarized in Theorem~\ref{thm:persistent_coefficients_supp}, Eqs.~\eqref{eq:C0_finite_supp}, \eqref{eq:C1_finite_supp}, and \eqref{eq:C2_finite_exact_supp} also provide the exact finite-time perturbative coefficients through second order for arbitrary observation time $T > 0$ ($\tilde{T} = 2\gamma T$) and initial-phase concentration $\kappa \geq 0$. The decomposition in Eq.~\eqref{eq:C2_finite_exact_supp} separates the structural motif combinations $\mathcal{M}_a(K)$ from their scalar weights, which depend on the observation time and the initial-phase distribution. Hence, $\tilde{T} = 2\gamma T$ and $\kappa$ govern the finite-time contributions of the structural motifs encoded in $K$. For uniform initial phases, $\chi_m(0)=0$ for every $m\neq 0$, so that $b_a (\tilde{T}, 0) = 0$ for $a=1, \dots, 7$, and $P(\tilde{T}, 0)= A(\tilde{T})$. Hence, all additional transient motif combinations $\{\mathcal{M}_1,\dots, \mathcal{M}_7\}$ are suppressed by the initial-phase ensemble averaging at $\kappa =0$. Whenever $\kappa > 0$, the nonzero circular moments $\chi_m(\kappa)$ of the von Mises distribution activate these transient structural motifs. These effects are transient rather than persistent; indeed, as $\tilde{T}\to\infty$, $P(\tilde{T}, \kappa)\to 1$ and $b_a (\tilde{T}, \kappa) \to 0$, with corrections of order $\bigO(\tilde{T}^{-1})$ for every fixed $\kappa\geq0$.
    Thus, the initial-phase concentration $\kappa$ governs the transient activation of structural motifs at finite $\tilde{T}$, while leaving the persistent motifs unchanged.
\end{remark}

\subsection{Synthesis of transition-sequence selection through second order}\label{sec:synthesis_table_supp}
Table~\ref{tab:fourier_duhamel_synthesis} summarizes the selection of structural motifs across all mode transition sequences through second perturbative order for arbitrary von Mises concentration $\kappa \in [0,\infty)$. All sequences are governed by three selection rules:
\begin{enumerate}
    \item \textit{Absorption of the zero mode ($\bm{m} = \bm{0}$):} Reaching $\bm{0}$ at $r=1$ sets all mode coordinates to zero ($m_q = 0$, $\mathcal{F}_{\bm{0}}^{[1]}(s_1) \equiv 0$), blocking any subsequent transition.
    \item \textit{Dephasing suppression of nonclosing sequences ($\bm{p} \neq \bm{0}$):} Every sequence ending at a nonzero mode retains uncompensated oscillator phases across $[0,t]$ ($\|\bm{\tau}\|_1 \geq \frac{2}{3}t$, Lemma~\ref{lem:nonclosing_decay_supp}); it vanishes identically for all $t \geq 0$ under uniform initial phases ($\kappa = 0$) and decays as $\bigO(\tilde{T}^{-1})$ under time averaging for any $\kappa > 0$.
    \item \textit{Multiplicity of closing sequences ($\bm{p} = \bm{0}$):} Every closing sequence has terminal moment $\chi_0(\kappa) = 1$ (rendering $\mathcal{C}^{[r]}$ independent of $\kappa$) and carries the same elementary weight $\frac{1}{4\gamma}$ (at $r=1$) or $\frac{1}{16\gamma^2}$ (at $r=2$). A common input $j \leftarrow l \rightarrow k$ ($KK^\T$) admits two causal time-orderings on $0 \leq s_2 \leq s_1 \leq t$, whereas a directed two-step pathway $k \to l \to j$ ($K^2$) or $j \to l \to k$ ($(K^2)^\T$) admits only one.
\end{enumerate}

\begin{table}[!ht]
    \centering
    \footnotesize
    \begin{tabular*}{\textwidth}{@{\extracolsep{\fill}} c l c c c c c @{}}
    \toprule
    \textbf{Order} & \textbf{Structural pathway} & \textbf{Mode} & \textbf{Mode} & \textbf{Exposure} & \textbf{Initial} & \textbf{Persistent} \\
    $r$ & ($L := \{1,\dots,N\}\setminus\{j,k\}$) & $\bm{m}$ & $\bm{p}$ & $\|\bm{\tau}\|_1$ & \textbf{moment} & \textbf{coeff.} \\
    \midrule
    $0$ & $\delta_{jk}$ ($j = k$) & -- & $\bm{0}$ & $0$ & $\chi_0 = 1$ & $1$ \\
    $0$ & $1 - \delta_{jk}$ ($j \neq k$) & -- & $\bm{n}$ & $2t$ & $\chi_1^2$ & $0$ \\
    \midrule
    $1$ & $K_{jk} + K_{kj}$ & $\bm{0}$ & -- & $2(t-s_1)$ & $\chi_0 = 1$ & $\frac{1}{4\gamma}$ \\
    $1$ & $K_{jk} + K_{kj}$ & $2\bm{n}$ & -- & $2(t+s_1)$ & $\chi_2^2$ & $0$ \\
    $1$ & $\sum_{l\in L}(K_{jl} + K_{kl})$ & $\bm{m} \neq \bm{0}$ & -- & $\geq 2t$ & $\chi_1^2,\; \chi_1^2 \chi_2$ & $0$ \\
    \midrule
    $2$ & $(K_{jk} + K_{kj})\mathcal{F}_{\bm{0}}^{[1]}(s_1)$ & $\bm{0}$ & -- & -- & -- & $0$ \\
    $2$ & $\sum_{l\in L} K_{jl}K_{lk} = [K^2]_{jk}$ & $\bm{e}_l-\bm{e}_k$ & $\bm{0}$ & $2(t-s_2)$ & $\chi_0 = 1$ & $\frac{1}{16\gamma^2}$ \\
    $2$ & $\sum_{l\in L} K_{kl}K_{lj} = [(K^2)^\T]_{jk}$ & $\bm{e}_j-\bm{e}_l$ & $\bm{0}$ & $2(t-s_2)$ & $\chi_0 = 1$ & $\frac{1}{16\gamma^2}$ \\
    $2$ & $\sum_{l\in L} K_{jl}K_{kl} = [KK^\T]_{jk}$ & $\bm{e}_l-\bm{e}_k,\; \bm{e}_j-\bm{e}_l$ & $\bm{0}$ & $2(t-s_2)$ & $\chi_0 = 1$ & $\frac{2}{16\gamma^2} = \frac{1}{8\gamma^2}$ \\
    $2$ & $[K^\T K]_{jk},\; (K_{jk}+K_{kj})^2,\text{ etc.}^\ast$ & $\bm{m} \neq \bm{0}$ & $\bm{p} \neq \bm{0}$ & $\geq \frac{2}{3}t$ & $\prod_v \chi_{p_v}$ & $0$ \\
    \bottomrule
    \end{tabular*}
    \caption{Summary of transition-sequence selection in the Fourier--Duhamel hierarchy through second perturbative order for arbitrary von Mises concentration $\kappa \in [0,\infty)$. For $j \neq k$, $\bm{n} = \bm{e}_j - \bm{e}_k$, $0 \leq s_2 \leq s_1 \leq t \leq T$ denote the ordered interaction times, $\|\bm{\tau}\|_1$ is the $\ell_1$-norm of the signed exposure-time vector in Eq.~\eqref{eq:freq_char_supp}, and $\chi_m(\kappa) = I_{|m|}(\kappa)/I_0(\kappa)$. Sequences terminating at $\bm{0}$ have bounded relative exposure $2(t-s_1)$ or $2(t-s_2)$ and yield persistent prefactors in $\mathcal{C}_{jk}^{[r]}$ independent of initial-phase concentration $\kappa$ (last column, multiplying the structural pathway in the second column), whereas all nonclosing sequences satisfy $\|\bm{\tau}\|_1 \geq c_{\mathrm{seq}}t$ (Lemma~\ref{lem:nonclosing_decay_supp}) and vanish at rate $\bigO((\gamma T)^{-1})$ as $T\to\infty$. [$^\ast$] Encompasses all remaining quadratic products of $K$ ($\mathcal{M}_1, \dots, \mathcal{M}_7$ in Eq.~\eqref{eq:M1_M7_def_supp}, including common outputs $\sum_{l\in L} K_{lj}K_{lk}$, direct-link squares, and degree-weighted terms), none of which can close onto $\bm{p}=\bm{0}$.}\label{tab:fourier_duhamel_synthesis}
\end{table}

Combining the persistent coefficients $\mathcal{C}^{[0]} = \I$, $\mathcal{C}^{[1]}$, and $\mathcal{C}^{[2]}$ established in Theorem~\ref{thm:persistent_coefficients_supp} and summarized in Table~\ref{tab:fourier_duhamel_synthesis}, we define the second-order persistent correlation prediction $\hat{\mathcal{C}} \equiv \hat{\mathcal{C}}_{\le 2} := \mathcal{C}^{[0]} + \hat{\lambda}\mathcal{C}^{[1]} + \hat{\lambda}^2\mathcal{C}^{[2]}$, which takes the closed matrix form
\begin{equation}\label{eq:final_prediction_universal_supp}
    \hat{\mathcal{C}} = \I + \frac{\hat{\lambda}}{4\gamma}\Big(K + K^\T\Big) + \frac{\hat{\lambda}^2}{8\gamma^2}\,\off\!\Big(KK^\T\Big) + \frac{\hat{\lambda}^2}{16\gamma^2}\,\off\!\Big(K^2 + (K^2)^\T\Big).
\end{equation}
By construction, the truncated prediction $\hat{\mathcal{C}}$ sums the asymptotic $T\to\infty$ limits of the individual Taylor coefficients through second order; it is invariant across all initial-phase concentrations $\kappa \in [0,\infty)$ and locations $\mu_0 \in [0,2\pi)$, unifying the uniform-phase ($\kappa = 0$) and identical-phase ($\kappa \to \infty$) limits within a single algebraic expression.

\subsection{Equivalence with sinusoidal coactivity and relation to the Kuramoto order parameter}\label{sec:cosine_equivalence}
\subsubsection{Sinusoidal activity}
Consider the time-averaged sinusoidal coactivity matrix $S(T;\hat{\lambda})$ with entries
\begin{equation}\label{eq:sinusoidal_correlation_definition}
    S_{jk}(T;\hat{\lambda}) := \frac{2}{T}\int_0^T \sin\theta_j(t)\sin\theta_k(t)\dd t = C_{jk}(T;\hat{\lambda}) - H_{jk}(T;\hat{\lambda}),
\end{equation}
where $H_{jk}(T;\hat{\lambda}) := \frac{1}{T}\int_0^T \cos\big(\theta_j(t)+\theta_k(t)\big)\dd t$, and let $S_{jk}^{[r]}(T) := \frac{1}{r!}\eval{\pdv[r]{S_{jk}(T;\hat{\lambda})}{\hat{\lambda}}}_{\hat{\lambda}=0}$ denote its order-$r$ perturbative coefficient at fixed $T$.

\begin{proposition}[equivalence with sinusoidal coactivity]\label{prop:sinusoidal_equivalence_supp}
    For every perturbative order $r \geq 0$ and any initial-phase concentration $\kappa \in [0,\infty)$, the ensemble-averaged coefficients of $S_{jk}(T;\hat{\lambda})$ and $C_{jk}(T;\hat{\lambda})$ coincide in the long-time limit:
    \begin{equation}\label{eq:sinusoidal_limit_equality_supp}
        \lim_{T\to\infty}\moy{S_{jk}^{[r]}(T)}{\bm{\theta}_0,\bm{\omega}} = \mathcal{C}_{jk}^{[r]}.
    \end{equation}
    Furthermore, for uniform initial phases ($\kappa = 0$), the exact nonperturbative expectations satisfy $\moy{S_{jk}(T;\hat{\lambda})}{\bm{\theta}_0,\bm{\omega}} = \moy{C_{jk}(T;\hat{\lambda})}{\bm{\theta}_0,\bm{\omega}}$ at every finite observation time $T > 0$.
\end{proposition}

\begin{proof}
    By the same Leibniz interchange as in Lemma~\ref{lem:observable_to_fourier_supp}, $\moy{H_{jk}^{[r]}(T)}{\bm{\theta}_0} = \frac{1}{T}\int_0^T \Re\big\{\mathcal{F}_{\bm{n}_+}^{[r]}(t\mid\bm{\omega})\big\}\dd t$, where $\bm{n}_+ = \bm{e}_j + \bm{e}_k$ (reducing to $2\bm{e}_j$ for $j=k$) has component sum $\bm{1}^\T\bm{n}_+ = 2$. Because every transition in Lemma~\ref{lem:exact_hierarchy_supp} conserves the total index sum, every mode $\bm{m}_s$ reached at any order $r \geq 0$ from $\bm{n}_+$ satisfies $\bm{1}^\T\bm{m}_s = 2$. Consequently, the exposure-time vector $\bm{\tau}$ of every $r$-step sequence satisfies $\bm{1}^\T\bm{\tau} = 2t$ throughout the ordered time domain, and the triangle inequality enforces $\|\bm{\tau}\|_1 \geq |\bm{1}^\T\bm{\tau}| = 2t$. Applying Lemma~\ref{lem:char_functions_supp} and Theorem~\ref{thm:duhamel_recursion_supp} bounds the frequency-averaged mode at order $r$ by $\big|\moy{\mathcal{F}_{\bm{n}_+}^{[r]}(t)}{\bm{\omega}}\big| \leq D_r \frac{t^r}{r!}e^{-2\gamma t}$ for a finite constant $D_r \geq 0$. Time averaging over $[0,T]$ via Lemma~\ref{lem:fubini_exchange_supp} yields
    \begin{equation}
        \Big|\moy{H_{jk}^{[r]}(T)}{\bm{\theta}_0,\bm{\omega}}\Big| \leq \frac{D_r}{T}\int_0^T \frac{t^r}{r!}e^{-2\gamma t}\dd t \leq \frac{D_r}{(2\gamma)^{r+1}T} \xrightarrow[T\to\infty]{} 0,
    \end{equation}
    which establishes Eq.~\eqref{eq:sinusoidal_limit_equality_supp} by linearity from Eq.~\eqref{eq:sinusoidal_correlation_definition}. Finally, at $\kappa = 0$, the uniform distribution on $[0,2\pi)^N$ is invariant under the global phase shift $\theta_l \mapsto \theta_l + \pi/2$ for all $l \in \{1,\dots,N\}$; because Eq.~\eqref{eq:kuramoto_supp} depends only on phase differences, this shift leaves $\theta_j(t)-\theta_k(t)$ and $C_{jk}(T;\hat{\lambda})$ invariant while sending $\theta_j(t)+\theta_k(t) \mapsto \theta_j(t)+\theta_k(t)+\pi$, which reverses the sign of $H_{jk}(T;\hat{\lambda})$. Symmetry therefore implies $\moy{H_{jk}(T;\hat{\lambda})}{\bm{\theta}_0,\bm{\omega}} = 0$ and $\moy{S_{jk}(T;\hat{\lambda})}{\bm{\theta}_0,\bm{\omega}} = \moy{C_{jk}(T;\hat{\lambda})}{\bm{\theta}_0,\bm{\omega}}$ for all $T > 0$.
\end{proof}

\subsubsection{Relation to the Kuramoto order parameter}\label{sec:relation_to_order_parameter}
The global Kuramoto order parameter $Z(t;\hat{\lambda}) = R(t;\hat{\lambda})e^{i\Psi(t;\hat{\lambda})} := \frac{1}{N}\sum_{j=1}^N e^{i\theta_j(t;\hat{\lambda})}$ measures macroscopic phase synchronization across the network. Its time-averaged squared modulus over $[0,T]$ is linked to the pairwise cosine correlation matrix $C(T;\hat{\lambda})$ of Eq.~\eqref{eq:cosine_obs_def_supp} by the exact algebraic identity
\begin{equation}\label{eq:U2_definition_finite_T}
    U_2(T;\hat{\lambda}) := \frac{1}{T}\int_0^T R(t;\hat{\lambda})^2\dd t = \frac{1}{N^2}\sum_{j,k=1}^N C_{jk}(T;\hat{\lambda}) = \frac{1}{N^2}\bm{1}^\T C(T;\hat{\lambda})\bm{1}.
\end{equation}

\begin{corollary}[persistent mean-square global coherence]\label{cor:kuramoto_order_parameter_supp}
    Under the hypotheses of Theorem~\ref{thm:persistent_coefficients_supp}, the persistent perturbative coefficients $\mathcal{U}_2^{[r]} := \lim_{T\to\infty}\moy{U_2^{[r]}(T)}{\bm{\theta}_0,\bm{\omega}} = \frac{1}{N^2}\bm{1}^\T\mathcal{C}^{[r]}\bm{1}$ of $U_2(T;\hat{\lambda})$ are independent of $\kappa \in [0,\infty)$ and $\mu_0 \in [0,2\pi)$ for $r \in \{0,1,2\}$. Assembling the coefficients $\mathcal{U}_2^{[r]}$ through second order yields the prediction
    \begin{align}\label{eq:U2_persistent_supp}
        \hat{\mathcal{U}}_2 :={}& \mathcal{U}_2^{[0]} + \hat{\lambda}\mathcal{U}_2^{[1]} + \hat{\lambda}^2\mathcal{U}_2^{[2]} = \frac{1}{N^2}\bm{1}^\T\hat{\mathcal{C}}\bm{1} \notag\\
        ={}& \frac{1}{N} + \frac{\hat{\lambda}}{4\gamma N^2}\sum_{j \neq k} \Big(K_{jk} + K_{kj}\Big) + \frac{\hat{\lambda}^2}{16\gamma^2 N^2}\sum_{j \neq k}\Big[ 2\big(KK^\T\big)_{jk} + \big(K^2 + (K^2)^\T\big)_{jk} \Big],
    \end{align}
    which defines the second-order prediction for the \emph{persistent mean-square global coherence} (i.e., the persistent ensemble-averaged mean-square Kuramoto order parameter).
\end{corollary}

\begin{proof}
    Differentiating the finite sum~\eqref{eq:U2_definition_finite_T} $r$ times with respect to $\hat{\lambda}$ at $\hat{\lambda}=0$ at fixed $T$, taking the joint expectation $\moy{\cdot}{\bm{\theta}_0,\bm{\omega}}$, and passing to the limit $T\to\infty$ by linearity over the $N^2$ entries of $\mathcal{C}^{[r]}$ in Eqs.~\eqref{eq:thm_C0_supp}--\eqref{eq:thm_C2_supp} directly yields $\mathcal{U}_2^{[r]} = \frac{1}{N^2}\bm{1}^\T\mathcal{C}^{[r]}\bm{1}$ and Eq.~\eqref{eq:U2_persistent_supp}.
\end{proof}

In the unweighted all-to-all case $K \equiv \J-\I$ (with $\J := \bm{1}\bm{1}^\T$), Eq.~\eqref{eq:U2_persistent_supp} becomes
\begin{equation}\label{eq:U_hat_all_to_all_hatlambda}
    \hat{\mathcal{U}}_2^{\mathrm{all-to-all}} = \frac{1}{N} \left[ 1 + (N-1)\frac{\hat{\lambda}}{2\gamma} + (N-1)(N-2) \frac{\hat{\lambda}^2}{4\gamma^2} \right].
\end{equation}
Using the extensive coupling $\lambda = N \hat{\lambda}$, this result can be rewritten as
\begin{equation}\label{eq:U2_hat_all_to_all}
    \hat{\mathcal{U}}_2^{\mathrm{all-to-all}} = \frac{1}{N} \left[ 1 + \left(1-\frac{1}{N}\right) \frac{\lambda}{2\gamma} + \left(1-\frac{1}{N}\right) \left(1-\frac{2}{N}\right) \frac{\lambda^2}{4\gamma^2} \right]. 
\end{equation}
For $N\gg 1$, Eq.~\eqref{eq:U2_hat_all_to_all} becomes
\begin{equation}\label{eq:U2_hat_all_to_all_largeN}
    \hat{\mathcal{U}}_2^{\mathrm{all-to-all}} \simeq \frac{1}{N} \left[ 1 + \frac{\lambda}{2\gamma} + \frac{\lambda^2}{4\gamma^2} \right].
\end{equation}
This expression reproduces through second order the weak-coupling expansion of the classical subcritical finite-size fluctuation formula derived by Daido~\cite{daido_intrinsic_1990} and recently recovered using a shot-noise approach by Kirillov and Klinshov~\cite{kirillov_collective_2025},
\begin{align}\label{eq:U2_classical_all_to_all_expansion}
    \mathcal{U}_2^{\mathrm{all-to-all}} = \; \frac{1}{N} \frac{1}{1-\lambda/(2\gamma)} = \frac{1}{N} \left[ 1 + \frac{\lambda}{2\gamma} + \frac{\lambda^2}{4\gamma^2} + \dots \right],  \qquad \lambda<2\gamma.
\end{align}
Kirillov and Klinshov use the same angular-phase convention and set the Cauchy--Lorentz half-width to unity, so that their coupling parameter $K$ corresponds to $\lambda/\gamma$ in the present dimensionless normalization.

\paragraph{Finite-time transient regime of the order parameter.}
At any finite observation time $T > 0$ ($\tilde{T} = 2\gamma T$), projecting the exact finite-time correlation coefficients of Eqs.~\eqref{eq:C0_finite_supp}, \eqref{eq:C1_finite_supp}, and \eqref{eq:C2_finite_exact_supp} onto $\frac{1}{N^2}\bm{1}^\T(\cdot)\bm{1}$ via Eq.~\eqref{eq:U2_definition_finite_T} characterizes the transient relaxation of $\moy{U_2(T;\hat{\lambda})}{\bm{\theta}_0,\bm{\omega}}$. In particular, at zeroth order ($r=0$), Eq.~\eqref{eq:C0_finite_supp} yields
\begin{equation}\label{eq:U2_0_finite_T_supp}
    \moy{U_2^{[0]}(T)}{\bm{\theta}_0,\bm{\omega}} = \frac{1}{N} + \left(1 - \frac{1}{N}\right) \chi_1(\kappa)^2\,\frac{1 - e^{-\tilde{T}}}{\tilde{T}},
\end{equation}
where $\chi_1(\kappa) = I_1(\kappa)/I_0(\kappa) = \lim_{N\to\infty}\moy{R(0)}{\bm{\theta}_0} \in [0,1]$ represents the initial macroscopic phase coherence at $t=0$. Under uncoupled rotation ($\hat{\lambda}=0$) for a system with Cauchy--Lorentz distributed natural frequencies, the instantaneous squared coherence decays at rate $2\gamma$ ($e^{-2\gamma t}$) by free kinematic phase mixing, whereas in the coupled subcritical regime ($0 < \lambda < 2\gamma$), collective interactions slow this relaxation to $e^{-(2\gamma - \lambda)t}$ in the continuum limit via generalized Landau damping~\cite{strogatz_stability_1991, strogatz_coupled_1992, ott_low_2008, chiba_proof_2015, dietert_stability_2016}.

Equation~\eqref{eq:U2_0_finite_T_supp} and the higher-order finite-$\tilde{T}$ corrections in Eqs.~\eqref{eq:C1_finite_supp} and \eqref{eq:C2_finite_exact_supp} highlight a scale separation between two observation regimes: for uniform initial phases ($\kappa = 0$, $\chi_m(0) = \delta_{m,0}$, modeling ongoing spontaneous activity), the transient term in Eq.~\eqref{eq:U2_0_finite_T_supp} and the motifs $\mathcal{M}_1, \dots, \mathcal{M}_7$ vanish identically at all $\tilde{T} > 0$; conversely, following a partial or complete initial phase alignment ($\kappa > 0$, as in phase-resetting protocols~\cite{tass_phase_1999, winfree_geometry_2001}), the initial macroscopic coherence induces an $\bigO\big(\chi_1(\kappa)^2 \tilde{T}^{-1}\big)$ transient contribution in Eq.~\eqref{eq:U2_0_finite_T_supp} that dominates the $\bigO(N^{-1})$ persistent finite-size fluctuation floor~\eqref{eq:U2_persistent_supp} until the observation time exceeds the crossover scale $\tilde{T} \gg N \chi_1(\kappa)^2$.

\subsection{Exact two-oscillator solution (\texorpdfstring{$N=2$}{N=2}) and non-commutativity of limits}\label{sec:N=2_exact_validation_for_order1}

We consider the minimal system of $N=2$ oscillators with an arbitrary directed structural connectivity matrix without self-loops ($K_{11}=K_{22}=0$), parameterized by the directed weights $K_{12}$ and $K_{21}$ (including unidirectional driver--response configurations where $K_{12}=0$ or $K_{21}=0$). The governing Kuramoto equations~\eqref{eq:kuramoto_supp} read
\begin{subequations}\label{eq:N2_kuramoto_supp}
\begin{align}
    \dot{\theta}_1 &= \omega_1 + \hat{\lambda} K_{12} \sin(\theta_2 - \theta_1),\\
    \dot{\theta}_2 &= \omega_2 + \hat{\lambda} K_{21} \sin(\theta_1 - \theta_2).
\end{align}
\end{subequations}
Introducing the relative phase $\phi(t) := \theta_1(t) - \theta_2(t)$ with initial value $\phi_0 = \theta_{01} - \theta_{02}$, the natural-frequency detuning $\Delta\omega := \omega_1 - \omega_2$, and the net pairwise coupling $K_{\mathrm{eff}} := \hat{\lambda}(K_{12} + K_{21})$, subtracting the two equations in~\eqref{eq:N2_kuramoto_supp} yields the autonomous Adler equation~\cite{strogatz_nonlinear_2018},
\begin{equation}\label{eq:adler_N2_supp}
    \dot{\phi} = \Delta\omega - K_{\mathrm{eff}} \sin\phi, \qquad \phi(0) = \phi_0.
\end{equation}
Because $\omega_1$ and $\omega_2$ are independent Cauchy--Lorentz variables of half-width $\gamma$, their difference $\Delta\omega$ follows a centered Cauchy--Lorentz distribution of half-width dispersion $2\gamma$,
\begin{equation}\label{eq:rho_Delta_N2_supp}
    \rho_{\Delta}(\Delta\omega) = \frac{2\gamma}{\pi\big[(\Delta\omega)^2 + 4\gamma^2\big]}.
\end{equation}

\paragraph{Exact persistent correlation and weak-coupling expansion.}
At fixed $\Delta\omega$ and $K_{\mathrm{eff}} \neq 0$, the long-time behavior of $C_{12}(T;\hat{\lambda}) = \frac{1}{T}\int_0^T \cos\phi(t)\dd t$ splits into two regimes across the synchronization threshold $|\Delta\omega| = |K_{\mathrm{eff}}|$:
\begin{itemize}
    \item \textit{Phase-drifting regime ($|\Delta\omega| > |K_{\mathrm{eff}}|$):} The phase difference $\phi(t)$ winds monotonically around the circle with period $T_{\mathrm{slip}} = \int_0^{2\pi}\frac{\dd\phi}{|\Delta\omega - K_{\mathrm{eff}}\sin\phi|}$. Over each period, $\int_0^{2\pi}\frac{\cos\phi}{\Delta\omega - K_{\mathrm{eff}}\sin\phi}\dd\phi = -\frac{1}{K_{\mathrm{eff}}}\eval{\ln|\Delta\omega - K_{\mathrm{eff}}\sin\phi|}_0^{2\pi} = 0$, so $\lim_{T\to\infty} C_{12}(T;\hat{\lambda}) = 0$.
    \item \textit{Phase-locked regime ($|\Delta\omega| < |K_{\mathrm{eff}}|$):} For almost every initial condition $\phi_0$, $\phi(t)$ converges to the unique stable fixed point $\phi^*$ satisfying $\sin\phi^* = \Delta\omega/K_{\mathrm{eff}}$ and $K_{\mathrm{eff}}\cos\phi^* > 0$, yielding $\lim_{T\to\infty} C_{12}(T;\hat{\lambda}) = \cos\phi^* = \sgn(K_{\mathrm{eff}})\sqrt{1 - (\Delta\omega/K_{\mathrm{eff}})^2}$, independently of $\phi_0$.
\end{itemize}
Because $|C_{12}(T;\hat{\lambda})| \leq 1$ is uniformly bounded for all $T > 0$, the Dominated Convergence Theorem guarantees that the infinite-time limit and the ensemble average commute for the \textit{exact} observable. Integrating over the locked interval $(-|K_{\mathrm{eff}}|, |K_{\mathrm{eff}}|)$ with the change of variable $\Delta\omega = |K_{\mathrm{eff}}|\sin u$ gives the exact closed-form persistent correlation:
\begin{align}\label{eq:exact_weak_coupling_corrN2}
    \lim_{T\to\infty}\moy{C_{12}(T;\hat{\lambda})}{\bm{\theta}_0,\bm{\omega}} &= \moy{\lim_{T\to\infty} C_{12}(T;\hat{\lambda})}{\bm{\theta}_0,\bm{\omega}}
    = \sgn(K_{\mathrm{eff}})\int_{-|K_{\mathrm{eff}}|}^{|K_{\mathrm{eff}}|} \sqrt{1 - \frac{(\Delta\omega)^2}{K_{\mathrm{eff}}^2}}\;\rho_{\Delta}(\Delta\omega)\dd(\Delta\omega) \notag\\
    &= \frac{K_{\mathrm{eff}}}{2\gamma + \sqrt{4\gamma^2 + K_{\mathrm{eff}}^2}}
    = \frac{\hat{\lambda}(K_{12} + K_{21})}{4\gamma} - \frac{\hat{\lambda}^3(K_{12} + K_{21})^3}{64\gamma^3} + \bigO\big(\hat{\lambda}^5\big).
\end{align}

Equation~\eqref{eq:exact_weak_coupling_corrN2} validates two structural properties of the perturbative prediction~\eqref{eq:final_prediction_universal_supp}. First, the linear term $\bigO(\hat{\lambda})$ recovers the exact first-order coefficient $\mathcal{C}_{12}^{[1]} = \frac{K_{12}+K_{21}}{4\gamma}$ for any initial-phase concentration $\kappa \in [0,\infty)$. Second, the exact expansion contains no quadratic term $\bigO(\hat{\lambda}^2)$, which matches the algebraic vanishing of length-two pathways for $N=2$ ($\mathcal{C}_{12}^{[2]} = 0$, since the mediator set $L = \{1,\dots,N\}\setminus\{1,2\}$ is empty). Testing the second-order motifs $KK^\T$ and $K^2 + (K^2)^\T$ therefore requires $N \geq 3$.

\paragraph{Non-commutativity of $T\to\infty$ and $\moy{\cdot}{\bm{\omega}}$ for the perturbative coefficient.}
In contrast to the bounded exact correlation~\eqref{eq:exact_weak_coupling_corrN2}, the individual Taylor coefficient $C_{12}^{[1]}(T) = \eval{\pdv{C_{12}(T;\hat{\lambda})}{\hat{\lambda}}}_{\hat{\lambda}=0}$ is not uniformly bounded in $T$, so taking $T\to\infty$ before or after the frequency average produces distinct results. Expanding the solution of Eq.~\eqref{eq:adler_N2_supp} as $\phi(t) = \phi_0 + \Delta\omega\;t + \hat{\lambda}(K_{12}+K_{21})\eta(t) + \bigO_T(\hat{\lambda}^2)$ gives $\dot{\eta}(t) = -\sin(\phi_0 + \Delta\omega\;t)$ with $\eta(0)=0$, so that $\eta(t) = \frac{\cos(\phi_0+\Delta\omega t) - \cos\phi_0}{\Delta\omega}$. Substituting into $\cos\phi(t) = \cos(\phi_0+\Delta\omega t) - \hat{\lambda}(K_{12}+K_{21})\eta(t)\sin(\phi_0+\Delta\omega t) + \bigO_T(\hat{\lambda}^2)$ and integrating over $t \in [0,T]$ yields, for $\Delta\omega \neq 0$,
\begin{equation}\label{eq:C12_1_pointwise_supp}
    C_{12}^{[1]}(T) = \frac{K_{12}+K_{21}}{T(\Delta\omega)^2}\left\{ \cos\phi_0\big[\cos\phi_0 - \cos(\phi_0+\Delta\omega T)\big] - \frac{1}{4}\big[\cos(2\phi_0) - \cos(2\phi_0+2\Delta\omega T)\big] \right\}.
\end{equation}
\begin{enumerate}
    \item \textit{Limit $T\to\infty$ taken prior to natural-frequency ensemble averaging:} For every fixed $\Delta\omega \neq 0$ and every $\phi_0$, the bracket in Eq.~\eqref{eq:C12_1_pointwise_supp} is bounded in magnitude by $5/2$, so $\lim_{T\to\infty} C_{12}^{[1]}(T) = 0$ almost surely (since the resonant set $\Delta\omega = 0$, where $C_{12}^{[1]}(T) = \frac{1}{2}(K_{12}+K_{21})T\sin^2\phi_0$, has Lebesgue and Cauchy--Lorentz measure zero). Consequently,
    \begin{equation}\label{eq:wrong_order_limit_supp}
        \moy{\lim_{T\to\infty} C_{12}^{[1]}(T)}{\bm{\theta}_0,\bm{\omega}} = 0.
    \end{equation}
    \item \textit{Ensemble averaging at finite $T$ prior to $T\to\infty$:} Averaging Eq.~\eqref{eq:C12_1_pointwise_supp} first over the von Mises initial phases ($\moy{\cos^2\phi_0}{\bm{\theta}_0} = \frac{1+\chi_2^2}{2}$, $\moy{\cos(2\phi_0)}{\bm{\theta}_0} = \chi_2^2$) gives
    \begin{equation}\label{eq:C12_1_phase_avg_supp}
        \moy{C_{12}^{[1]}(T)}{\bm{\theta}_0} = \frac{K_{12}+K_{21}}{T(\Delta\omega)^2}\left[ \frac{1+\chi_2^2}{2}\big(1 - \cos(\Delta\omega T)\big) - \frac{\chi_2^2}{4}\big(1 - \cos(2\Delta\omega T)\big) \right].
    \end{equation}
    Setting $y = \Delta\omega\;T$ ($\dd(\Delta\omega) = \dd y / T$) in the Cauchy--Lorentz integral over $\rho_{\Delta}$ absorbs the $1/T$ prefactor into the rescaled near-resonant band $|\Delta\omega| = \bigO(T^{-1})$:
    \begin{align}\label{eq:correct_order_limit_supp}
        \lim_{T\to\infty}\moy{C_{12}^{[1]}(T)}{\bm{\theta}_0,\bm{\omega}} &= (K_{12}+K_{21})\lim_{T\to\infty}\int_{-\infty}^\infty \rho_{\Delta}\!\left(\frac{y}{T}\right)\frac{1}{y^2}\left[ \frac{1+\chi_2^2}{2}(1-\cos y) - \frac{\chi_2^2}{4}(1-\cos 2y) \right]\dd y \notag\\
        &= (K_{12}+K_{21})\;\rho_{\Delta}(0)\left[ \frac{1+\chi_2^2}{2}\pi - \frac{\chi_2^2}{4}(2\pi) \right] = \frac{K_{12}+K_{21}}{4\gamma},
    \end{align}
    where passing the limit inside the integral is justified by dominated convergence since $\rho_{\Delta}(y/T) \leq \rho_{\Delta}(0) = \frac{1}{2\pi\gamma}$, and we used $\int_{-\infty}^\infty \frac{1-\cos(cy)}{y^2}\dd y = \pi|c|$.
\end{enumerate}
Comparing Eqs.~\eqref{eq:wrong_order_limit_supp} and \eqref{eq:correct_order_limit_supp} with the exact expansion~\eqref{eq:exact_weak_coupling_corrN2} confirms that averaging at finite $T$ before taking $T\to\infty$ is essential to capture the cumulative $\bigO(1)$ contribution of the shrinking near-resonant frequency band $|\Delta\omega| = \bigO(T^{-1})$.

\section{Minimum structure--correlation distance}\label{sec:optimal_sc_fc}

As justified in the main manuscript, identifying the regime where the off-diagonal correlation matrix most closely reflects $K$ is formulated as an optimization problem with respect to the dimensionless effective coupling
\begin{equation}\label{eq:def_Lambda}
    \Lambda := \frac{\hat{\lambda}}{\gamma}.
\end{equation}
Throughout this section, we consider a nontrivial undirected network structure $K=K^\T$ without self-loops ($\diag(K) = 0$, $\|K\|_F > 0$). By Theorem~\ref{thm:persistent_coefficients_supp} and Eq.~\eqref{eq:final_prediction_universal_supp}, the second-order persistent correlation prediction $\hat{\mathcal{C}}(\Lambda) \equiv \hat{\mathcal{C}}_{\le 2}(\Lambda)$ reduces to
\begin{equation}
    \hat{\mathcal{C}}(\Lambda) = \I + \frac{\Lambda}{2}K + \frac{\Lambda^2}{4}\widetilde{K},
\end{equation}
where the off-diagonal second-order structural matrix is defined via $\off(X) = X - \diag(X)$ as
\begin{equation}\label{eq:tilde_K_def_supp}
    \widetilde{K} := \off(K^2) = K^2 - \diag(K^2).
\end{equation}

\subsection{Normalized off-diagonal Frobenius distance}
As defined in the main text, the normalized off-diagonal Frobenius distance $d_K(X,Y) := \|\off(X) - \off(Y)\|_F / \| K \|_F$ quantifies the direct structure--correlation correspondence between the off-diagonal entries of $X=K$ and $Y=\hat{\mathcal{C}}(\Lambda)$ (the $K$ subscript is dropped hereafter).

Because the diagonals of both $K$ and $\widetilde{K}$ vanish by construction, the direct structure--correlation comparison resides entirely in the off-diagonal entries. Indeed, including the trivial diagonal mismatch $(\hat{\mathcal{C}}_{jj}-K_{jj})^2 = (1-0)^2 = 1$ would merely add a constant offset $N$ independent of both $\Lambda$ and the network structure. Using the off-diagonal predicted correlation matrix
\begin{equation}\label{eq:C_bar_off_diag_supp}
    \off\big(\hat{\mathcal{C}}(\Lambda)\big) = \hat{\mathcal{C}}(\Lambda) - \diag\big(\hat{\mathcal{C}}(\Lambda)\big) = \frac{\Lambda}{2}K + \frac{\Lambda^2}{4}\widetilde{K},
\end{equation}
and noting that $\off(K) = K$, the normalized Frobenius distance simplifies to
\begin{equation}\label{eq:frobenius_distance_supp}
    d\big(K,\;\hat{\mathcal{C}}(\Lambda)\big) = \frac{\big\|\off\big(\hat{\mathcal{C}}(\Lambda)\big) - K\big\|_F}{\|K\|_F} = \frac{\left\|\big(\frac{\Lambda}{2}-1\big)K + \frac{\Lambda^2}{4}\widetilde{K}\right\|_F}{\|K\|_F}.
\end{equation}
Equivalently, we minimize the squared numerator $g(\Lambda) := \left\|\big(\frac{\Lambda}{2}-1\big)K + \frac{\Lambda^2}{4}\widetilde{K}\right\|_F^2$, so that
\begin{gather}\label{eq:alpha_start_argmin_supp}
    \Lambda^* \in \argmin_{\Lambda \geq 0}\left\|\Big(\frac{\Lambda}{2}-1\Big)K + \frac{\Lambda^2}{4}\widetilde{K}\right\|_F^2.
\end{gather}

\subsection{Expansion of the squared Frobenius distance}
Using the Frobenius inner product $\langle A,B \rangle_F = \Tr(A^\T B)$, the norm identity $\|M\|^2_F = \Tr(MM^\T)$, and the symmetry of both $K$ and $\widetilde{K}$, the function $g(\Lambda)$ expands into a quartic polynomial in $\Lambda$:
\begin{align}\label{eq:distance_frobenius_simplifiee}
    g(\Lambda) = \left(\frac{\Lambda}{2}-1\right)^2 \|K\|_F^2 + 2\left(\frac{\Lambda}{2}-1\right)\left(\frac{\Lambda^2}{4}\right)\Tr\big[ K\widetilde{K} \big] + \left(\frac{\Lambda^2}{4}\right)^2 \|\widetilde{K}\|_F^2.
\end{align}

\paragraph{Cross-term $\Tr[K\widetilde{K}]$.}
Using Eq.~\eqref{eq:tilde_K_def_supp} and $K_{jj}=0$, we obtain
\begin{align}\label{eq:trace_K_tilde_K}
    \Tr\Big[ K \widetilde{K} \Big] &= \Tr\Big[ K\big( K^2 - \diag(K^2) \big) \Big] \notag\\
    &= \Tr[K^3] - \underbrace{ \sum_{j=1}^N K_{jj}[K^2]_{jj} }_{=\; 0} = \Tr[K^3].
\end{align}

\paragraph{Quadratic term $\Tr[\widetilde{K}^2]$.}
Expanding $\Tr[\widetilde{K}^2]$ with $\widetilde{K} = K^2 - \diag(K^2)$ yields
\begin{align}\label{eq:quadratic_term_tr_tildeK2}
    \Tr[\widetilde{K}^2] = \Tr\Big[K^4\Big] - 2\Tr\Big[ K^2\diag(K^2) \Big] + \Tr\Big[ \big(\diag(K^2)\big)^2 \Big].
\end{align}
Since $\diag(K^2)$ is the diagonal matrix with entries $[K^2]_{jj}$, we have
\begin{equation}
    \Tr\Big[K^2\diag(K^2)\Big] = \sum_{j=1}^N\sum_{k=1}^N [K^2]_{jk}[K^2]_{kk}\delta_{kj} = \sum_{j=1}^N [K^2]_{jj}^2 = \Tr\Big[\big(\diag(K^2)\big)^2\Big],
\end{equation}
so that Eq.~\eqref{eq:quadratic_term_tr_tildeK2} simplifies to
\begin{equation}\label{eq:trace_tilde_K_squared}
    \Tr[\widetilde{K}^2] = \Tr\Big[ K^4 \Big] - \| \diag(K^2) \|_F^2.
\end{equation}

\paragraph{Quartic polynomial form.}
Substituting these identities into Eq.~\eqref{eq:distance_frobenius_simplifiee} and collecting powers of $\Lambda$ yields the quartic polynomial for the squared Frobenius distance:
\begin{equation}\label{eq:distance_frobenius_explicited}
    g(\Lambda) = c_4 \Lambda^4 + c_3 \Lambda^3 + c_2 \Lambda^2 + c_1 \Lambda + c_0,
\end{equation}
where the constant polynomial coefficients are determined by the following properties of the network structure:
\begin{subequations}\label{eq:polynomial_coeffs}
\begin{align}
    c_4 &= \frac{1}{16} \Big( \Tr[K^4] - \|\diag(K^2)\|_F^2 \Big), \\
    c_3 &= \frac{1}{4} \Tr[K^3], \\
    c_2 &= \frac{1}{4}\|K\|_F^2 - \frac{1}{2}\Tr[K^3], \\
    c_1 &= -\|K\|_F^2, \\
    c_0 &= \|K\|_F^2.
\end{align}
\end{subequations}

\subsection{Optimization}
\subsubsection{Optimal effective coupling}\label{sec:optimal_coupling_supp}
Since $c_4 = \frac{1}{16}\|\widetilde{K}\|_F^2 \geq 0$, the quartic polynomial is bounded below whenever $c_4 > 0$, and satisfies $g(\Lambda) \to \infty$ as $\Lambda \to \infty$. The case $c_4 = 0$, equivalently $\widetilde{K} = 0_{N \times N}$, is degenerate and reduces to
\begin{equation}
    g(\Lambda) = \left(\frac{\Lambda}{2}-1\right)^2 \|K\|_F^2,
\end{equation}
whose unique minimizer is $\Lambda^* = 2$ for any nontrivial network structure.
Assume now that $c_4 > 0$. The stationary points are the real roots of the derivative cubic equation
\begin{gather}\label{eq:derivative_cubic}
    g'(\Lambda) = 0 \implies 4c_4 \Lambda^3 + 3c_3 \Lambda^2 + 2c_2 \Lambda + c_1 = 0.
\end{gather}
Moreover, evaluating the derivative at the origin yields
\begin{equation}
    g'(0) = c_1 = -\|K\|_F^2 < 0,
\end{equation}
while $g'(\Lambda) \to +\infty$ as $\Lambda \to +\infty$. Therefore, at least one positive real stationary point exists. Since $g(\Lambda)$ initially decreases from $\Lambda=0$, the constrained minimizer on $[0,\infty)$ cannot be attained at $\Lambda=0$. It must therefore be one of the positive real roots of $g'(\Lambda)=0$. The nonnegativity constraint $\Lambda \geq 0$, inherited from $\hat{\lambda} \geq 0$ and $\gamma > 0$, is thus automatically satisfied. To solve the cubic equation analytically, we define the Cardano invariants:
\begin{align}
    \Delta_0 &= 9c_3^2 - 24c_4 c_2, \\
    \Delta_1 &= 54c_3^3 - 216c_4 c_3 c_2 + 432c_4^2 c_1.
\end{align}

The three roots $\Lambda_k$ of Eq.~\eqref{eq:derivative_cubic} are given by Cardano's formula via the three branches of the complex cube root,
\begin{equation}\label{eq:x_star_cardano}
    \Lambda_k = -\frac{1}{12c_4} \left( 3c_3 + \zeta^k Q_0 + \frac{\Delta_0}{\zeta^k Q_0} \right), \qquad k \in \{0,1,2\},
\end{equation}
where $Q_0 = \sqrt[3]{\frac{\Delta_1 + \sqrt{\Delta_1^2 - 4\Delta_0^3}}{2}}$ (choosing the sign of the square root such that $Q_0 \neq 0$ whenever $\Delta_0 = 0$ and $\Delta_1 \neq 0$) and $\zeta = e^{i2\pi/3}$. The degenerate case $\Delta_0 = \Delta_1 = 0$ ($Q_0=0$) yields the triple root $\Lambda_0 = \Lambda_1 = \Lambda_2 = -c_3/(4c_4)$.

The admissible candidate set is restricted to the positive real branches
\begin{equation}
    \Lambda_+ = \Big\{ \Re(\Lambda_k)  \; \Big| \; \Im(\Lambda_k) = 0, \; \Re(\Lambda_k) > 0, \; k \in \{0,1,2\} \Big\}.
\end{equation}
The optimal effective coupling is then given by
\begin{equation}
    \Lambda^* \in \argmin_{\Lambda \in \Lambda_+} g(\Lambda).
\end{equation}
For undirected networks with nonnegative weights (so that $c_4 > 0$, $c_3 \geq 0$, and $c_1 < 0$), Descartes' rule of signs implies that $g'(\Lambda)$ [Eq.~\eqref{eq:derivative_cubic}] has a unique positive real root. Because $g'(0)<0$ and $g(\Lambda)\to+\infty$, this root is the unique global minimizer on $\Lambda\geq0$.

\subsubsection{Minimum structure--correlation distance}\label{sec:min_error}
Substituting the optimal effective coupling $\Lambda^*$ back into the quartic polynomial~\eqref{eq:distance_frobenius_explicited} yields the minimum squared Frobenius distance $g(\Lambda^*)$. The minimum normalized Frobenius distance is then expressed as
\begin{equation}\label{eq:relative_minimal_error}
    d_{\min}(K) := d\big(K, \hat{\mathcal{C}}(\Lambda^*)\big) = \frac{\sqrt{g(\Lambda^*)}}{\|K\|_F} = \sqrt{\frac{c_4}{c_0}(\Lambda^*)^4 + \frac{c_3}{c_0}(\Lambda^*)^3 + \frac{c_2}{c_0}(\Lambda^*)^2 + \frac{c_1}{c_0}\Lambda^* + 1 },
\end{equation}
where $c_0 = \|K\|_F^2 > 0$ for any nontrivial network structure.

\subsubsection{Associated structure--correlation cosine similarity at the optimal effective coupling}\label{sec:max_cosine_sim}
Evaluated at the optimal effective coupling $\Lambda^*$, the off-diagonal cosine similarity between the network structure $K$ and the off-diagonal second-order prediction $\off\big(\hat{\mathcal{C}}(\Lambda^*)\big)$ defined in Eq.~\eqref{eq:C_bar_off_diag_supp} is given by
\begin{equation}\label{eq:rmax_definition_supp}
    r_*(K) := \frac{\big\langle K, \off\big(\hat{\mathcal{C}}(\Lambda^*)\big) \big\rangle_F}{\|K\|_F \,\big\|\off\big(\hat{\mathcal{C}}(\Lambda^*)\big)\big\|_F}.
\end{equation}
Here, $r_*(K)$ denotes the cosine similarity corresponding to the optimal effective coupling $\Lambda^*$; it is not independently maximized over $\Lambda$.
Expanding the numerator via the linearity of the trace and Eq.~\eqref{eq:trace_K_tilde_K} gives
\begin{equation}
    \big\langle K, \off\big(\hat{\mathcal{C}}(\Lambda^*)\big) \big\rangle_F = \frac{\Lambda^*}{2}\|K\|_F^2 + \frac{(\Lambda^*)^2}{4}\Tr[K^3],
\end{equation}
while expanding the squared Frobenius norm of $\off\big(\hat{\mathcal{C}}(\Lambda^*)\big)$ via Eq.~\eqref{eq:trace_tilde_K_squared} yields
\begin{equation}
    \big\|\off\big(\hat{\mathcal{C}}(\Lambda^*)\big)\big\|_F^2 = \frac{(\Lambda^*)^2}{4}\|K\|_F^2 + \frac{(\Lambda^*)^3}{4}\Tr[K^3] + \frac{(\Lambda^*)^4}{16}\|\widetilde{K}\|_F^2.
\end{equation}
Combining these expressions yields a closed-form formula for the structure--correlation cosine similarity at $\Lambda^*$. Introducing the dimensionless triangle contribution $\alpha_{\Delta} := \frac{\Lambda^*}{2} \frac{\Tr[K^3]}{\|K\|_F^2}$ and the relative weight of off-diagonal length-two pathway contributions $\alpha_\wedge := \frac{(\Lambda^*)^2}{4} \frac{\|\widetilde{K}\|_F^2}{\|K\|_F^2}$, Eq.~\eqref{eq:rmax_definition_supp} takes the compact form
\begin{equation}\label{eq:rmax_dimensionless}
    r_*(K) = \frac{1 + \alpha_{\Delta}}{\sqrt{1 + 2\alpha_{\Delta} + \alpha_\wedge}}.
\end{equation}
Note that $(\Tr[K^3])^2 = \langle K, \widetilde{K}\rangle_F^2 \leq \|K\|_F^2\|\widetilde{K}\|_F^2$ (by the Cauchy--Schwarz inequality), which implies $\alpha_{\Delta}^2 \leq \alpha_\wedge$. This guarantees $|r_*(K)|\leq 1$. In the positively aligned regime considered here, $r_*(K)=1$ if and only if $\widetilde{K} = \mu K$ for some scalar $\mu$ satisfying $1 + \frac{\Lambda^*}{2}\mu > 0$, so that $\off\big(\hat{\mathcal{C}}(\Lambda^*)\big)$ is positively collinear with $K$.

\section{Third-order persistent correlations for undirected coupling and uniform initial phases}
\label{sec:third_order}

Theorem~\ref{thm:persistent_coefficients_supp} and Eq.~\eqref{eq:final_prediction_universal_supp} give the persistent coefficients $\mathcal{C}^{[r]}$ through second order ($r=0,1,2$) for an arbitrary real zero-diagonal structural connectivity matrix $K$ and any initial-phase concentration $\kappa \in [0,\infty)$. We now extend the perturbative expansion to third order ($r=3$) for undirected networks without self-loops initialized with uniformly distributed phases:
\begin{equation}\label{eq:third-assumptions}
    K = K^\T, \qquad K_{jj} = 0, \qquad \kappa = 0,
\end{equation}
where the off-diagonal weights $K_{jl} = K_{lj} \in \mathbb{R}$ may have either sign. With the off-diagonal projection operator $\off(X) = X - \diag(X)$, the symmetric specialization of the lower-order persistent coefficients in Eq.~\eqref{eq:main_thm_C012_supp} reads
\begin{equation}\label{eq:known-coefficients}
    \mathcal{C}^{[0]} = \I, \qquad
    \mathcal{C}^{[1]} = \frac{K}{2\gamma}, \qquad
    \mathcal{C}^{[2]} = \frac{\off(K^2)}{4\gamma^2}.
\end{equation}
While these lower-order coefficients hold for any $\kappa\in[0,\infty)$, the third-order calculation below specifically assumes uniform initial phases ($\kappa=0$). It follows the same operational sequence as Eq.~\eqref{eq:operational_sequence_supp}: the Taylor coefficient is extracted at finite observation time $T$, the ensemble averages are evaluated over $(\bm{\theta}_0,\bm{\omega})$, and the limit $T\to\infty$ is taken last. We derive $\mathcal{C}^{[3]}$ directly from the Fourier--Duhamel recursion below, before examining the associated variational precision-matrix closure in Sec.~\ref{sec:inverse_recon_app}.

\subsection{Initial-phase selection rule at \texorpdfstring{$\kappa = 0$}{kappa=0} and symmetric Duhamel recursion}
\begin{proposition}[symmetric Duhamel recursion and zero-mode closure at $\kappa = 0$]\label{prop:sym_duhamel_kappa0_supp}
    Under the assumptions of Eq.~\eqref{eq:third-assumptions} ($K = K^\T$, $K_{jj} = 0$, and $\kappa = 0$), the unperturbed Fourier modes reduce for all $t \geq 0$ to
    \begin{equation}\label{eq:uniform-moments}
        \mathcal{F}_{\bm{m}}^{[0]}(t) = \moy{e^{i\bm{m}^\T\bm{\theta}_0}}{\bm{\theta}_0} = \indicc{\bm{m} = \bm{0}},
    \end{equation}
    and the higher-order coefficients ($r \geq 1$) satisfy the symmetric Duhamel recursion
    \begin{equation}\label{eq:duhamel_sym_supp}
        \mathcal{F}_{\bm{m}}^{[r]}(t) = \sum_{a < b}\sum_{\sigma = \pm 1} \frac{\sigma(m_a - m_b)K_{ab}}{2}
        \int_0^t e^{i(t-s)\bm{m}^\T\bm{\omega}}\mathcal{F}_{\bm{m} + \sigma(\bm{e}_b - \bm{e}_a)}^{[r-1]}(s)\dd s.
    \end{equation}
    Consequently, at third order ($r = 3$), a three-step transition sequence starting from $\bm{n} = \bm{e}_j - \bm{e}_k$ ($j \neq k$) is nonvanishing if and only if it is a strictly closing sequence $\bm{n} \to \bm{m} \to \bm{p} \to \bm{0}$ with $\bm{m} \neq \bm{0}$ and $\bm{p} \neq \bm{0}$.
\end{proposition}

\begin{proof}
    At $\kappa = 0$, the initial phases $\bm{\theta}_0 = [\theta_{01}, \dots, \theta_{0N}]^\T$ are i.i.d. uniform on $[0,2\pi)$, so $\chi_m(0) = \delta_{m,0}$ for all $m \in \mathbb{Z}$. Lemma~\ref{lem:char_functions_supp} and Theorem~\ref{thm:duhamel_recursion_supp} then give $\mathcal{F}_{\bm{m}}^{[0]}(0) = \prod_{a=1}^N \chi_{m_a}(0) = \indicc{\bm{m}=\bm{0}}$ and $\mathcal{F}_{\bm{m}}^{[0]}(t) = \indicc{\bm{m}=\bm{0}}e^{it\bm{m}^\T\bm{\omega}} = \indicc{\bm{m}=\bm{0}}$, proving Eq.~\eqref{eq:uniform-moments} (whereas for $\kappa > 0$, nonclosing sequences carry nonzero circular moments at finite $t$ and vanish only after natural-frequency and time averaging, as proved through second order in Lemma~\ref{lem:nonclosing_decay_supp}).

    For symmetric $K = K^\T$, grouping the two directed orientations $a \leftarrow b$ and $b \leftarrow a$ of each undirected edge $\{a,b\}$ ($a < b$) in the exact differential hierarchy~\eqref{eq:hierarchy_supp} yields
    \begin{equation}\label{eq:third-hierarchy}
        \dv{}{t}\mathcal{F}_{\bm{m}} = i(\bm{m}^\T\bm{\omega})\mathcal{F}_{\bm{m}}
        + \frac{\hat{\lambda}}{2}\sum_{a < b}\sum_{\sigma = \pm 1} \sigma(m_a - m_b)K_{ab}\;\mathcal{F}_{\bm{m} + \sigma(\bm{e}_b - \bm{e}_a)},
    \end{equation}
    because the shift $\sigma(\bm{e}_b - \bm{e}_a)$ receives the weight $\sigma m_a K_{ab}/2$ when $a$ is the receiving node and $-\sigma m_b K_{ba}/2 = -\sigma m_b K_{ab}/2$ when $b$ is the receiving node. Applying Theorem~\ref{thm:duhamel_recursion_supp} to Eq.~\eqref{eq:third-hierarchy} yields Eq.~\eqref{eq:duhamel_sym_supp}, where each step shifts the index by $\sigma(\bm{e}_b - \bm{e}_a)$ and multiplies the integrand by $\sigma(m_a - m_b)K_{ab}/2$. Iterating Eq.~\eqref{eq:duhamel_sym_supp} three times from $\bm{n}$ terminates at $\mathcal{F}_{\bm{q}}^{[0]}(s_3) = \indicc{\bm{q}=\bm{0}}$, which forces the terminal mode to be $\bm{q} = \bm{0}$, while the absorbing property $m_a - m_b = 0$ at $\bm{0}$ forces the intermediate modes $\bm{m}$ and $\bm{p}$ to be nonzero.
\end{proof}

\subsection{Natural-frequency ensemble averaging and long-time integral}

Let $0\leq s_3\leq s_2\leq s_1\leq t$ denote the three ordered interaction times generated by iterating Eq.~\eqref{eq:duhamel_sym_supp}, and introduce the nonnegative durations $u=t-s_1$, $v=s_1-s_2$, and $w=s_2-s_3$ satisfying $u + v + w = t - s_3 \leq t$. Along any closing sequence $\bm{n} \to \bm{m} \to \bm{p} \to \bm{0}$, the signed exposure-time vector is $\bm{\tau} = u\bm{n} + v\bm{m} + w\bm{p}$, since the terminal zero mode contributes $\bm{0}$ on $[0,s_3]$. Because $\bm{1}^\T\bm{\tau} = 0$, Eq.~\eqref{eq:freq_char_zero_sum_supp} yields the purely real frequency-ensemble average
\begin{equation}\label{eq:frequency-kernel}
    \moy{e^{i(u\bm{n} + v\bm{m} + w\bm{p})^\T\bm{\omega}}}{\bm{\omega}} = e^{-\gamma\|u\bm{n} + v\bm{m} + w\bm{p}\|_1}.
\end{equation}
Denoting by $W$ the product of the three scalar transition factors $\sigma(m_a - m_b)K_{ab}/2$ along the sequence $\bm{n} \to \bm{m} \to \bm{p} \to \bm{0}$, Lemma~\ref{lem:fubini_exchange_supp} shows that this sequence contributes to the ensemble-averaged finite-time coefficient $\moy{C_{jk}^{[3]}(T)}{\bm{\theta}_0,\bm{\omega}}$ the term
\begin{equation}\label{eq:finite-path}
    \frac{W}{T}\int_0^T \dd t \int_{\substack{u,v,w \geq 0 \\ u+v+w \leq t}} e^{-\gamma\|u\bm{n} + v\bm{m} + w\bm{p}\|_1}\dd u\dd v\dd w.
\end{equation}

For every closing three-step sequence enumerated below, $\|u\bm{n} + v\bm{m} + w\bm{p}\|_1 \geq u + 2v + w$ for all $u,v,w \geq 0$ (reducing to $2u+4v+2w$, $2(u+v+w)$, or $2v+2\max(u,w)$). Consequently, the inner integral in Eq.~\eqref{eq:finite-path} increases monotonically and is uniformly bounded in $t$, converging as $t\to\infty$ to the finite asymptotic integral
\begin{equation}\label{eq:cubic-integral}
    I_\gamma(\bm{n}, \bm{m}, \bm{p}) := \int_{u,v,w \geq 0} e^{-\gamma\|u\bm{n} + v\bm{m} + w\bm{p}\|_1}\dd u\dd v\dd w < \infty.
\end{equation}
Its Cesàro time average in Eq.~\eqref{eq:finite-path} therefore converges to the same limit as $T\to\infty$, so each closing sequence contributes $W I_\gamma(\bm{n},\bm{m},\bm{p})$ to $\mathcal{C}_{jk}^{[3]}$. As a consistency check at first order ($r=1$), the single closing transition $\bm{n}\to\bm{0}$ has factor $K_{jk}$ and integral $\int_0^\infty e^{-2\gamma u}\dd u = (2\gamma)^{-1}$, recovering $\mathcal{C}_{jk}^{[1]} = K_{jk}/(2\gamma)$.

\subsection{Classification and evaluation of the three possible edge products}

Each transition shift $\pm(\bm{e}_b - \bm{e}_a)$ changes the parity of the mode coordinates at its two endpoints $a$ and $b$ by $\pm 1$. A closing multiset of three undirected edges starting from $\bm{n} = \bm{e}_j - \bm{e}_k$ and terminating at $\bm{0}$ must therefore have odd degree at nodes $j$ and $k$ and even degree at every other node. Moreover, because the transition factor $\sigma(m_a - m_b)K_{ab}/2$ vanishes whenever neither $a$ nor $b$ belongs to the support of the active mode, the three edges must form a connected subgraph linking $j$ and $k$. For any $N \geq 2$, these two constraints leave exactly three classes of edge products: (i) the cubed direct edge $K_{jk}^3$ (Sec.~\ref{sec:order3_classif_cubed_direct}); (ii) the direct edge paired with a doubled adjacent edge, $K_{jk}K_{jl}^2$ or $K_{jk}K_{kl}^2$ with $l\notin\{j,k\}$ (Sec.~\ref{sec:order3_classif_direct_edge_with_doubled}); and (iii) a simple three-edge path $K_{jl}K_{lh}K_{hk}$ through two distinct mediators $l,h \notin \{j,k\}$ with $l\neq h$ (Sec.~\ref{sec:order3_classif_simple_path_through_four}).

\subsubsection{Cubed direct edge \texorpdfstring{($K_{jk}^3$)}{(K\_jk\textasciicircum 3)}}\label{sec:order3_classif_cubed_direct}

Using the edge $\{j,k\}$ at all three steps admits a single nonvanishing sequence, $\bm{n} \to 2\bm{n} \to \bm{n} \to \bm{0}$. According to 
Eq.~\eqref{eq:duhamel_sym_supp}, the three successive transition factors are $-K_{jk}$, $+2K_{jk}$, and $+K_{jk}$, with product $W = -2K_{jk}^3$. Since $\|u\bm{n} + v(2\bm{n}) + w\bm{n}\|_1 = 2u + 4v + 2w$, Eq.~\eqref{eq:cubic-integral} factorizes into
\begin{equation}\label{eq:direct-integral}
    I_\gamma(\bm{n}, 2\bm{n}, \bm{n}) = \int_{u,v,w \geq 0} e^{-2\gamma u - 4\gamma v - 2\gamma w}\dd u\dd v\dd w = \frac{1}{(2\gamma)(4\gamma)(2\gamma)} = \frac{1}{16\gamma^3},
\end{equation}
yielding a net contribution of $WI_{\gamma} = -K_{jk}^3/(8\gamma^3)$.

\subsubsection{Direct edge with a doubled adjacent edge \texorpdfstring{($K_{jk}K_{jl}^2$ and $K_{jk}K_{kl}^2$)}{(K\_jk K\_jl\textasciicircum 2 and K\_jk K\_kl\textasciicircum 2)}}\label{sec:order3_classif_direct_edge_with_doubled}

Fix an intermediate node $l \notin \{j,k\}$ and restrict the mode coordinates to the ordered triple $(j,k,l)$, so that $\bm{n} = (1,-1,0)$. Four closing sequences $\bm{n} \to \bm{m} \to \bm{p} \to \bm{0}$ generate the edge product $K_{jk}K_{jl}^2$, where $(f_1, f_2, f_3)$ denotes the three dimensionless transition factors $\sigma(m_a - m_b)/2$ whose product $f_1 f_2 f_3$ multiplies $K_{jk}K_{jl}^2$:
\begin{center}
\footnotesize
\begin{tabular}{@{}cccc@{}}
\toprule
$\bm{m}$ & $\bm{p}$ & $(f_1, f_2, f_3)$ & $\gamma^3 I_\gamma(\bm{n},\bm{m},\bm{p})$ \\
\midrule
$(2,-1,-1)$ & $(1,0,-1)$ & $(-\tfrac{1}{2},\, +\tfrac{3}{2},\, +1)$ & $1/16$ \\
$(2,-1,-1)$ & $(1,-1,0)$ & $(-\tfrac{1}{2},\, +\tfrac{3}{2},\, +1)$ & $1/16$ \\
$(0,-1,1)$  & $(-1,0,1)$ & $(+\tfrac{1}{2},\, +\tfrac{1}{2},\, +1)$ & $1/4$  \\
$(0,-1,1)$  & $(1,-1,0)$ & $(+\tfrac{1}{2},\, +\tfrac{1}{2},\, +1)$ & $1/8$  \\
\bottomrule
\end{tabular}
\end{center}
In the first two rows, $\bm{\tau}$ reads $(u+2v+w)\bm{e}_j - (u+v)\bm{e}_k - (v+w)\bm{e}_l$ and $(u+2v+w)\bm{e}_j - (u+v+w)\bm{e}_k - v\bm{e}_l$, respectively; both satisfy $\|\bm{\tau}\|_1 = 2u + 4v + 2w$, giving $I_\gamma = \frac{1}{16\gamma^3}$ as in Eq.~\eqref{eq:direct-integral}. In the fourth row, $\|\bm{\tau}\|_1 = (u+w) + (u+v+w) + v = 2(u+v+w)$, giving $I_\gamma = \frac{1}{(2\gamma)^3} = \frac{1}{8\gamma^3}$. In the third row, $\bm{\tau} = (u-w, -u-v, v+w)$, so that
\begin{equation}
    \|\bm{\tau}\|_1 = |u - w| + (u + v) + (v + w) = 2v + 2\max(u,w).
\end{equation}
Splitting the $(u,w)$ integration quadrant symmetrically into $0 \leq w \leq u$ and $0 \leq u \leq w$ gives
\begin{equation}\label{eq:adjacent-integral}
    I_\gamma = \left(\int_0^\infty e^{-2\gamma v}\dd v\right)\left(2\int_0^\infty \dd u\, e^{-2\gamma u}\int_0^u \dd w\right) = \frac{1}{2\gamma}\left(2\int_0^\infty u e^{-2\gamma u}\dd u\right) = \frac{1}{4\gamma^3}.
\end{equation}
Summing $f_1 f_2 f_3 I_\gamma$ across all four rows yields an exact cancellation:
\begin{equation}\label{eq:adjacent-cancellation}
    \left(-\frac{3}{4}\cdot\frac{1}{16\gamma^3} - \frac{3}{4}\cdot\frac{1}{16\gamma^3} + \frac{1}{4}\cdot\frac{1}{4\gamma^3} + \frac{1}{4}\cdot\frac{1}{8\gamma^3}\right) K_{jk}K_{jl}^2 = 0.
\end{equation}
By symmetry under the node exchange $j \leftrightarrow k$, all closing sequences with edge product $K_{jk}K_{kl}^2$ sum to zero by the exact same cancellation.

\subsubsection{Simple path of length three \texorpdfstring{($K_{jl}K_{lh}K_{hk}$)}{(K\_jl K\_lh K\_hk)}}\label{sec:order3_classif_simple_path_through_four}

For four distinct nodes $j,k,l,h$ where $l \neq h$ and $l,h \notin \{j,k\}$, the edge product $K_{jl}K_{l h}K_{hk}$ is generated by four closing sequences $\bm{n} \to \bm{m} \to \bm{p} \to \bm{0}$, corresponding to the admissible time orderings of the three edges:
\begin{center}
\footnotesize
\begin{tabular}{@{}cccc@{}}
\toprule
$\bm{m}$ & $\bm{p}$ & $(f_1, f_2, f_3)$ & $\gamma^3 I_\gamma(\bm{n},\bm{m},\bm{p})$ \\
\midrule
$\bm{e}_l - \bm{e}_k$ & $\bm{e}_h - \bm{e}_k$ & $(+\tfrac{1}{2},\, +\tfrac{1}{2},\, +1)$ & $1/8$ \\
$\bm{e}_l - \bm{e}_k$ & $\bm{e}_l - \bm{e}_h$ & $(+\tfrac{1}{2},\, +\tfrac{1}{2},\, +1)$ & $1/8$ \\
$\bm{e}_j - \bm{e}_h$ & $\bm{e}_l - \bm{e}_h$ & $(+\tfrac{1}{2},\, +\tfrac{1}{2},\, +1)$ & $1/8$ \\
$\bm{e}_j - \bm{e}_h$ & $\bm{e}_j - \bm{e}_l$ & $(+\tfrac{1}{2},\, +\tfrac{1}{2},\, +1)$ & $1/8$ \\
\bottomrule
\end{tabular}
\end{center}
Along each of these four sequences, the exposure coordinates on the four distinct nodes never change sign, so $\|\bm{\tau}\|_1 = 2(u + v + w)$ and $I_\gamma = \frac{1}{(2\gamma)^3} = \frac{1}{8\gamma^3}$. Since each row has dimensionless product $f_1 f_2 f_3 = \frac{1}{4}$, the four sequences sum to $4 \times \frac{1}{4} \times \frac{1}{8\gamma^3} = \frac{1}{8\gamma^3}$, yielding a net contribution of $\frac{K_{jl}K_{lh}K_{hk}}{8\gamma^3}$.

\subsection{Matrix assembly}
Combining the three edge-product contributions for $j \neq k$ yields the off-diagonal third-order persistent coefficient:
\begin{equation}\label{eq:third-path-form}
    \mathcal{C}_{jk}^{[3]} = \frac{1}{8\gamma^3}\left( \sum_{\substack{l, h \notin \{j,k\} \\ l \neq h}} K_{jl}K_{lh}K_{hk} - K_{jk}^3 \right), \qquad \kappa = 0.
\end{equation}
To rewrite Eq.~\eqref{eq:third-path-form} in closed matrix form, note that for a symmetric zero-diagonal matrix $K$, the entry $(K^3)_{jk} = \sum_{l,h=1}^N K_{jl}K_{lh}K_{hk}$ ($j \neq k$) sums all three-step walks $k \to h \to l \to j$ (where $K_{qq}=0$ enforces $l \neq j$, $h \neq l$, and $h \neq k$). These walks partition into simple paths ($l,h \notin \{j,k\}$, $l \neq h$) and backtracking walks that traverse the direct edge $\{j,k\}$ together with a two-step round-trip excursion at one of its endpoints: (i) an excursion $k \to j \to l \to j$ at endpoint $j$ ($h = j$, $l \neq j$) contributes $\sum_{l} K_{jl}K_{lj}K_{jk} = (K^2)_{jj}K_{jk} = \big[\diag(K^2)K\big]_{jk}$, and (ii) an excursion $k \to h \to k \to j$ at endpoint $k$ ($l = k$, $h \neq k$) contributes $\sum_{h} K_{jk}K_{kh}K_{hk} = K_{jk}(K^2)_{kk} = \big[K\diag(K^2)\big]_{jk}$.
Because the walk $k \to j \to k \to j$ ($h = j$ and $l = k$, of weight $K_{jk}K_{kj}K_{jk} = K_{jk}^3$) is counted in both endpoint sums whereas it appears only once in $(K^3)_{jk}$, subtracting both endpoint sums from $(K^3)_{jk}$ removes all adjacent excursions while leaving a net $-K_{jk}^3$ term:
\begin{equation}\label{eq:non_backtracking_K3_identity}
    (K^3)_{jk} = \sum_{\substack{l, h \notin \{j,k\} \\ l \neq h}} K_{jl}K_{lh}K_{hk} + K_{jk}\big[(K^2)_{jj} + (K^2)_{kk}\big] - K_{jk}^3 \qquad (j \neq k).
\end{equation}
Enforcing the zero diagonal ($\mathcal{C}_{jj}^{[3]} = 0$) yields
\begin{equation}\label{eq:cubic-coefficient}
    \mathcal{C}^{[3]} = \frac{1}{8\gamma^3}\,\off\!\Big( K^3 - K\diag(K^2) - \diag(K^2)K \Big), \qquad \kappa = 0.
\end{equation}
Together with the lower-order coefficients in Eq.~\eqref{eq:known-coefficients}, the third-order coefficient in Eq.~\eqref{eq:cubic-coefficient} determines the third-order persistent expansion at $\kappa = 0$, motivating the variational precision-matrix closure analyzed in Sec.~\ref{sec:inverse_recon_app}.

\section{Precision-matrix closure and inverse reconstruction through third order}
\label{sec:inverse_recon_app}

Sections~\ref{sec:fourier_hierarchy}, \ref{sec:path_classification_supp}, and~\ref{sec:third_order} have addressed the direct problem: given the structural connectivity matrix $K$, determine the perturbative coefficients of the phase correlations (while Sec.~\ref{sec:optimal_sc_fc} showed that direct comparison with $K$ generally leaves a nonzero residual $d_{\min}(K) > 0$). For undirected networks without self-loops ($K=K^\T$ and $K_{jj}=0$), Theorem~\ref{thm:persistent_coefficients_supp} yields the second-order persistent correlation prediction (denoted $\hat{\mathcal{C}}$ in Eq.~\eqref{eq:final_prediction_universal_supp}, with $\Lambda := \hat{\lambda}/\gamma$)
\begin{equation}\label{eq:undirected-second-polynomial}
    \hat{\mathcal{C}}_{\le 2} = \I + \frac{\Lambda}{2}K + \frac{\Lambda^2}{4}\,\off(K^2),
\end{equation}
which holds identically for every initial-phase concentration $\kappa \in [0,\infty)$. For uniform initial phases ($\kappa=0$), Eq.~\eqref{eq:cubic-coefficient} of Sec.~\ref{sec:third_order} further establishes the third-order truncation
\begin{equation}\label{eq:undirected-third-polynomial}
    \hat{\mathcal{C}}_{\le 3} = \hat{\mathcal{C}}_{\le 2} + \frac{\Lambda^3}{8}\,\off\!\Big( K^3 - K\diag(K^2) - \diag(K^2)K \Big),
\end{equation}
where $\hat{\mathcal{C}}_{\le r} := \sum_{s=0}^r \hat{\lambda}^s \mathcal{C}^{[s]}$ collects the persistent perturbative contributions through order $r$. 

The algebraic structure of Eqs.~\eqref{eq:undirected-second-polynomial} and \eqref{eq:undirected-third-polynomial} motivates a variational precision-matrix approximation to the persistent ensemble-averaged correlation
\begin{equation}\label{eq:target}
    \mathcal{C} := \lim_{T\to\infty} \moy{C(T;\hat{\lambda})}{\bm{\theta}_0,\bm{\omega}},
\end{equation}
whenever this limit exists. Note that the coefficients in Eqs.~\eqref{eq:undirected-second-polynomial} and \eqref{eq:undirected-third-polynomial} are obtained by expanding at finite observation time $T$ and then taking the long-time limit of each coefficient; identifying them with a weak-coupling expansion of Eq.~\eqref{eq:target} requires controlling the perturbative remainder as $T\to\infty$ (see Remark~\ref{rem:non_commutation_supp} for the second-order case).

\subsection{Direct problem: variational precision-matrix closure}
\label{sec:forward-problem}

In terms of the effective coupling $\Lambda = \hat{\lambda}/\gamma$, the linear term in Eq.~\eqref{eq:undirected-second-polynomial} coincides with the first-order term in the Neumann expansion of $(\I - \frac{\Lambda}{2}K)^{-1}$, whereas the quadratic and cubic terms in Eqs.~\eqref{eq:undirected-second-polynomial}--\eqref{eq:undirected-third-polynomial} systematically subtract the diagonal contributions generated at lower orders. This structure suggests replacing the identity matrix $\I$ inside the matrix inverse by a self-consistent diagonal matrix $D_\Lambda$ chosen to enforce the unit-diagonal constraint $\mathcal{C}_{jj} = 1$.

Specifically, for any symmetric zero-diagonal matrix $K$ and effective coupling $\Lambda \geq 0$, we define the precision-matrix closure $\mathcal{C}_{\mathrm{var}}(K,\Lambda)$ by
\begin{equation}\label{eq:forward-system}
    \mathcal{C}_{\mathrm{var}} := \bigg(D_\Lambda - \frac{\Lambda}{2}K\bigg)^{-1},
    \qquad \diag(\mathcal{C}_{\mathrm{var}}) = \I,
    \qquad \mathcal{C}_{\mathrm{var}} \succ 0,
\end{equation}
where $\diag(X)$ denotes the diagonal matrix formed by the diagonal entries of $X$. In Eq.~\eqref{eq:forward-system}, the diagonal matrix $D_\Lambda = \diag(\mathcal{C}_{\mathrm{var}}^{-1})$ represents an intrinsic normalization rather than free network parameters: its $N$ diagonal entries (which satisfy $D_0 = \I$ at $\Lambda = 0$ and generally deviate from unity for $\Lambda > 0$) are uniquely determined from $K$ and $\Lambda$ by the algebraic system
\begin{equation}\label{eq:diagonal-equations}
    \diag\!\bigg[\bigg(D_\Lambda - \frac{\Lambda}{2}K\bigg)^{-1}\bigg] = \I,
    \qquad D_\Lambda - \frac{\Lambda}{2}K \succ 0,
\end{equation}
as proved in Proposition~\ref{prop:logdet_uniqueness_supp} below. The resulting variational mapping~\eqref{eq:forward-system} depends solely on $K$ and $\Lambda$, consistent with the $\kappa$-independence of the persistent coefficients through second order; as shown in Consistency check~2 below, it agrees with the perturbative expansion $\hat{\mathcal{C}}_{\le 3}$ through $\bigO(\Lambda^3)$ at $\kappa = 0$ (without implying exact equality at higher orders for $N \geq 3$).

\subsection{Inverse problem and the precision matrix}
\label{sec:inverse-problem}

Inverting Eq.~\eqref{eq:forward-system} and projecting onto the off-diagonal entries yields the exact inverse relation for the closure,
\begin{equation}\label{eq:reconstruction}
    K = -\frac{2}{\Lambda}\,\off(\mathcal{C}_{\mathrm{var}}^{-1}) \qquad (\Lambda > 0),
\end{equation}
and, for the third-order perturbative expansion at $\kappa = 0$, the asymptotic structural recovery relation $-\frac{2}{\Lambda}\,\off(\hat{\mathcal{C}}_{\le 3}^{-1}) = K + \bigO(\Lambda^3)$ (compared with $\frac{2}{\Lambda}\,\off(\hat{\mathcal{C}}_{\le 3}) = K + \bigO(\Lambda)$ for direct rescaling). Within this weak-coupling approximation, $K$ can be estimated from the off-diagonal precision matrix without solving for $D_\Lambda$ (and up to a positive global scale factor if $\Lambda > 0$ is unknown). Beyond higher-order perturbative corrections ($r \geq 4$, entering the perturbative estimator at $\bigO(\Lambda^3)$), applying matrix inversion to a finite-time, finite-ensemble estimate (or a single realization $C(T;\hat{\lambda})$) is subject to finite-time transients ($\tilde{T} = 2\gamma T < \infty$), realization-to-realization frequency fluctuations, and potential ill-conditioning.

The inverse correlation matrix plays a well-known role in Gaussian Markov random fields and Gaussian graphical models. For an auxiliary Gaussian vector with covariance $\mathcal{C}_{\mathrm{var}}$, the matrix $\mathcal{C}_{\mathrm{var}}^{-1}$ is its precision matrix; its off-diagonal zeros encode conditional independence given the other variables~\cite{dempster_covariance_1972, rue2005gaussian}. For this auxiliary Gaussian model, Eq.~\eqref{eq:reconstruction} recovers $K$ (and in particular its edge support) exactly at known positive coupling ($\Lambda > 0$), even when indirect pathways induce nonzero off-diagonal entries in $\mathcal{C}_{\mathrm{var}}$. Extending this exact edge-support statement to the physical persistent correlation matrix $\mathcal{C}$ requires a separate dynamical argument; within the perturbative expansion $\hat{\mathcal{C}}_{\le 3}$ (for $\kappa = 0$), matrix inversion suppresses indirect-pathway biases through third order. Related partial correlation and regularized inverse covariance methods are used to estimate brain networks from fMRI time series~\cite{smith_network_2011}. The conditional independence interpretation applies to the auxiliary Gaussian vector; no Gaussian distribution of the Kuramoto phases is assumed.

This closure satisfies three structural properties: exact agreement with the persistent Kuramoto correlation for two oscillators, order-by-order agreement with the persistent perturbative coefficients through third order (with $\kappa = 0$ at third order), and existence and uniqueness of a positive-definite direct solution with unit diagonal. The first two relate the closure to the Kuramoto dynamics; the third establishes its algebraic consistency.

\subsection{Consistency check 1: exact agreement for two oscillators (\texorpdfstring{$N=2$}{N=2})}

\paragraph{Direct problem.}
For $N=2$ with symmetric weight $K_{12} = K_{21} = k$, node-exchange symmetry implies $D_\Lambda = d\I$. The unit-diagonal and positive-definiteness conditions in Eq.~\eqref{eq:diagonal-equations} read
\begin{equation}\label{eq:N2-normalization}
    \frac{d}{d^2 - \Lambda^2 k^2 / 4} = 1, \qquad d > \frac{|\Lambda k|}{2} \quad \Longrightarrow \quad d = \frac{1 + \sqrt{1 + \Lambda^2 k^2}}{2}.
\end{equation}
Substituting $d$ into Eq.~\eqref{eq:forward-system} yields the direct prediction
\begin{equation}\label{eq:N2-exact}
    \mathcal{C}_{\mathrm{var}} = \begin{pmatrix} 1 & c \\ c & 1 \end{pmatrix}, \qquad
    c = \frac{\Lambda k}{1 + \sqrt{1 + \Lambda^2 k^2}}.
\end{equation}
Comparing Eq.~\eqref{eq:N2-exact} with the exact Adler solution~\eqref{eq:exact_weak_coupling_corrN2} derived in Sec.~\ref{sec:N=2_exact_validation_for_order1} (where $K_{\mathrm{eff}} = 2\hat{\lambda}k = 2\gamma\Lambda k$) confirms that Eq.~\eqref{eq:forward-system} reproduces the exact nonperturbative persistent correlation at all coupling strengths and for all $\kappa \in [0,\infty)$.

\paragraph{Inverse problem.}
Setting $s = \sqrt{1 + \Lambda^2 k^2}$, we have $c^2 = (s-1)/(s+1)$, $1 - c^2 = 2/(s+1) = 1/d$, and $c/(1 - c^2) = \Lambda k / 2$. Consequently, since $\mathcal{C} = \mathcal{C}_{\mathrm{var}}$ for $N=2$,
\begin{equation}\label{eq:N2-inverse}
    \mathcal{C}^{-1} = \frac{1}{1 - c^2}\begin{pmatrix} 1 & -c \\ -c & 1 \end{pmatrix}, \qquad
    -\frac{2}{\Lambda}\off(\mathcal{C}^{-1}) = K,
\end{equation}
so the precision-matrix relation~\eqref{eq:reconstruction} recovers the structural weight $k$ exactly at arbitrary coupling $\Lambda > 0$, while the diagonal $(1-c^2)^{-1}\I = d\I$ matches Eq.~\eqref{eq:N2-normalization}.

\subsection{Consistency check 2: order-by-order agreement with the perturbative expansion}

\paragraph{Direct problem.}
At $(D,\Lambda) = (\I, 0)$, the map $D \mapsto \diag\!\big[(D - \frac{\Lambda}{2}K)^{-1}\big]$ has invertible differential $-\I$ on the space of diagonal matrices, ensuring that $D_\Lambda$ admits a local power-series expansion $D_\Lambda = \I + \sum_{s \ge 1}\Lambda^s D_s$ near $\Lambda = 0$. Imposing $\diag(\mathcal{C}_{\mathrm{var}}) = \I$ at order $\Lambda$ gives $D_1 = 0$ (since $K_{jj} = 0$), hence $D_\Lambda - \I = \bigO(\Lambda^2)$. Writing $D_\Lambda - \frac{\Lambda}{2}K = \I - A$ with $A := \frac{\Lambda}{2}K - (D_\Lambda - \I) = \bigO(\Lambda)$ and expanding via the Neumann series $(\I - A)^{-1} = \I + A + A^2 + A^3 + \bigO(\Lambda^4)$ yields through third order
\begin{align}\label{eq:forward-series-check}
    \left(D_\Lambda - \frac{\Lambda}{2}K\right)^{-1}
    &= \I + \frac{\Lambda}{2}K + \frac{\Lambda^2}{4}K^2 + \frac{\Lambda^3}{8}K^3 - (D_\Lambda - \I) \notag\\
    &\quad - \frac{\Lambda}{2}\Big[K(D_\Lambda - \I) + (D_\Lambda - \I)K\Big] + \bigO(\Lambda^4).
\end{align}
Because $K_{jj} = 0$, the products $K(D_\Lambda - \I)$ and $(D_\Lambda - \I)K$ have vanishing diagonals for any diagonal matrix $D_\Lambda$. Imposing the unit-diagonal condition $\diag(\mathcal{C}_{\mathrm{var}}) = \I$ order by order in Eq.~\eqref{eq:forward-series-check} therefore uniquely fixes
\begin{equation}\label{eq:diagonal-expansion}
    D_\Lambda = \I + \frac{\Lambda^2}{4}\diag(K^2) + \frac{\Lambda^3}{8}\diag(K^3) + \bigO(\Lambda^4).
\end{equation}

Substituting Eq.~\eqref{eq:diagonal-expansion} back into Eq.~\eqref{eq:forward-series-check} reproduces Eq.~\eqref{eq:undirected-second-polynomial} through $\bigO(\Lambda^2)$ for all $\kappa \in [0,\infty)$ and Eq.~\eqref{eq:undirected-third-polynomial} through $\bigO(\Lambda^3)$ for $\kappa = 0$.

\paragraph{Inverse problem.}
Conversely, setting $B := \hat{\mathcal{C}}_{\le 3} - \I = \bigO(\Lambda)$ and expanding $(\I + B)^{-1} = \I - B + B^2 - B^3 + \bigO(\Lambda^4)$ gives
\begin{equation}\label{eq:inverse-expansion}
    \hat{\mathcal{C}}_{\le 3}^{-1} = \I - \frac{\Lambda}{2}K + \frac{\Lambda^2}{4}\diag(K^2) + \frac{\Lambda^3}{8}\diag(K^3) + \bigO(\Lambda^4).
\end{equation}
Indeed, at cubic order, combining the quadratic cross-terms from $+B^2$ with the leading cubic term from $-B^3$ gives $\frac{\Lambda^3}{8}\big[K\off(K^2) + \off(K^2)K - K^3\big] = +\frac{\Lambda^3}{8}\big[K^3 - K\diag(K^2) - \diag(K^2)K\big]$; subtracting the third-order off-diagonal term $\hat{\lambda}^3\mathcal{C}^{[3]} = \frac{\Lambda^3}{8}\,\off\!\big(K^3 - K\diag(K^2) - \diag(K^2)K\big)$ entering through $-B$ cancels the off-diagonal part identically and leaves only $+\frac{\Lambda^3}{8}\diag(K^3)$ (since $K\diag(K^2)$ and $\diag(K^2)K$ have zero diagonal). Thus $-\frac{2}{\Lambda}\,\off(\hat{\mathcal{C}}_{\le 3}^{-1}) = K + \bigO(\Lambda^3)$, confirming that all length-two and length-three pathway contributions cancel from the off-diagonal precision matrix through third order.

\subsection{Consistency check 3: existence and uniqueness via log-determinant optimization}
\label{sec:matrix-consistency}

Log-determinant maximization is a standard tool in convex matrix optimization for characterizing positive-definite matrices under linear constraints~\cite{vandenberghe_determinant_1998}. Here it guarantees that the algebraic normalization system~\eqref{eq:diagonal-equations} admits a unique solution for any symmetric zero-diagonal matrix $K$ and any $\Lambda \geq 0$.

\begin{proposition}[variational well-posedness of the direct and inverse maps]\label{prop:logdet_uniqueness_supp}
    For any symmetric zero-diagonal matrix $K \in \mathbb{R}^{N\times N}$ and any $\Lambda \geq 0$, the strictly concave variational problem
    \begin{equation}\label{eq:variational}
        \mathcal{C}_{\mathrm{var}}(K,\Lambda) := \argmax_{\substack{Y = Y^\T \succ 0 \\ \diag(Y) = \I}} \left[ \ln\det Y + \frac{\Lambda}{2}\Tr(KY) \right]
    \end{equation}
    admits a unique maximizer $Y^* \succ 0$. Moreover, a diagonal matrix $D_\Lambda$ satisfies the normalization system~\eqref{eq:diagonal-equations} if and only if $Y^* = \big(D_\Lambda - \frac{\Lambda}{2}K\big)^{-1}$, which uniquely determines $D_\Lambda$. For any fixed $\Lambda > 0$, the map $K \mapsto \mathcal{C}_{\mathrm{var}}(K,\Lambda)$ establishes a bijection between symmetric zero-diagonal matrices $K \in \mathbb{R}^{N\times N}$ and symmetric positive-definite matrices $Y^* \succ 0$ with unit diagonal, with explicit inverse $K = -\frac{2}{\Lambda}\off((Y^*)^{-1})$ (given by Eq.~\eqref{eq:reconstruction}).
\end{proposition}

\begin{proof}
    Let $\mathcal{E} := \{Y = Y^\T \succ 0 : \diag(Y) = \I\}$ denote the set of positive-definite correlation matrices, and define $F(Y) := \ln\det Y + \frac{\Lambda}{2}\Tr(KY)$ on $\mathcal{E}$.

    \paragraph{Existence and uniqueness of the maximizer.}
    The closure $\overline{\mathcal{E}} = \{Y = Y^\T \succeq 0 : \diag(Y) = \I\}$ is compact (since $|Y_{jk}| \leq 1$ for all $j,k$), so the linear pairing $\frac{\Lambda}{2}\Tr(KY) = \frac{\Lambda}{2}\langle K, Y\rangle_F$ is bounded on $\overline{\mathcal{E}}$. Because every eigenvalue of $Y \in \overline{\mathcal{E}}$ is bounded above by $\Tr(Y) = N$, we have $\det Y \leq N^{N-1}\lambda_{\min}(Y) \to 0^+$ and thus $\ln\det Y \to -\infty$ as $Y$ approaches the singular boundary $\partial\mathcal{E} = \overline{\mathcal{E}}\setminus\mathcal{E}$. Since $\I \in \mathcal{E}$ is feasible ($F(\I) = 0$), the continuous function $F$ attains its supremum on $\mathcal{E}$ at an interior point $Y^* \in \mathcal{E}$. Along any nonzero symmetric off-diagonal perturbation $E = E^\T \neq 0$ ($\diag(E) = 0$), the first and second directional derivatives of $F$ at $Y \in \mathcal{E}$ are
    \begin{align}
        \eval{\dv{}{s}F(Y + sE)}_{s=0} &= \Tr\!\left[\left(Y^{-1} + \frac{\Lambda}{2}K\right)E\right], \label{eq:first-variation}\\
        \eval{\dv[2]{}{s}F(Y + sE)}_{s=0} &= -\Tr\!\left(Y^{-1}EY^{-1}E\right) = -\left\|Y^{-1/2}EY^{-1/2}\right\|_F^2 < 0. \label{eq:second-variation}
    \end{align}
    Equation~\eqref{eq:second-variation} shows that $F$ is strictly concave on the convex set $\mathcal{E}$, so the maximizer $Y^* \in \mathcal{E}$ is unique and is uniquely characterized by the vanishing of Eq.~\eqref{eq:first-variation} for all symmetric zero-diagonal matrices $E$.

    \paragraph{Equivalence with the direct and inverse systems.}
    Because the inner product $\Tr(AE)$ vanishes for all symmetric zero-diagonal $E$ if and only if the symmetric matrix $A$ is diagonal, the stationarity condition $\eval{\dv{}{s}F(Y^* + sE)}_{s=0} = 0$ holds if and only if $(Y^*)^{-1} + \frac{\Lambda}{2}K = D_\Lambda$ for some diagonal matrix $D_\Lambda$, i.e., $Y^* = (D_\Lambda - \frac{\Lambda}{2}K)^{-1} \succ 0$ with $\diag(Y^*) = \I$. Uniqueness of $Y^*$ implies uniqueness of $(Y^*)^{-1}$ and hence of $D_\Lambda = \diag((Y^*)^{-1})$ in Eq.~\eqref{eq:diagonal-equations}. Conversely, given any matrix $Y \in \mathcal{E}$ and $\Lambda > 0$, setting $K = -\frac{2}{\Lambda}\off(Y^{-1})$ as in Eq.~\eqref{eq:reconstruction} ensures that $Y^{-1} + \frac{\Lambda}{2}K = \diag(Y^{-1})$ is diagonal, so $Y$ is the unique maximizer of Eq.~\eqref{eq:variational} for that $K$.
\end{proof}

Note that Proposition~\ref{prop:logdet_uniqueness_supp} establishes invertibility of the variational closure $K \mapsto \mathcal{C}_{\mathrm{var}}(K,\Lambda)$ and does not by itself imply global identifiability of $K$ from the physical persistent correlation matrix $\mathcal{C}$ at fixed coupling.

\section{Numerical methods and validations}\label{sec:numerics}

\subsection{Finite observation-time criterion}\label{sec:finite_integration_time_criterion}
The present Fourier--Duhamel formulation provides a quantitative criterion for selecting the observation time $T$ used in numerical simulations. After averaging over the Cauchy--Lorentz ensemble, nonclosing sequences are exponentially damped on a timescale set by $\gamma^{-1}$. The remaining finite-$T$ correction can be evaluated exactly at first order. For $j\neq k$, let 
\begin{equation} \label{eq:direct_weight_definition}
    A_{jk}:=K_{jk}+K_{kj}.
\end{equation}
For uniform initial phases ($\kappa = 0$, where $\chi_m(0) = \delta_{m,0}$ suppresses all nonclosing first-order transition sequences; see Eq.~\eqref{eq:C1_finite_supp}), at fixed frequency mismatch $\Delta_{jk}:=\omega_j-\omega_k$, the initial-phase-averaged first-order coefficient is
\begin{equation} \label{eq:C1_fixed_mismatch}
    \moy{ C_{jk}^{[1]}(T) }{\bm{\theta}_0} = \frac{A_{jk}}{2T} \frac{1-\cos(\Delta_{jk}T)} {\Delta_{jk}^2}.
\end{equation}
Using the identity
\begin{equation} \label{eq:cosine_kernel_identity}
    \frac{1-\cos(\Delta T)}{\Delta^2} = \int_0^T (T-u)\cos(\Delta u) \dd u
\end{equation}
and the characteristic function of the natural-frequency difference,
\begin{equation} \label{eq:frequency_difference_characteristic}
    \moy{ e^{iu\Delta_{jk}} }{\bm{\omega}} = e^{-2\gamma|u|},
\end{equation}
gives 
\begin{align} \label{eq:C1_finite_time_integral}
    \moy{ C_{jk}^{[1]}(T) }{\bm{\theta}_0,\bm{\omega}} &= \frac{A_{jk}}{2T} \int_0^T (T-u)e^{-2\gamma u} \dd u \notag\\
    &= \frac{A_{jk}}{4\gamma} \left[ 1- \frac{1-e^{-2\gamma T}} {2\gamma T} \right].
\end{align}
The persistent first-order coefficient is therefore recovered as
\begin{equation} \label{eq:C1_persistent_recovered}
    \mathcal C_{jk}^{[1]} = \lim_{T\to\infty} \moy{ C_{jk}^{[1]}(T) }{\bm{\theta}_0,\bm{\omega}} = \frac{A_{jk}}{4\gamma}.
\end{equation}
For $A_{jk}\neq 0$, we define the finite-time relative error as
\begin{equation}\label{eq:finite_time_relative_error_definition}
    \varepsilon_{jk}^{[1]}(T) := \frac{ \left| \moy{ C_{jk}^{[1]}(T) }{\bm{\theta}_0,\bm{\omega}} - \mathcal C_{jk}^{[1]} \right| }{ \left| \mathcal C_{jk}^{[1]} \right| }.
\end{equation}
Equation~\eqref{eq:C1_finite_time_integral} yields the expression
\begin{equation} \label{eq:finite_time_relative_error}
    \varepsilon_{jk}^{[1]}(T) = \frac{1-e^{-2\gamma T}} {2\gamma T}.
\end{equation}
Note that the dependence on $A_{jk}$ cancels, so the first-order relative error is controlled only by the dimensionless observation time $\tilde{T} = 2\gamma T$. If $A_{jk} = 0$, both the finite-time and persistent first-order direct contributions vanish identically, so the relative error in Eq.~\eqref{eq:finite_time_relative_error_definition} is undefined.

Let $\epsilon_T\in(0,1)$ denote a prescribed error tolerance. The condition
\begin{equation} \label{eq:finite_time_tolerance_condition}
    \varepsilon_{jk}^{[1]}(T) \leq \epsilon_T
\end{equation}
leads to
\begin{equation} \label{eq:finite_time_dimensionless_condition}
    \frac{1-e^{-\tilde{T}}}{\tilde{T}} \leq \epsilon_T.
\end{equation}
The left-hand side decreases monotonically from $1$ to $0$ for $\tilde{T}>0$. Consequently, the minimum admissible observation time is obtained from the unique positive solution of the equality in Eq.~\eqref{eq:finite_time_dimensionless_condition}. In terms of the principal branch $W_0$ of the Lambert function,
\begin{equation}\label{eq:Tmin_exact}
    T_{\min}(\epsilon_T) = \frac{ 1+ \epsilon_T W_0\!\left( -\frac{e^{-1/\epsilon_T}}{\epsilon_T} \right) }{ 2\gamma\epsilon_T }.
\end{equation}
The secondary real branch $W_{-1}$ corresponds to the trivial root $T=0$ (prior to dividing by $\tilde{T} > 0$) and is therefore discarded. For $\epsilon_T \ll 1$, the exponential term becomes negligible at the required observation time, and Eq.~\eqref{eq:Tmin_exact} simplifies to
\begin{equation} \label{eq:Tmin_asymptotic}
    T_{\min}(\epsilon_T) \simeq \frac{1}{2\gamma\epsilon_T}.
\end{equation}
Equivalently,
\begin{equation} \label{eq:gammaT_criterion}
    \gamma T \gtrsim \frac{1}{2\epsilon_T}.
\end{equation}
For instance, the asymptotic criterion gives
\begin{align} \label{eq:Tmin_examples}
    \epsilon_T=10^{-1} &\quad\Longrightarrow\quad \gamma T\gtrsim5,\\
    \epsilon_T=5\times10^{-2} &\quad\Longrightarrow\quad \gamma T\gtrsim10,\\
    \epsilon_T=10^{-2} &\quad\Longrightarrow\quad \gamma T\gtrsim50.
\end{align}
This provides the practical long-time condition
\begin{equation} \label{eq:stationary_time_criterion}
    T\gg 1/\gamma.
\end{equation}
More generally, a nonclosing sequence ($\bm p \neq \bm 0$) satisfying
\begin{equation} \label{eq:general_exposure_lower_bound}
    \|\bm\tau\|_1 \geq c_{\mathrm{seq}}t, \qquad c_{\mathrm{seq}}>0,
\end{equation}
is damped on the timescale $(\gamma c_{\mathrm{seq}})^{-1}$. The corresponding long-time criterion is therefore
\begin{equation} \label{eq:general_stationarity_criterion}
    \gamma c_{\mathrm{seq}}T \gg 1.
\end{equation}
Note that Eq.~\eqref{eq:Tmin_exact} is a first-order criterion for the ensemble-averaged coefficient evaluated over $[0,T]$ (for $\kappa = 0$ and $T_{\mathrm{disc}} = 0$). When an initial transient $T_{\mathrm{disc}} > 0$ is discarded prior to averaging over $[T_{\mathrm{disc}}, T_{\mathrm{disc}} + T]$, the first-order relative finite-time bias is further suppressed by $e^{-2\gamma T_{\mathrm{disc}}}$, so that Eq.~\eqref{eq:finite_time_relative_error} serves as a conservative upper bound. Once $T_{\mathrm{disc}} \gg (2\gamma)^{-1}$, choosing a long observation window $T$ primarily reduces finite-sample variance associated with near-resonant frequency pairs ($|\omega_j - \omega_k| \lesssim T^{-1}$) across a finite ensemble of $n_\omega$ realizations.

\subsection{Algorithm}
To validate the analytical predictions, numerical integrations of the equations of motion in Eq.~\eqref{eq:kuramoto_supp} are performed using the open-source simulation package SIMBA (Structure Influence on Models of Brain Activity)~\cite{simba_2026}. For the results reported here, we use a fourth-order Runge--Kutta scheme with a fixed time step $\Delta t$ (SIMBA options \texttt{integrator=local}, \texttt{method=RK4}). The estimate $\mathcal{C}^{\mathrm{sim}}$ of the persistent correlation matrix (computed using the cosine phase-difference observable of Eq.~\eqref{eq:cosine_obs_def_supp} via the corresponding \texttt{FC\_method} in SIMBA) is obtained via a hierarchical ensemble-averaging procedure designed to isolate persistent correlations from dynamical transients. For a given network structure $K$, the simulation protocol consists of a sequential sweep over the global coupling $\hat{\lambda} = \lambda/N$, evaluated jointly over the realizations of natural frequencies $\bm{\omega}$ and initial phase configurations $\bm{\theta}_0$.

\paragraph{Coupling sweep.}
We vary the global coupling parameter $\hat{\lambda}$ across a discrete range $[0, \hat{\lambda}_{\max}]$ (equivalently $\lambda \in [0, N\hat{\lambda}_{\max}]$) composed of $n_{\lambda}$ points to capture the system's behavior from the incoherent state up to the supercritical regime.

\paragraph{Inner loop over natural frequencies and initial phases.}
For each coupling value, we generate $n_\omega$ independent realizations of the natural frequencies drawn from the Cauchy--Lorentz distribution (SIMBA option \texttt{currents\_law=cauchy}, with location \texttt{currents\_mean} and scale \texttt{currents\_std}). Averaging over these realizations suppresses realization-to-realization near-resonant fluctuations and recovers the ensemble behavior governed by $\rho(\omega)$. For each frequency realization, an initial phase configuration $\bm{\theta}_0$ is drawn from a uniform distribution on $[0, 2\pi)^N$ ($\kappa = 0$; SIMBA option \texttt{x0\_law=uniform} with bounds set by \texttt{x0\_mean}\;$\pm$\;\texttt{x0\_std}), except for the identical-phase validation ($\kappa \to \infty$) in Fig.~\ref{fig:fig1_b} of the main text.

\paragraph{Transient discard.}
To sample the persistent regime, the integration is divided into a transient period $[0, T_{\mathrm{disc}}]$ and an evaluation window $[T_{\mathrm{disc}}, T_{\mathrm{disc}} + T]$. Integrating over the initial transient in finite-time numerical simulations biases the estimated correlation matrix. In the weak-coupling regime, the relaxation of transient phase correlations is primarily governed by the phase mixing of the heterogeneous oscillators. For Cauchy--Lorentz distributed natural frequencies with half-width dispersion $\gamma$, this kinematic dephasing yields the characteristic exponential relaxation timescale $(2\gamma)^{-1}$~\cite{strogatz_coupled_1992, peter_microscopic_2019}. Consequently, at $\gamma = 1$, employing a conservative discard window of $T_{\mathrm{disc}} = 200$ (followed by an evaluation window $T = 800$ unless otherwise specified) ensures $2\gamma T_{\mathrm{disc}} \gg 1$, suppressing weak-coupling initial dynamical transients prior to evaluation.

\paragraph{Integration window.}
Following the transient discard, the finite-time correlation matrix $C(T;\hat{\lambda})$ of each realization is computed exclusively over the shifted evaluation window $[T_{\mathrm{disc}}, T_{\mathrm{disc}} + T]$ of duration $T$. Analytically, suppressing residual finite-time biases requires satisfying the long-time limit $T \gg 1/\gamma$ [see Eq.~\eqref{eq:stationary_time_criterion}].

In practice, the hierarchical averaging is implemented by integrating the dynamics over an ensemble of $n_\omega$ independent frequency vectors $\{\bm{\omega}^{(i)}\}_{i=1}^{n_\omega}$. The simulated correlation matrix $\mathcal{C}^{\mathrm{sim}}$ is subsequently obtained by averaging the resulting individual correlation matrices over these $n_{\omega}$ runs. This numerical approach constitutes a Monte Carlo approximation of the theoretical ensemble averages over initial phases and natural frequencies~\cite{acebron_kuramoto_2005, arenas_synchronization_2008}. The sample size $n_\omega$ is chosen sufficiently large to reduce sampling fluctuations across coupling values and obtain smooth estimates of the Frobenius distances and cosine similarities. At least $n_{\omega} = 50$ independent realizations are averaged in all simulations reported here.

\subsection{Validation of the global scaling prefactors}\label{sec:global_prefactors_validation_numerics}

As illustrated in Fig.~\ref{fig:thm_numerical_validation_on_minimal_motif} of the main text, the simulated global prefactors show close quantitative agreement with the first- and second-order predictions for both $\kappa = 0$ and $\kappa \to \infty$. These simulations validate the asymptotic accuracy of the perturbative expansion within the weakly coupled subcritical regime.

\subsubsection{Projected amplitude coefficients}\label{sec:projected_amplitudes}

To test the global scaling prefactors of the second-order prediction for undirected networks,
\begin{equation}\label{eq:C_hat_sym_recall_supp}
    \hat{\mathcal{C}}_{\mathrm{sym}} = \I + \frac{\hat{\lambda}}{2\gamma}K + \frac{\hat{\lambda}^2}{4\gamma^2}\,\off(K^2),
\end{equation}
against numerical simulations, we project any correlation matrix $X \in \mathbb{R}^{N\times N}$ onto the structural basis matrices encoding direct connections and off-diagonal length-two pathway contributions,
\begin{equation}\label{eq:B1_B2_basis_def_supp}
    B_1 := K, \qquad B_2 := \off(K^2) = K^2 - \diag(K^2),
\end{equation}
with respect to the Frobenius inner product $\langle X, Y \rangle_F = \sum_{a,b} X_{ab}Y_{ab} = \Tr(X^\T Y)$.

For any correlation matrix $X$, the projected scalar amplitudes $\bm{\beta}(X) = \big(\beta^{[1]}(X), \beta^{[2]}(X)\big)^\T$ are defined by minimizing the off-diagonal Frobenius residual
\begin{equation}\label{eq:beta_least_squares_supp}
    \bm{\beta}(X) := \argmin_{(\beta^{[1]},\beta^{[2]})\in\mathbb{R}^2}\left\|\off(X) - \sum_{r=1}^2 \beta^{[r]} B_r\right\|_F^2.
\end{equation}
On a general graph, solving Eq.~\eqref{eq:beta_least_squares_supp} yields the normal equations $G\bm{\beta}(X) = \bm{p}(X)$, where $G_{r r'} = \langle B_r, B_{r'} \rangle_F$ is the Gram matrix and $p_r(X) = \langle B_r, X \rangle_F$. On the minimal open three-node motif ($N=3$) considered in Fig.~\ref{fig:thm_numerical_validation_on_minimal_motif} of the main text, $K$ contains no triangles, so $\langle B_1, B_2 \rangle_F = \Tr\big[K\,\off(K^2)\big] = \Tr[K^3] = 0$ by Eq.~\eqref{eq:trace_K_tilde_K}. Because $B_1$ and $B_2$ are strictly orthogonal (and orthogonal to $\I$ since $\diag(B_r) = 0$), the Gram matrix is diagonal, $G = \diag(\|B_1\|_F^2, \|B_2\|_F^2)$, and the projected amplitude of order $r \in \{1,2\}$ reduces to the direct scalar projection
\begin{equation}\label{eq:beta_r_orthogonal_proj_supp}
    \beta^{[r]}(X) = \frac{\langle B_r, X \rangle_F}{\|B_r\|_F^2}, \qquad r \in \{1, 2\}.
\end{equation}
Evaluating Eq.~\eqref{eq:beta_r_orthogonal_proj_supp} on the analytical prediction $X = \hat{\mathcal{C}}_{\mathrm{sym}}$ in Eq.~\eqref{eq:C_hat_sym_recall_supp} extracts the theoretical scaling amplitudes
\begin{equation}\label{eq:beta_theory_values_supp}
    \beta^{[1]}(\hat{\mathcal{C}}_{\mathrm{sym}}) = \frac{\hat{\lambda}}{2\gamma}, \qquad
    \beta^{[2]}(\hat{\mathcal{C}}_{\mathrm{sym}}) = \frac{\hat{\lambda}^2}{4\gamma^2},
\end{equation}
which are compared against the simulated projected amplitudes $\beta^{[r]}\big(\mathcal{C}^{\mathrm{sim}}(T;\hat{\lambda})\big)$ extracted from simulated correlation matrices $\mathcal{C}^{\mathrm{sim}}(T;\hat{\lambda})$ at $\kappa = 0$ and $\kappa \to \infty$.

By linearity of the Frobenius projection~\eqref{eq:beta_r_orthogonal_proj_supp}, the unbiased estimator for the projected amplitudes is given by
\begin{equation}
    \hat{\beta}^{[r]} = \frac{1}{n_{\mathrm{batches}}}\sum_{s=1}^{n_{\mathrm{batches}}} \beta^{[r]}\!\big(\mathcal{C}^{\mathrm{sim},(s)}(T; \hat{\lambda})\big), \qquad r \in \{1, 2\},
\end{equation}
where $\mathcal{C}^{\mathrm{sim},(s)}(T; \hat{\lambda})$ denotes the simulated correlation matrix averaged over the $s$-th independent batch, and the associated uncertainty is quantified by the standard error of the mean across the $n_{\mathrm{batches}} = 30$ independent batches.

\section{Empirical and synthetic networks}\label{sec:empirical_networks}
\subsection{Zebrafish structural connectome}\label{sec:zf_visualization}
The empirical network used as a canonical example in the main text is the larval zebrafish connectome detailed in Ref.~\cite{legare_structural_2025}. As an emerging model organism in neuroscience~\cite{legare_zebrafish_2023}, the larval zebrafish provides a constrained empirical connectome that serves here as a biological benchmark for validating the analytical results.

\begin{figure}[!ht]
    \centering
    \includegraphics[width=0.8\textwidth]{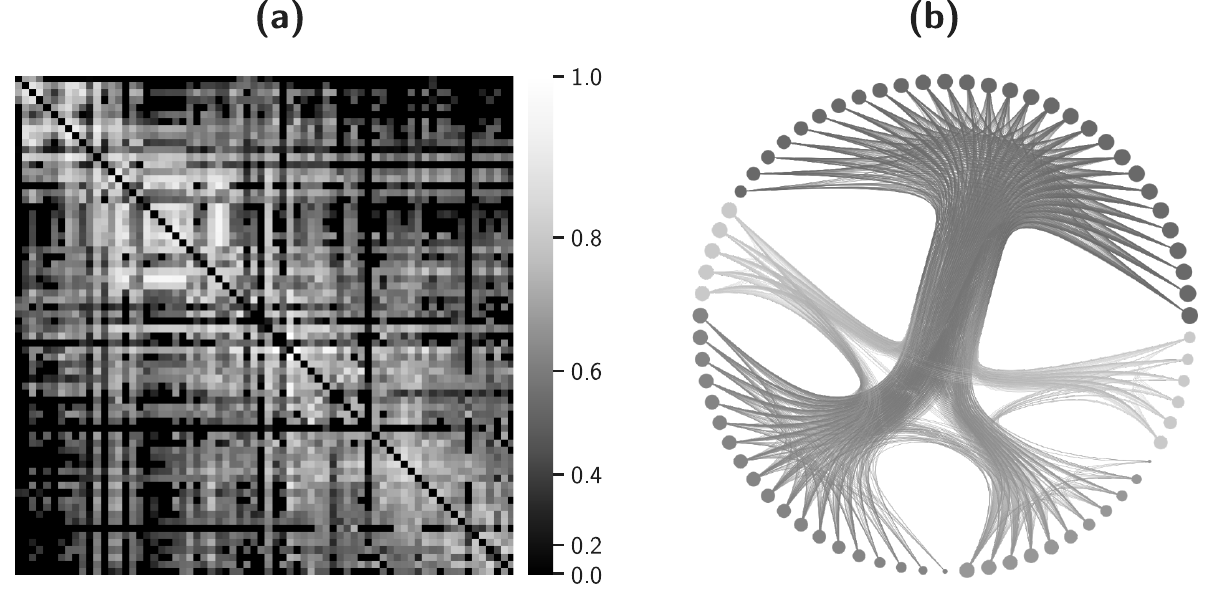}
    \caption{Structural connectivity of the larval zebrafish connectome ($N=70$) from Ref.~\cite{legare_structural_2025}. The normalized weighted connectivity matrix $K$ ($K_{jk} \in [0,1]$) is displayed as (a)~a standard adjacency matrix and (b)~a circular plot, highlighting its heterogeneous weight distribution.}
    \label{fig:zebrafish_connectome}
\end{figure}

\subsection{Cohort of empirical networks}
To assess $d_{\min}(K)$ as a candidate lower bound on the structure--correlation distance, we consider a diverse set of empirical networks categorized into biological (connectomes and metabolic networks), ecological, social, transport, and power-grid systems, drawn primarily from the catalog compiled in Ref.~\cite{thibeault_low_rank_2024}. To ensure a consistent treatment during the integration of the Kuramoto dynamics and the evaluation of $d_{\min}(K)$, a standardized preprocessing procedure is applied to all raw connectivity matrices $W$.

To compare the heterogeneous datasets on a consistent basis, all networks are treated as unweighted and undirected, even though the analytical results apply to arbitrary weighted networks. In all cases, self-loops are first removed by enforcing $W_{jj} = 0$ (as self-interactions vanish in the sinusoidal coupling of Eq.~\eqref{eq:kuramoto_supp}), and the raw weighted matrix is symmetrized as $W \leftarrow (W + W^\T)/2$ prior to filtering and binarization. For networks representing discrete physical connections (e.g., power grids, transport, and social interactions), the binary adjacency matrix $A$ is obtained by thresholding such that $A_{jk} = 1$ if $|W_{jk}| > 10^{-12}$ and $A_{jk} = 0$ otherwise. For dense empirical matrices exhibiting strong weight dispersion (e.g., metabolic and ecological networks), we apply the disparity filter~\cite{serrano_extracting_2009} at significance level $\alpha = 0.05$, retaining an undirected edge ($A_{jk} = A_{kj} = 1$) whenever its normalized weight is significant for at least one of its two endpoints. Alternatively, for dense matrices treated by density-based filtering, we retain at most the top $25\%$ of off-diagonal entries in $W$ (setting $A_{jk} = A_{kj} = 1$), consistent with the larval zebrafish connectome~\cite{legare_structural_2025}. The resulting symmetric, zero-diagonal binary adjacency matrix $A$ serves as the structural connectivity matrix $K$ for the Kuramoto dynamics.

\begin{table}[!ht]
\centering
\footnotesize
\begin{tabular*}{\textwidth}{@{\extracolsep{\fill}} l c r | cc | cc | cc | cc | cc @{}}
\toprule
& & & \multicolumn{2}{c}{$\langle k \rangle$} & \multicolumn{2}{c}{$C_{\Delta}$} & \multicolumn{2}{c}{GCC (\%)} & \multicolumn{2}{c}{$d_{\min}$} & \multicolumn{2}{c}{$r_{*}$}\\
Network & Method & $N$ & Pre & Post & Pre & Post & Pre & Post & Pre & Post & Pre & Post \\
\midrule
\multicolumn{13}{l}{\textit{Connectomes}}\\
\midrule
\href{https://doi.org/10.1038/s41567-023-02303-0}{\textit{C. elegans}} & T. & 279 & 14.31 & 14.31 & 0.312 & 0.312 & 100.00 & 100.00 & 0.714 & 0.714 & 0.708 & 0.708\\
\href{https://doi.org/10.1038/nature13186}{Mouse (meso)} & T. & 213 & 20.05 & 20.05 & 0.419 & 0.419 & 100.00 & 100.00 & 0.638 & 0.638 & 0.773 & 0.773\\
\href{https://doi.org/10.1038/s41567-023-02303-0}{\textit{P. dumerilii}} & De. & 2544 & 8.91 & 8.91 & 0.197 & 0.197 & 100.00 & 100.00 & 0.741 & 0.741 & 0.685 & 0.685\\
\href{https://www.science.org/doi/full/10.1126/sciadv.adv7576}{Zebrafish (meso)} & De. & 70 & 51.11 & 17.26 & 0.859 & 0.604 & 100.00 & 94.29 & 0.347 & 0.511 & 0.938 & 0.860\\
\midrule
\multicolumn{13}{l}{\textit{Ecological}}\\
\midrule
\href{http://konect.cc/networks/foodweb-baywet/}{Baywet} & Di. & 128 & 32.42 & 6.06 & 0.335 & 0.350 & 100.00 & 99.22 & 0.761 & 0.778 & 0.653 & 0.647\\
\href{https://www.web-of-life.es/}{Caribbean} & Di. & 248 & 26.23 & 3.29 & 0.376 & 0.041 & 100.00 & 97.18 & 0.819 & 0.777 & 0.581 & 0.668\\
\href{https://networks.skewed.de/net/dolphins}{Dolphins} & T. & 62 & 5.13 & 5.13 & 0.259 & 0.259 & 100.00 & 100.00 & 0.572 & 0.572 & 0.826 & 0.826\\
\href{https://networks.skewed.de/net/foodweb_little_rock}{Little Rock} & T. & 183 & 26.60 & 26.60 & 0.323 & 0.323 & 100.00 & 100.00 & 0.757 & 0.757 & 0.658 & 0.658\\
\midrule
\multicolumn{13}{l}{\textit{Metabolic}}\\
\midrule
\href{https://webs-deim.urv.cat/~alexandre.arenas/data/welcome.htm}{\textit{C. elegans}} & T. & 453 & 8.94 & 8.94 & 0.646 & 0.646 & 100.00 & 100.00 & 0.742 & 0.742 & 0.679 & 0.679\\
\href{https://www.nature.com/articles/s41597-020-0516-5}{Gut microbiota} & Di. & 838 & 267.96 & 18.63 & 0.719 & 0.341 & 87.71 & 52.03 & 0.449 & 0.597 & 0.893 & 0.803\\
\href{https://networks.skewed.de/net/kegg_metabolic}{KEGG MGE} & T. & 358 & 4.60 & 4.60 & 0.066 & 0.066 & 94.13 & 94.13 & 0.781 & 0.781 & 0.654 & 0.654\\
\href{https://github.com/dblarremore/data_malaria_PLOSCompBiology_2013/blob/master/HVR_1.txt}{Malaria hvr1} & De. & 307 & 18.32 & 18.32 & 0.570 & 0.570 & 100.00 & 100.00 & 0.567 & 0.567 & 0.825 & 0.825\\
\midrule
\multicolumn{13}{l}{\textit{Power grids}}\\
\midrule
\href{https://electricgrids.engr.tamu.edu/electric-grid-test-cases/activsg200/}{ACTIVSg200} & T. & 200 & 2.45 & 2.45 & 0.037 & 0.037 & 100.00 & 100.00 & 0.618 & 0.618 & 0.808 & 0.808\\
\href{https://electricgrids.engr.tamu.edu/electric-grid-test-cases/}{Hawaii synthetic} & T. & 37 & 3.19 & 3.19 & 0.090 & 0.090 & 100.00 & 100.00 & 0.619 & 0.619 & 0.805 & 0.805\\
\href{https://labs.ece.uw.edu/pstca/}{IEEE 118} & T. & 118 & 3.03 & 3.03 & 0.165 & 0.165 & 100.00 & 100.00 & 0.599 & 0.599 & 0.817 & 0.817\\
\href{https://labs.ece.uw.edu/pstca/}{IEEE 300} & T. & 300 & 2.73 & 2.73 & 0.086 & 0.086 & 100.00 & 100.00 & 0.608 & 0.608 & 0.813 & 0.813\\
\midrule
\multicolumn{13}{l}{\textit{Social}}\\
\midrule
\href{https://manliodedomenico.com/data.php}{CKM physicians} & T. & 241 & 7.67 & 7.67 & 0.311 & 0.311 & 48.55 & 48.55 & 0.627 & 0.627 & 0.786 & 0.786\\
\href{https://webs-deim.urv.cat/~alexandre.arenas/data/welcome.htm}{Jazz collab} & T. & 198 & 27.70 & 27.70 & 0.617 & 0.617 & 100.00 & 100.00 & 0.524 & 0.524 & 0.853 & 0.853\\
\href{https://manliodedomenico.com/data.php}{Lazega firm} & T. & 71 & 28.39 & 28.39 & 0.572 & 0.572 & 100.00 & 100.00 & 0.545 & 0.545 & 0.839 & 0.839\\
\href{https://networks.skewed.de/net/residence_hall}{Residence hall} & T. & 217 & 16.95 & 16.95 & 0.363 & 0.363 & 100.00 & 100.00 & 0.617 & 0.617 & 0.790 & 0.790\\
\midrule
\multicolumn{13}{l}{\textit{Transport}}\\
\midrule
\href{https://manliodedomenico.com/data.php}{EU airlines} & T. & 417 & 14.16 & 14.16 & 0.418 & 0.418 & 100.00 & 100.00 & 0.706 & 0.706 & 0.711 & 0.711 \\
\href{https://manliodedomenico.com/data.php}{Euroroad} & T. & 1174 & 2.41 & 2.41 & 0.017 & 0.017 & 88.50 & 88.50 & 0.604 & 0.604 & 0.820 & 0.820 \\
\href{https://manliodedomenico.com/data.php}{London transport} & T. & 369 & 2.33 & 2.33 & 0.029 & 0.029 & 100.00 & 100.00 & 0.586 & 0.586 & 0.831 & 0.831\\
\href{https://networks.skewed.de/net/us_air_traffic}{US Air traffic} & T. & 2278 & 51.12 & 51.12 & 0.581 & 0.581 & 99.82 & 99.82 & 0.680 & 0.680 & 0.734 & 0.734\\
\bottomrule
\end{tabular*}
\caption{Empirical networks used in this study, comparing network properties before (Pre) and after (Post) the binarization/filtering process. Each network name links directly to its data source. The number of vertices $N$, the mean degree $\langle k \rangle$, the average clustering coefficient $C_{\Delta}$, the relative size (percentage) of the giant connected component (GCC), the second-order analytical minimum structure--correlation distance $d_{\min}$, and the associated structure--correlation cosine similarity $r_{*}$ are indicated. The Method column indicates the preprocessing procedure: Thresholding (T.), Density-based filtering (De.), or Disparity filtering (Di.). Note that the larval zebrafish connectome is evaluated in its normalized weighted form in Figs.~\ref{fig:fig2_example_application}--\ref{fig:reconstruction_error_zf_SC} of the main text ($d_{\min} = 0.312$), whereas here and in Fig.~\ref{fig:fig4_d_min_scatter_empirical} of the main text it is binarized ($d_{\min} = 0.347$, Pre) and density-filtered ($d_{\min} = 0.511$, Post) for consistency across the empirical cohort.}
\label{tab:empirical_networks}
\end{table}

\subsection{Prediction accuracy across empirical networks}
\begin{figure}[!ht]
    \centering
    \includegraphics[width=0.8\textwidth]{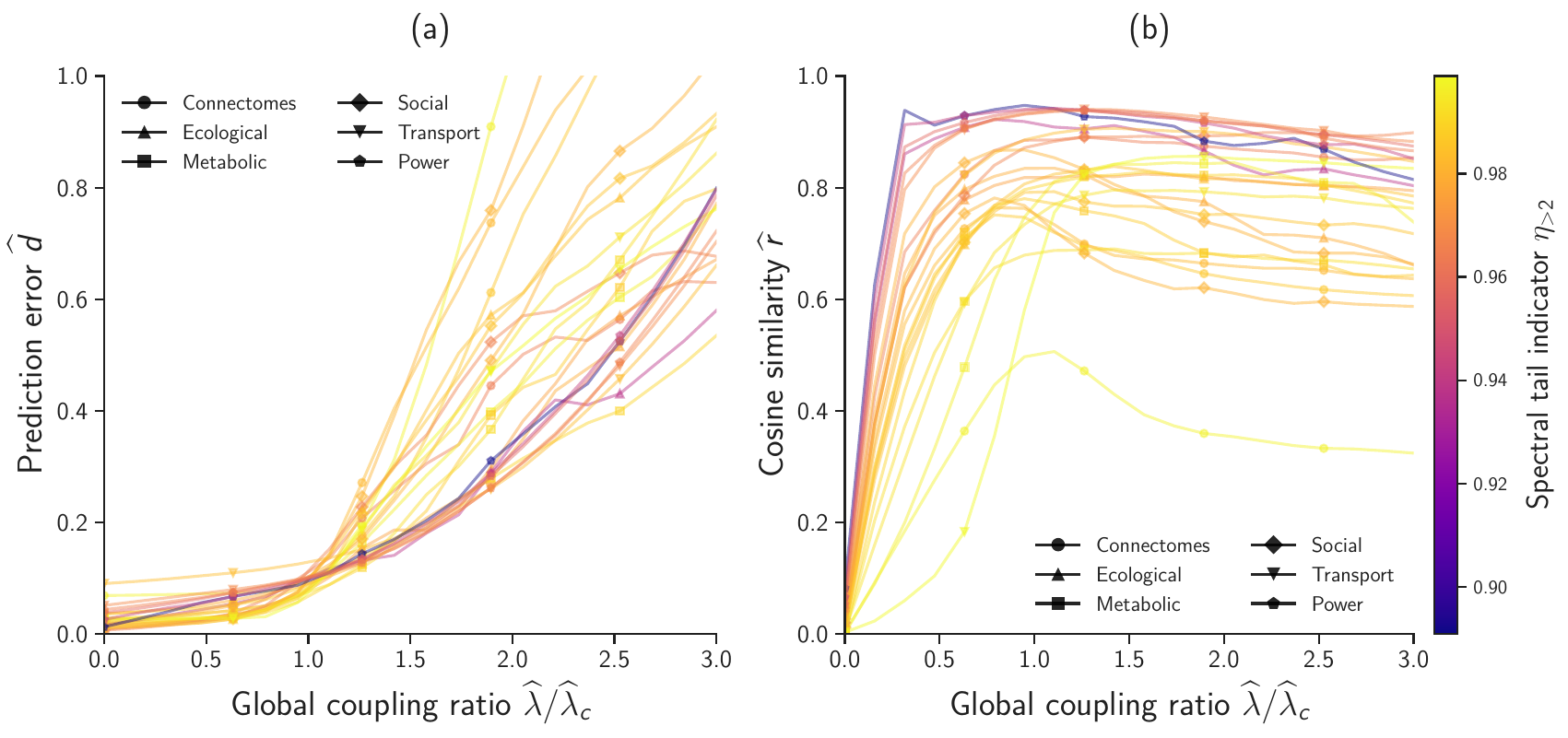}
    \caption{Validation of the second-order analytical prediction $\hat{\mathcal{C}}$ against numerical simulations across the 24 standardized empirical networks. (a)~Normalized off-diagonal prediction error $\hat{d} := \|\off(\hat{\mathcal{C}}-\mathcal{C}^{\mathrm{sim}})\|_F /\|K\|_F$ and (b)~off-diagonal prediction cosine similarity $\hat{r} := \langle \off(\hat{\mathcal{C}}), \off(\mathcal{C}^{\mathrm{sim}})\rangle_F / \bigl( \|\off(\hat{\mathcal{C}})\|_F \|\off(\mathcal{C}^{\mathrm{sim}})\|_F \bigr)$, plotted as functions of the global coupling ratio $\hat{\lambda}/\hat{\lambda}_c$. Curves are colored according to the spectral-tail indicator $\eta_{>2}(K)$ defined in Eq.~\eqref{eq:spectral_tail_indicator}. The nonzero intercept of $\hat d$ at $\hat\lambda=0$ likely reflects finite-observation-time and finite-ensemble effects in the estimated correlations. In panel~(b), the peak cosine similarity over the sampled coupling values has a median of $0.847$ and ranges from $0.504$ to $0.951$ across the 24 empirical networks. The lower plateaus observed for some networks are consistent with the combined influence of finite-sampling effects and higher-order nonlinear contributions ($r\geq3$) outside the immediate weak-coupling regime. The spectral-tail coloring is interpreted only as an exploratory structural descriptor.}\label{fig:fig_prediction_measures_empirical_networks}
\end{figure}

To illustrate numerically how multi-step pathways of length $n \geq 3$ relate to the degradation of prediction accuracy, we introduce the spectral-tail indicator
\begin{equation} \label{eq:spectral_tail_indicator} 
    \eta_{>2}(K) := \frac{ \sum_{n=3}^{N} \left\| \left( \frac{K}{\rho(K)} \right)^n \right\|_F }{ \sum_{n=1}^{N} \left\| \left( \frac{K}{\rho(K)} \right)^n \right\|_F },
\end{equation}
where $\rho(K)$ denotes the spectral radius of $K$. This dimensionless quantity measures the relative Frobenius weight of the spectrally normalized matrix powers of order $n\geq 3$. It is used here in Fig.~\ref{fig:fig_prediction_measures_empirical_networks} as an exploratory descriptor of multi-step structural pathways of length $n \geq 3$ (not as an analytical estimate of the perturbative remainder).

\subsection{Assessment of the second-order analytical minimum \texorpdfstring{$d_{\min}$}{d\_min} across synthetic networks}

\begin{figure}[!ht]
    \centering
    \includegraphics[width=0.8\textwidth]{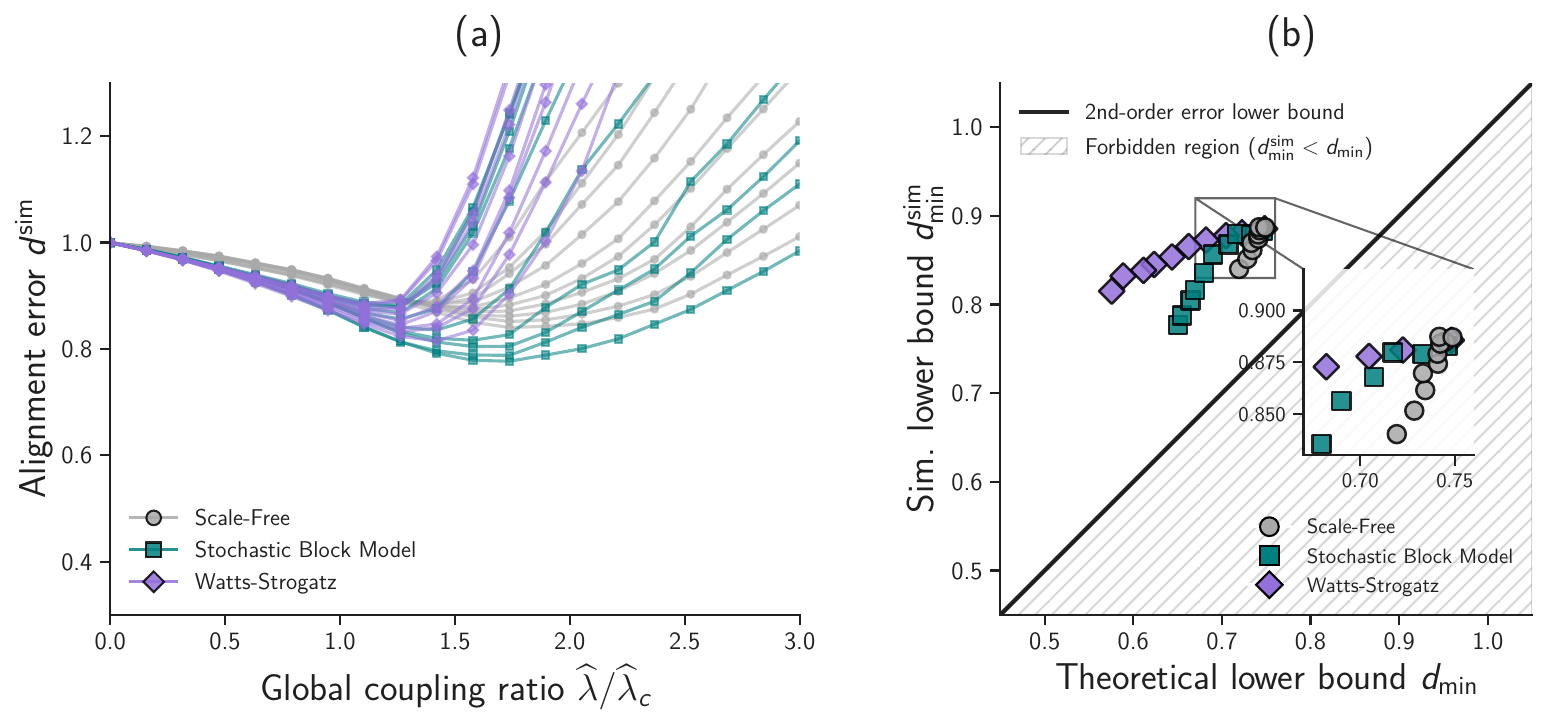}

    \caption{Numerical assessment of $d_{\min}$ as a candidate lower bound across synthetic networks.
    (a)~Simulated structure--correlation distance $d^{\mathrm{sim}}$ as a function of the global coupling ratio $\hat{\lambda}/\hat{\lambda}_c$ for synthetic networks of size $N=200$ and fixed mean degree $\langle k\rangle=10$ (scale-free~\cite{goh_universal_2001,chung_connected_2002}, stochastic block model~\cite{holland_stochastic_1983}, and Watts--Strogatz~\cite{watts_collective_1998}).
    (b)~Simulated minimum structure--correlation distance $d_{\min}^{\mathrm{sim}}$ versus the network-dependent second-order analytical minimum $d_{\min}$ across the synthetic networks. Each synthetic family traces a distinct trajectory as its generative parameter is varied: the power-law degree exponent $\gamma_{\mathrm{SF}}\in[2.01,3.5]$ for scale-free networks, the inter-block mixing parameter $\mu\in[0.05,0.85]$ for SBM networks, and the rewiring probability $p$ for WS networks, with the latter chosen to span networks with average clustering $C_{\Delta}\leq 0.30$. The solid black line denotes $d_{\min}^{\mathrm{sim}}=d_{\min}$, while the hatched area marks the region $d_{\min}^{\mathrm{sim}}<d_{\min}$ lying below the second-order analytical minimum. Simulated minima are obtained from integrations of the dynamics averaged over $50$ independent realizations of natural frequencies drawn from a Cauchy--Lorentz distribution ($\gamma=1$) and uniform initial phases ($\kappa=0$). To reduce finite-realization fluctuations in locating the numerical minimum, each distance profile $d^{\mathrm{sim}}(\hat{\lambda})$ is smoothed with a second-order Savitzky--Golay filter using a five-point window on the 20-point coupling grid before extracting $d_{\min}^{\mathrm{sim}}$.}
    \label{fig:d_min_synthetic_scatter}
\end{figure}

To complement the empirical analysis, a controlled evaluation across three canonical synthetic network ensembles is performed in Fig.~\ref{fig:d_min_synthetic_scatter}. These ensembles are chosen such that each isolates a specific macroscopic property while preserving a constant expected mean degree $\langle k \rangle = 10$. Specifically, the Watts--Strogatz (WS) model~\cite{watts_collective_1998} isolates the effect of local triangle density; the standard stochastic block model (SBM)~\cite{holland_stochastic_1983} measures the impact of mesoscopic modularity and inter-community bottlenecks; and a scale-free configuration model (SF)~\cite{goh_universal_2001, chung_connected_2002} evaluates the role of degree heterogeneity.

\section{Supporting code}\label{sec:supporting_code}

The following standalone Python functions, relying exclusively on the NumPy library, evaluate the analytical quantities derived in this work from a structural connectivity matrix $K \in \mathbb{R}^{N \times N}$. The first function (\texttt{compute\_intrinsic\_bounds}) computes the optimal effective coupling $\Lambda^*$, the minimum structure--correlation distance $d_{\min}$ [Eq.~\eqref{eq:relative_minimal_error}], and the associated off-diagonal cosine similarity $r_{*}$ [Eq.~\eqref{eq:rmax_dimensionless}] for an undirected network without self-loops ($K = K^\T$, $K_{jj} = 0$). Once the single matrix product $K^2 = KK$ is formed in $\bigO(N^3)$ operations, the trace invariants $\Tr(K^3) = \langle K^2, K\rangle_F$ and $\Tr(K^4) = \|K^2\|_F^2$ are evaluated via entrywise Frobenius inner products in $\bigO(N^2)$ operations without forming $K^3$ or $K^4$. The second function (\texttt{predict\_kuramoto\_correlations\_and\_coherence}) evaluates the second-order persistent correlation matrix $\hat{\mathcal{C}}$ [Eq.~\eqref{eq:final_prediction_universal_supp}] and the persistent mean-square global coherence $\hat{\mathcal{U}}_2$ [Eq.~\eqref{eq:U2_persistent_supp}] for an arbitrary (possibly directed) structural connectivity matrix $K$ without self-loops.

\FloatBarrier

{\footnotesize
\begin{verbatim}
import numpy as np

def compute_intrinsic_bounds(K, tol=1e-12):
    """
    Compute the analytical second-order structure--correlation metrics
    for an undirected connectivity matrix K = K^T without self-loops (K_{jj} = 0).

    Evaluates the Frobenius-optimal effective coupling (Lambda_star), the minimum normalized
    Frobenius distance (d_min), and the associated off-diagonal cosine similarity (r_star).

    Parameters
    ----------
    K : array_like of shape (N, N)
        Undirected (symmetric) structural connectivity matrix.
    tol : float, optional
        Numerical tolerance for zero-norm detection (default: 1e-12).

    Returns
    -------
    bounds : dict
        Dictionary containing 'Lambda_star', 'd_min', and 'r_star'.
    """
    # 1. Initialization, symmetrization, and zero-diagonal enforcement
    K = np.array(K, dtype=float, copy=True)
    if K.ndim != 2 or K.shape[0] != K.shape[1]:
        raise ValueError("K must be a square 2D matrix.")
    K = 0.5 * (K + K.T)
    np.fill_diagonal(K, 0.0)

    # 2. Trace invariants via a single O(N^3) matrix product followed by O(N^2) inner products
    K2 = K @ K
    norm_K2 = float(np.sum(K * K))                      # ||K||_F^2 = Tr(K^2)
    if norm_K2 <= tol:
        return {"Lambda_star": 0.0, "d_min": 1.0, "r_star": 0.0}

    tr_K3 = float(np.sum(K2 * K))                       # Tr(K^3) = <K^2, K>_F
    tr_K4 = float(np.sum(K2 * K2))                      # Tr(K^4) = ||K^2||_F^2
    diag_K2_norm2 = float(np.sum(np.diag(K2) ** 2))     # ||diag(K^2)||_F^2
    norm_K_tilde2 = max(0.0, tr_K4 - diag_K2_norm2)     # ||off(K^2)||_F^2

    # Degenerate case off(K^2) = 0 (c4 = 0): exact minimizer is Lambda_star = 2
    if norm_K_tilde2 <= tol:
        return {"Lambda_star": 2.0, "d_min": 0.0, "r_star": 1.0}

    # 3. Quartic polynomial coefficients g(Lambda) = sum_{m=0}^4 c_m Lambda^m
    c4 = (1.0 / 16.0) * norm_K_tilde2
    c3 = 0.25 * tr_K3
    c2 = 0.25 * norm_K2 - 0.5 * tr_K3
    c1 = -1.0 * norm_K2
    c0 = norm_K2

    # 4. Positive real roots of g'(Lambda) = 4*c4*Lambda^3 + 3*c3*Lambda^2 + 2*c2*Lambda + c1 = 0
    roots = np.roots([4.0 * c4, 3.0 * c3, 2.0 * c2, c1])
    real_roots = np.real(roots[np.abs(np.imag(roots)) < 1e-7])
    pos_roots = real_roots[real_roots > 0.0]

    if pos_roots.size == 0:
        return {"Lambda_star": 0.0, "d_min": 1.0, "r_star": 0.0}

    # Select the positive root that globally minimizes g(Lambda)
    g_vals = (((c4 * pos_roots + c3) * pos_roots + c2) * pos_roots + c1) * pos_roots + c0
    idx_min = int(np.argmin(g_vals))
    Lambda_star = float(pos_roots[idx_min])
    g_min = float(max(0.0, g_vals[idx_min]))

    # 5. Minimum normalized Frobenius distance (d_min) and associated cosine similarity (r_star)
    d_min = float(np.sqrt(g_min / norm_K2))

    num_r = 0.5 * Lambda_star * norm_K2 + 0.25 * (Lambda_star ** 2) * tr_K3
    norm_C_hat2 = (
        (0.25 * (Lambda_star ** 2)) * norm_K2
        + (0.25 * (Lambda_star ** 3)) * tr_K3
        + ((1.0 / 16.0) * (Lambda_star ** 4)) * norm_K_tilde2
    )

    r_star = (
        0.0
        if norm_C_hat2 <= tol
        else float(np.clip(num_r / np.sqrt(norm_K2 * norm_C_hat2), -1.0, 1.0))
    )

    return {"Lambda_star": Lambda_star, "d_min": d_min, "r_star": r_star}


def predict_kuramoto_correlations_and_coherence(K, lam_hat, gamma):
    """
    Evaluate the second-order persistent correlation matrix C_hat and the
    persistent mean-square global coherence U2_hat for an arbitrary
    (possibly directed) structural connectivity matrix K without self-loops.

    Parameters
    ----------
    K : array_like of shape (N, N)
        Directed or undirected structural connectivity matrix (zero diagonal).
    lam_hat : float
        Global coupling parameter (lam_hat = lambda / N).
    gamma : float
        Half-width dispersion of the Cauchy-Lorentz natural frequency distribution (gamma > 0).

    Returns
    -------
    results : dict
        Dictionary containing:
        - 'C_hat': (N, N) second-order persistent correlation matrix prediction,
        - 'U2_pred': predicted persistent mean-square global coherence,
        - 'U2_orders': tuple (U2_0, U2_1, U2_2) of perturbative coefficients of U2_hat.
    """
    if gamma <= 0.0:
        raise ValueError("Frequency dispersion gamma must be strictly positive.")

    K = np.array(K, dtype=float, copy=True)
    if K.ndim != 2 or K.shape[0] != K.shape[1]:
        raise ValueError("K must be a square 2D matrix.")

    N = K.shape[0]
    np.fill_diagonal(K, 0.0)
    off_diag_mask = 1.0 - np.eye(N)

    # Perturbative correlation matrix coefficients C^{[0]}, C^{[1]}, C^{[2]}
    C0 = np.eye(N)
    C1 = (K + K.T) / (4.0 * gamma)

    K2 = K @ K
    K_common_in = (K @ K.T) * off_diag_mask
    K_chains = (K2 + K2.T) * off_diag_mask
    C2 = (2.0 * K_common_in + K_chains) / (16.0 * (gamma ** 2))

    C_hat = C0 + lam_hat * C1 + (lam_hat ** 2) * C2

    # Persistent coefficients U_2^{[r]} = (1 / N^2) * 1^T C^{[r]} 1
    U2_0 = 1.0 / N
    U2_1 = float(np.sum(C1)) / (N ** 2)
    U2_2 = float(np.sum(C2)) / (N ** 2)
    U2_pred = U2_0 + lam_hat * U2_1 + (lam_hat ** 2) * U2_2

    return {
        "C_hat": C_hat,
        "U2_pred": U2_pred,
        "U2_orders": (U2_0, U2_1, U2_2),
    }
\end{verbatim}}

\end{document}